\documentclass[letterpaper]{article}
\usepackage[preprint]{aaai2027}
\usepackage[hyphens]{url}
\usepackage{graphicx}
\usepackage{natbib}
\usepackage{caption}
\usepackage{amsmath,amssymb,amsthm,mathrsfs}
\usepackage{tabularx}
\usepackage{booktabs}
\usepackage{enumerate}

\newtheorem{theorem}{Theorem}
\newtheorem{assumption}{Assumption}
\newtheorem{proposition}{Proposition}
\newtheorem{lemma}{Lemma}
\newtheorem{corollary}{Corollary}
\newtheorem{definition}{Definition}
\newtheorem{remark}{Remark}
\newcommand{\N}{\mathcal N}
\newcommand{\dd}{\mathbf d}
\newcommand{\dif}{\mathrm{d}}

\DeclareMathOperator*{\argmax}{arg\,max}

\numberwithin{equation}{section}

\title{Myopic Best-Response Dynamics in Ride-Hailing Mean-Field Games:\\
Convergence, Multiplicity, and Uniqueness}
\author{
    Yunpeng Li, Mingjie Wang, Costas Courcoubetis
}
\affiliations{
    School of Data Science, The Chinese University of Hong Kong, Shenzhen\\
    2001 Longxiang Boulevard, Longgang District, Shenzhen, Guangdong 518172, China\\
    liyunpeng@cuhk.edu.cn, 119010300@link.cuhk.edu.cn, costas@cuhk.edu.cn
}

\begin{document}

\maketitle

\begin{abstract}
Motivated by myopic best-response dynamics in ride-hailing mean-field games, we develop a general convergence framework for planar piecewise-affine Filippov systems and apply it to the ride-hailing model. The abstract theory separates two levels of behavior. First, when the Filippov equilibrium set is finite, each trajectory converges to a single equilibrium, although different initial conditions may lead to different limits. Second, when all equilibria have positive local index, the equilibrium is unique and globally attracting. We apply this framework to a three-location ride-hailing model. The original best-response dynamics can generate cycles. We therefore introduce deterministic lexicographic tie-breaking and study the resulting Filippov dynamics. The analysis shows that the strategic response to congestion generates a favorable switching geometry that rules out oscillations. Under full demand, the tie-broken equilibrium set is finite, and hence every tie-broken trajectory converges to a mean-field equilibrium of the original game. We also show that equilibrium multiplicity is robust rather than exceptional by constructing an open set of parameters with several equilibria. Finally, we identify transparent conditions on the model primitives under which the equilibrium is unique and globally selected by the dynamics.
\end{abstract}

\begin{links}
    \link{Code}{https://github.com/LYP-CUHKSZ/rh-mfg}
\end{links}

\section{Introduction}\label{sec:intro}

A central question in large-population games is whether decentralized learning
dynamics converge to equilibrium. This question is well understood for many
population games \cite{hofbauer1998,sandholm2010}, but is more delicate in
mean-field games (MFGs) \cite{lasry2007,huang2006}.
In a finite-state MFG, each
agent solves a Markov decision problem whose rewards and transition
probabilities depend on the aggregate population state. This creates a feedback
loop: the population state determines agents' optimal decisions, while those
decisions in turn determine the evolution of the population.
Existing convergence results for MFG learning commonly rely on contraction,
monotonicity, or potential structure. These approaches are powerful when the
underlying game possesses the corresponding structure, but their assumptions
are restrictive. Contraction typically requires sufficiently weak interactions
\cite{guo2023} or sufficiently strong regularization \cite{cui2021}; Lasry--Lions monotonicity imposes a particular sign structure on
the population externality \cite{cardaliaguet2017,perrin2020}; and Lyapunov or
potential methods require additional algebraic or integrability properties
\cite{mguni2018}. Such structures need not be present and can be difficult to
verify when congestion affects both agents' rewards and their state
transitions. This motivates an approach that works directly with the geometry
of the induced population dynamics.

We study a ride-hailing driver-repositioning game under the myopic
best-response dynamics introduced by \citet{neumann2024}. Related literature
studies repositioning primarily from the perspective of platform management
\cite{braverman2019,afeche2023}. We focus on
the learning dynamics generated by drivers' decentralized myopic decisions.
A continuum of drivers is distributed across a network of
locations, and local congestion determines their matching probabilities.
Matched drivers are carried to passenger destinations. Unmatched drivers solve
a discounted Bellman problem using the current population distribution and
choose where to wait for the next request. The population law of motion is fixed when the oversupplied locations and the value-maximizing waiting location are unchanged. It switches only when a supply threshold is crossed or when the repositioning destination changes, giving rise to piecewise-affine population dynamics.

The original best-response dynamics are a differential inclusion because unmatched drivers may split among tied optimal hubs. The aggregate velocity is then any convex combination of the corresponding pure-response fields. This flexibility can destroy convergence: we construct an exact instance in which two hubs remain tied on an open region and a state-dependent mixture sustains a periodic orbit. We therefore introduce deterministic lexicographic tie-breaking, which selects a single optimal hub at every state and removes open-region mixing. The resulting selected field is discontinuous across boundaries where the lexicographically chosen hub changes. We handle these discontinuities by Filippov regularization \cite{filippov1988}. The regularized dynamics are again a differential inclusion, but now convexification is confined to lower-dimensional switching boundaries and corresponds to the usual crossing and sliding behavior.

We separate the analysis into an abstract dynamical-systems part and a
model-specific verification. First, we develop a convergence theory for planar
piecewise-affine Filippov systems \cite{filippov1988}. The population state space is
partitioned into finitely many open cells, with one affine field on each cell and
Filippov convexification only on shared boundaries. If the Filippov equilibrium
set is finite, negative cell divergence and a non-repelling normal-jump
condition imply that every trajectory converges to a single equilibrium. We also derive index consequences: global index balance yields parity results, while positive local indices imply uniqueness with global attraction.
We then verify these conditions in the three-location ride-hailing model.
Bellman sensitivity relates value comparisons to the geometry of the population
flow, implying that active switching boundaries are non-repelling, inactive
boundaries have equal normal velocities, and selected cells have negative
divergence. The key model-specific step is finiteness: under full demand, the
tie-broken Filippov equilibrium set is finite for every choice of primitives.
Therefore every tie-broken Filippov trajectory converges to an MFE of the
original game. This convergence result does not imply uniqueness: multiple
equilibria persist on an open set of primitives. Under the stronger single-oversupply regime, however, the positive-index condition holds, so the MFE population state is unique and globally attracting.
Our contributions are summarized as follows.
\begin{enumerate}[(1)]
    \item We show that the best-response inclusion can cycle when optimal-hub
indifference persists on an open set, and therefore introduce a lexicographic
tie-breaking rule.

\item We prove point convergence for finite-equilibrium planar
Filippov systems from negative cell divergence and non-repelling jumps, and
derive parity and uniqueness consequences from index balance.

 \item We prove that the tie-broken dynamics have finitely many
Filippov equilibria for every choice of primitives satisfying the full-demand
assumption; every trajectory therefore converges to an MFE of the original
game.

 \item We show that equilibrium multiplicity persists on an
open set and give primitive conditions ensuring a unique globally attracting
MFE population state.
\end{enumerate}

The rest of the paper is organized as follows.
Section~\ref{sec:model} introduces the ride-hailing game, the
best-response dynamics, and the lexicographically tie-broken Filippov
dynamics. Section~\ref{sec:planar-filippov} develops the planar
Filippov convergence and index theory. Section~\ref{sec:switching-geometry}
verifies this theory for the three-location tie-broken dynamics and studies
multiplicity and uniqueness. Section~\ref{sec:simulation} presents numerical
illustrations, and Section~\ref{sec:conclusion} concludes. Complete proofs and additional numerical
details are given in the appendices.

\section{Model}\label{sec:model}

\subsection{The Ride-Hailing Driver-Repositioning Game}

We consider a ride-hailing platform operating over a finite set of geographic locations. A unit mass of nonatomic drivers is distributed across the network. Local passenger demand determines each driver’s matching probability, while the driver distribution determines congestion at each location. The central friction is the imbalance between passenger demand and driver supply. At an undersupplied location, every driver is matched; at an oversupplied location, only part of the driver mass is matched, and the remaining drivers reposition strategically. Drivers evaluate repositioning destinations through a discounted Bellman problem, treating the current population state as fixed. Matched drivers follow passenger destinations, whereas unmatched drivers reposition to a value-maximizing location, which we call an optimal hub. The resulting aggregate flow changes when local driver supply crosses the corresponding demand threshold or when the optimal hub changes. We study the resulting dynamics and equilibria.

\subsection{Primitives}\label{ssec:primitives}

Let \(\N:=\{1,\ldots,N\}\) be the set of locations. The population state is
\(\dd=(d_1,\ldots,d_N)\in\Delta^{N-1}\), where
\(\Delta^{N-1}:=\{\dd\in\mathbb R_+^N:\sum_{i\in\N}d_i=1\}\).
Passenger requests from origin \(i\) to destination \(j\) arrive at rate
\(b_{ij}\ge0\). Write \(B=(b_{ij})\) for the origin--destination demand
matrix, and let \(b_i:=\sum_{j\in\N}b_{ij}\) denote the total demand at
location \(i\). Write $\mathbf b=(b_1,\ldots,b_N)$. We assume $b_i>0$ for
every $i$, and define
\(q_{ij}:=b_{ij}/b_i\). The resulting destination matrix
\(Q=(q_{ij})\) is row-stochastic. A driver matched at location \(i\) receives
expected reward $r_i>0$; write $\mathbf r=(r_1,\ldots,r_N)$.
To allow for distance-dependent fares, we can set $r_i=\sum_j q_{ij}r_{ij}$, where $r_{ij}$ is the mean fare for a trip from $i$ to $j$.
We impose the following network condition.

\begin{assumption}[Full Demand]\label{ass:demand}
The origin--destination demand has full support:
$
  b_{ij}>0,
  \
  \forall i,j\in\N.
$
\end{assumption}

Given a population state \(\dd\), the matching probability at location \(i\)
is \(m_i(\dd):=\min\{1,b_i/d_i\}\), with \(m_i(\dd)=1\) when \(d_i=0\).
The matched and unmatched masses at \(i\) are respectively
\(\min\{d_i,b_i\}\) and \((d_i-b_i)_+\).
Location \(i\) is \emph{oversupplied} when \(d_i>b_i\). We write
\(I(\dd):=\{i\in\N:d_i>b_i\}\) for the oversupplied set and
\(S(\dd):=\sum_{i\in\N}(d_i-b_i)_+\) for the total unmatched driver mass.
For \(I\subseteq\N\), define the corresponding supply region by
\begin{equation}\label{eq:supply-region}
  R_I:=\{\dd\in\Delta^{N-1}:I(\dd)=I\}.
\end{equation}

An unmatched driver chooses a location at which to wait for the next request.
If an unmatched driver repositions to a fixed location \(k\), the event-epoch
transition matrix is
\begin{equation}\label{eq:transition-pure}
  P^{(k)}_{ij}(\dd)
  =
  m_i(\dd)q_{ij}
  +
  \bigl(1-m_i(\dd)\bigr)\mathbf 1\{j=k\}.
\end{equation}
The first term describes the destination of a matched trip, while the second
describes idle repositioning.
More generally, a stationary repositioning policy is a stochastic matrix
\(\pi=(\pi_{ia})_{i,a\in\N}\in\mathcal A
:=\prod_{i\in\N}\Delta^{N-1}\), where \(\pi_{ia}\) is the probability that
an unmatched driver at \(i\) repositions to \(a\). The corresponding
transition matrix is
\begin{equation}\label{eq:transition-policy}
  P^{(\pi)}_{ij}(\dd)
  =
  m_i(\dd)q_{ij}
  +
  \bigl(1-m_i(\dd)\bigr)\pi_{ij}.
\end{equation}
The expected one-period reward at location $i$ is
$g_i(\dd):=m_i(\dd)r_i$, and
$\mathbf g(\dd)=(g_1(\dd),\ldots,g_N(\dd))$.

\subsection{Bellman Best Responses}\label{ssec:bellman}

Drivers discount future rewards by a factor \(\gamma\in(0,1)\) and evaluate
their repositioning decisions against the current population state. Let
\(V_i(\dd)\) be the optimal discounted value of a driver currently at
location \(i\). The Bellman equation is
\begin{equation}\label{eq:optimal-bellman}
\begin{aligned}
  V_i(\dd)
  &=
  g_i(\dd)
  +
  \gamma m_i(\dd)
  \sum_{j\in\N}q_{ij}V_j(\dd) \\
  &\quad+
  \gamma\bigl(1-m_i(\dd)\bigr)
  \max_{a\in\N}V_a(\dd),
  \qquad i\in\N.
\end{aligned}
\end{equation}
The three terms are the current expected reward, the continuation value after
a matched trip, and the continuation value after idle repositioning.

\begin{proposition}\label{prop:value}
For every \(\dd\in\Delta^{N-1}\), equation
\eqref{eq:optimal-bellman} has a unique solution
\(\mathbf V(\dd)\in\mathbb R_{\ge0}^N\). Moreover,
\(\dd\mapsto\mathbf V(\dd)\) is continuous.
\end{proposition}

Define the set of value-maximizing locations by
\(K(\dd):=\argmax_{a\in\N}V_a(\dd)\). Because the maximization term in
\eqref{eq:optimal-bellman} does not depend on the driver's current location,
all unmatched drivers face the same set \(K(\dd)\) of optimal repositioning
locations. The best-response correspondence is
\begin{equation}\label{eq:BR-state-dependent}
  \mathrm{BR}(\dd)
  :=
  \left\{
    \pi\in\mathcal A:
    \pi_{ia}>0\Rightarrow a\in K(\dd),
    \ \forall i,a\in\N
  \right\}.
\end{equation}

For the switching analysis, we introduce the values associated with pure
repositioning choices. Since \(P^{(k)}(\dd)\) is row-stochastic, the
discounted resolvent
\begin{equation}\label{eq:resolvent}
  \mathcal R^{(k)}(\dd)
  :=
  \bigl(\mathbf I-\gamma P^{(k)}(\dd)\bigr)^{-1}
\end{equation}
is well defined, where $\mathbf I$ denotes the identity matrix of the
appropriate dimension. The corresponding branch value is
\begin{equation}\label{eq:branch-value}
  \mathbf V^{(k)}(\dd)
  :=
  \mathcal R^{(k)}(\dd)\mathbf g(\dd).
\end{equation}

\begin{lemma}[Branch-Value Characterization]
\label{lem:branch-characterization}
For every \(\dd\in\Delta^{N-1}\) and \(k\in\N\),
\(k\in K(\dd)\) if and only if
\[
  V^{(k)}_k(\dd)=\max_{\ell\in\N}V^{(k)}_\ell(\dd).
\]
Whenever this holds, \(\mathbf V(\dd)=\mathbf V^{(k)}(\dd)\). Moreover,
\begin{equation}\label{eq:best-hubs-from-branch-values}
  K(\dd)=\argmax_{k\in\N}V_k^{(k)}(\dd).
\end{equation}
\end{lemma}

\subsection{Mean-Field Equilibrium}\label{ssec:mfe}

For a fixed population state \(\dd\) and policy \(\pi\), let
\(H(\dd,\pi):=P^{(\pi)}(\dd)^\top\dd\) denote the population distribution
after one event epoch. Componentwise,
\begin{equation}\label{eq:H-state-dependent}
  H_j(\dd,\pi)
  =
  \sum_{i\in\N}\min\{d_i,b_i\}q_{ij}
  +
  \sum_{i\in\N}(d_i-b_i)_+\pi_{ij}.
\end{equation}
The first term is the inflow generated by matched passenger trips, while the
second is the inflow generated by unmatched drivers who reposition.

A mean-field equilibrium requires consistency between individual optimization
and the population distribution. Drivers must use a policy that is optimal for
the state they face, and that state must be invariant under the induced
event-epoch transition kernel.

\begin{definition}[Mean-Field Equilibrium]\label{def:mfe}
A pair \((\dd^*,\pi^*)\in\Delta^{N-1}\times\mathcal A\) is a mean-field
equilibrium (MFE) if \(\pi^*\in\mathrm{BR}(\dd^*)\) and
\(P^{(\pi^*)}(\dd^*)^\top\dd^*=\dd^*\).
\end{definition}

Let
$
  \mathcal E
  :=
  \left\{
    \dd^*:\exists\,\pi^*\in\mathrm{BR}(\dd^*)
    \text{ with }H(\dd^*,\pi^*)=\dd^*
  \right\}
$
denote the set of MFE population states. Thus $(\dd^*,\pi^*)$ is an MFE
pair, whereas $\dd^*\in\mathcal E$ is an MFE population state. The latter is
an invariant distribution of the event-epoch Markov chain generated by a
policy that is optimal at that state.

\begin{proposition}[Existence of an MFE]\label{prop:existence}
The ride-hailing game admits at least one mean-field equilibrium.
\end{proposition}

\subsection{Best-Response Dynamics}
\label{sec:dynamics}

The Bellman problem and the equilibrium definition are formulated at
individual event epochs. Following the myopic rule introduced by
\citet{neumann2024}, drivers evaluate that problem using the current population
state rather than forecasting its future evolution.
This myopic view of congestion is natural when drivers can estimate current supply more easily than they can predict how others will reposition.
To motivate the continuous-time learning dynamics, suppose that drivers act
asynchronously according to independent rate-one Poisson clocks.\footnote{A
different common event rate only rescales time.} If drivers use a fixed policy
$\pi$, then, at the population-law level, over a short interval of length $h$,
\[
  \dd(t+h)
  =
  (1-h)\dd(t)+hH(\dd(t),\pi)+o(h).
\]
Dividing by $h$ and letting $h\downarrow0$ gives
\begin{equation}\label{eq:flow-state-dependent}
  \dot{\dd}=F^{(\pi)}(\dd):=H(\dd,\pi)-\dd.
\end{equation}

At each state, unmatched drivers may use any policy in $\mathrm{BR}(\dd)$.
The resulting \emph{best-response inclusion} is
\begin{equation}\label{eq:br-dynamics}
  \dot{\dd}(t)\in\mathcal F(\dd(t)),
  \quad
  \mathcal F(\dd)
  :=
  \{F^{(\pi)}(\dd):\pi\in\mathrm{BR}(\dd)\}.
\end{equation}
If all unmatched drivers reposition to hub $k$, the field is
\begin{equation}\label{eq:pure-hub-flow-global}
  F^{(k)}_j(\dd)
  =
  \sum_i\min\{d_i,b_i\}q_{ij}
  +\sum_i(d_i-b_i)_+\mathbf 1\{j\,{=}\,k\}
  -d_j.
\end{equation}
Because the aggregate flow is linear in the distribution of unmatched drivers
across their optimal hubs,
\begin{equation}\label{eq:F-pure-convex-hull}
  \mathcal F(\dd)
  =
  \operatorname{co}\{F^{(k)}(\dd):k\in K(\dd)\},
\end{equation}
where $\operatorname{co}$ denotes the convex hull. Indeed, when $S(\dd)>0$, the coefficient of $F^{(k)}$ is the fraction of the
total unmatched mass sent to hub $k$; conversely, any such distribution can be
implemented by a best-response policy. When $S(\dd)=0$, all pure-response fields
coincide. Thus the convex values in \eqref{eq:F-pure-convex-hull} have a behavioral meaning:
at a value tie, different parts of the driver population may choose different
optimal hubs.

For the best-response inclusion, we establish existence of solutions, invariance of the simplex, and the equivalence between rest points and MFE population states. Details are in Appendix~\ref{app:dynamics}. The
best-response inclusion need not converge for every choice of primitives satisfying
Assumption~\ref{ass:demand}. The obstruction is persistent indifference: if several hubs are tied
throughout an open region, the mixing weights in
\eqref{eq:F-pure-convex-hull} can vary with the state and act as controls.

\begin{proposition}[An Open-Tie Periodic Orbit]
\label{prop:open-tie-cycle}
There are full-demand three-location primitives for which the best-response
inclusion admits a nonconstant periodic solution that does not approach the
set of MFE population states.
\end{proposition}

\subsection{Lexicographic Tie-Breaking}
\label{ssec:tie-breaking}

Proposition~\ref{prop:open-tie-cycle} motivates the following deterministic tie-breaking rule. Fix the order $1<2<\cdots<N$ and select the smallest optimal hub. The
labels encode an arbitrary fixed strict tie-breaking order; any other fixed
order is obtained by relabeling the locations.  Define
\begin{equation}\label{eq:lex-selector}
  \kappa(\dd):=\min K(\dd),
  \qquad
  f^{\rm lex}(\dd):=F^{(\kappa(\dd))}(\dd).
\end{equation}
The rule changes nothing when the best response is unique. On an open region
of persistent indifference, it selects the same hub throughout the region and
removes the state-dependent mixing freedom used in
Proposition~\ref{prop:open-tie-cycle}.

On a fixed supply region $R_I$, the affine field for hub $k$ is
\begin{equation}\label{eq:pure-hub-flow-region}
\begin{aligned}
  F^{(I,k)}_j(\dd)
  &=
  \sum_{i\notin I}d_i q_{ij}
  +\sum_{i\in I}b_i q_{ij} \\
  &\quad+
  \sum_{i\in I}(d_i-b_i)\mathbf 1\{j=k\}-d_j.
\end{aligned}
\end{equation}
The affine formula changes at a supply boundary $d_i=b_i$, but the global field $F^{(k)}$ in
\eqref{eq:pure-hub-flow-global} is continuous across every such boundary.
Thus \(f^{\rm lex}\) can be discontinuous only where the selected hub
changes. We regularize it in the sense of Filippov. Informally, the
Filippov value at a boundary point is the closed convex hull of the limiting
velocities from the neighboring full-dimensional regions; values assigned
only on lower-dimensional sets are ignored.  We therefore study the differential inclusion
\begin{equation}\label{eq:tie-broken-dynamics}
  \dot{\dd}(t)
  \in
  \widehat{\mathcal F}(\dd(t))
  :=
  \operatorname{Fil}[f^{\rm lex}](\dd(t)).
\end{equation}
These are the \emph{tie-broken Filippov dynamics}. The formal definition of
\(\operatorname{Fil}\) is given in Section~\ref{sec:planar-filippov} for the
planar case \(N=3\).

This convention distinguishes lower-dimensional and open tie sets. The
pointwise lexicographic choice made exactly on a lower-dimensional tie set
does not determine the Filippov velocity there, which is instead determined
by the limiting fields on the neighboring open regions. By contrast, on an
open tie region the lexicographically selected field is present throughout a
full-dimensional neighborhood and therefore remains the unique Filippov
velocity in its interior.

We call hub \(k\) \emph{essential at \(\dd\)} if, in every neighborhood
\(U\) of \(\dd\), the set
$
  \{\dd'\in U\cap\Delta^{N-1}:\kappa(\dd')=k\}
$
has positive \((N-1)\)-dimensional Lebesgue measure in the affine hull of the
simplex.
\begin{proposition}[Filippov Representation and Basic Properties]
\label{prop:tie-broken-filippov-representation}
At every state $\dd$,
\begin{equation}\label{eq:tie-broken-representation}
  \widehat{\mathcal F}(\dd)
  =
  \operatorname{co}
  \left\{
    F^{(k)}(\dd):
    \text{$k$ is essential at $\dd$}
  \right\}.
\end{equation}
The correspondence $\widehat{\mathcal F}$ is upper hemicontinuous with
nonempty compact convex values and satisfies
$\widehat{\mathcal F}(\dd)\subseteq\mathcal F(\dd)$. The tie-broken
Filippov dynamics admit a global solution from every initial state, and every
solution starting in the simplex remains there. Under
Assumption~\ref{ass:demand}, every solution enters
$\operatorname{int}(\Delta^{N-1})$ immediately and every admissible boundary
velocity is strictly inward. Consequently,
\begin{equation}\label{eq:tie-broken-equilibrium-set}
  \widehat{\mathcal E}
  :=
  \{\dd:0\in\widehat{\mathcal F}(\dd)\}
  \subseteq\mathcal E.
\end{equation}
\end{proposition}

Inside a full-dimensional region where hub $k$ is selected, $\widehat{\mathcal F}(\dd)$ is the singleton
$\{F^{(k)}(\dd)\}$. At a regular boundary with different selected hubs on
the two sides, both limiting fields enter the convex hull, allowing crossing
or sliding. In contrast, if $k<\ell$ are the only optimal hubs throughout an open region, only
$k$ is selected on a full-dimensional neighborhood of an interior point, so
the regularized set there is again $\{F^{(k)}(\dd)\}$.

A Filippov equilibrium need not be a pointwise zero of $f^{\rm lex}$: two
nonzero limiting velocities on a switching boundary may have a convex
combination equal to zero. The equilibrium and convergence results below
therefore concern $\widehat{\mathcal E}$, not only the zeros of the
single-valued tie-broken field.

\section{A Planar Filippov Framework}
\label{sec:planar-filippov}

We now study planar piecewise-affine dynamics and their Filippov regularization. Let $U\subset\mathbb R^2$ be open and let
$D\subset U$ be a compact convex domain with nonempty interior. Suppose that
finitely many pairwise disjoint open cells $C_\beta$ and their boundaries
cover a neighborhood of $D$. On each cell the field is affine,
\[
  f(x)=f_\beta(x):=J_\beta x+c_\beta,
  \qquad x\in C_\beta.
\]
The union of the cell boundaries is the \emph{switching set}. We assume that
the cells and their boundaries are semialgebraic and piecewise $C^1$. A
semialgebraic set is described by finitely many polynomial equalities and
inequalities. This assumption rules out infinitely oscillatory switching
geometry and gives a finite decomposition into smooth arcs and isolated
junctions.

The value assigned to $f$ on the switching set is immaterial. Filippov
regularization uses values attained on sets of positive planar measure in
arbitrarily small neighborhoods. Let $\mathbb B_\delta(x)$ be the open Euclidean ball
of radius $\delta$ centered at $x$, and let $\mathcal L^2$ denote planar
Lebesgue measure. In the definition below, $Z$ is an arbitrary subset of $U$
with $\mathcal L^2(Z)=0$; such a set is called a null set. The Filippov
regularization is
\begin{equation}\label{eq:abstract-filippov}
\begin{aligned}
 \operatorname{Fil}[f](x)
  =
  \bigcap_{\delta>0}
  \bigcap_{\substack{Z\subset U\\\mathcal L^2(Z)=0}}
  \overline{\operatorname{co}}
  \left\{
    f(y):y\in(\mathbb B_\delta(x)\cap U)\setminus Z
  \right\},
\end{aligned}
\end{equation}
where $\overline{\operatorname{co}}$ denotes the closed convex hull.
For the finite piecewise-affine structure above, $ G(x)
  :=\operatorname{Fil}[f](x)$ is the convex hull of
the limiting cell velocities attained on positive-area sets arbitrarily close
to $x$. In particular, $G$ is upper hemicontinuous with nonempty compact convex
values and is locally bounded. A \emph{Filippov solution} is an absolutely
continuous curve satisfying
$
  \dot x(t)\in G(x(t))
  $ for almost every $t$.
Thus the vector field is affine on each open cell, and convexification is used only on
the lower-dimensional switching set.

We next describe the local geometry at a smooth switching boundary. A
\emph{regular switching arc} locally separates exactly two cells. Choose a
unit normal $n$ pointing from the minus cell to the plus cell, and denote the
two limiting fields by $f_-$ and $f_+$. Their normal velocities are
\[
  a_-:=\langle f_-,n\rangle,
  \qquad
  a_+:=\langle f_+,n\rangle.
\]
If $a_-$ and $a_+$ have the same nonzero sign, trajectories cross the arc. If
$a_->0>a_+$, both fields point toward the arc and a Filippov solution may
slide along it. The sliding velocity is the unique convex combination with
zero normal component,
\begin{equation}\label{eq:sliding-field-main}
  f_{\rm sl}
  =
  \frac{a_-f_+-a_+f_-}{a_--a_+}.
\end{equation}
The opposite sign pattern, $a_-<0<a_+$, is repelling sliding. A zero of one
normal velocity is a tangency. The inequality
$
  a_--a_+\ge0
$
excludes repelling sliding and is the interface condition used below.

A \emph{Filippov equilibrium} is a state at which the regularized velocity set
contains the origin. We write
\begin{equation}\label{eq:equilibrium-set}
  \operatorname{Eq}(G)
  :=
  \{x\in D:0\in G(x)\}.
\end{equation}
An \emph{interior cell equilibrium} is a zero of one affine field in the
interior of a cell. A \emph{sliding equilibrium} lies in the relative interior
of a regular switching arc and satisfies $f_{\rm sl}=0$. A \emph{corner
equilibrium} lies at an endpoint or intersection of switching arcs where the
convex hull of the incident limiting fields contains the zero vector.

A set \(D\) is \emph{strongly positively invariant} if every Filippov
solution with \(x(0)\in D\) satisfies \(x(t)\in D\) for all \(t\ge0\). We make the following assumption.

\begin{assumption}[Finite-Equilibrium Dissipative Filippov System]
\label{ass:informal-core}
The following conditions hold.
\textup{(i)} The cell decomposition near $D$ is finite, semialgebraic, and
piecewise $C^1$.
\textup{(ii)} The domain $D$ is strongly positively invariant.
\textup{(iii)} The equilibrium set $\operatorname{Eq}(G)$ is finite.
\textup{(iv)} Every regular switching arc satisfies $a_--a_+\ge0$.
\textup{(v)} Every cell field satisfies $\operatorname{div}f_\beta<0$.
\end{assumption}

\begin{theorem}[Finite-Equilibrium Point Convergence]
\label{thm:abstract-L3}
Under Assumption~\ref{ass:informal-core}, every maximal Filippov solution
starting in $D$ is defined for all $t\ge0$ and converges to one equilibrium,
$
  x(t)\rightarrow x^\infty\in\operatorname{Eq}(G).
$
Different initial conditions may converge to different equilibria.
\end{theorem}

The proof is given in Appendix~\ref{app:limit-sets}.

We finally record the index consequences. Let $x^*$ be an isolated
equilibrium and let $L$ be a sufficiently small positively oriented simple
closed curve enclosing $x^*$ and no other equilibrium. Since
$0\notin G(x)$ on $L$, define
$\operatorname{ind}_G(x^*):=I(G,L)$, where $I(G,L)$ is the rotation of the
multivalued field in the sense of
\citet[Chapter~3, Section~14]{filippov1988}. This index is independent of the
isolating curve.
For the following result, \emph{strictly inward} means that for every
$x\in\partial D$, every $v\in G(x)$, and every nonzero outward supporting
normal $n$ of $D$ at $x$, one has $\langle v,n\rangle<0$. Here outward supporting
means $\langle n,y-x\rangle\le0$ for every $y\in D$.

\begin{proposition}[Global Index Balance]
\label{prop:abstract-index-balance}
Suppose that every boundary velocity is strictly inward and all equilibria are
isolated. Then
\[
  \sum_{x^*\in\operatorname{Eq}(G)}
  \operatorname{ind}_G(x^*)
  =1.
\]
\end{proposition}

\begin{corollary}[Odd Number under Indices $\boldsymbol{\pm1}$]
\label{cor:abstract-parity}
Under the conditions of Proposition~\ref{prop:abstract-index-balance}, suppose
that $\operatorname{ind}_G(x^*)\in\{-1,+1\}$ for every equilibrium. If $n_+$
and $n_-$ denote the numbers of positive- and negative-index equilibria, then
$
  n_+-n_-=1,
$
and
$
  \#\operatorname{Eq}(G)=1+2n_-.
$
In particular, the number of equilibria is odd.
\end{corollary}

Two local tests are useful in the application. An interior cell equilibrium
with positive intrinsic Jacobian determinant has index $+1$. A regular sliding
equilibrium has index $+1$ when the interface is attracting in the normal
direction and the one-dimensional sliding flow points toward the equilibrium
from both sides\footnote{Propositions~\ref{prop:cell-positive-index} and
\ref{prop:sliding-positive-index} in Appendix~\ref{app:index} give
the precise statements; the sliding test is the hyperbolic pseudo-node index
classification of \citet[Proposition~10]{casimiro2024}.}.

\begin{theorem}[Positive Indices Imply Unique Global Convergence]
\label{thm:abstract-global-convergence}
Under Assumption~\ref{ass:informal-core}, suppose that every boundary velocity
is strictly inward and every equilibrium has positive local Filippov index. Then
the system has a unique equilibrium $x^*$ in $D$, and every solution starting in $D$ satisfies
$
  x(t)\rightarrow x^*.
$
\end{theorem}

The next section verifies these conditions for the tie-broken ride-hailing
dynamics.

\section{Three-Location Tie-Broken Dynamics}
\label{sec:switching-geometry}

We now apply the Filippov framework to the dynamics
\eqref{eq:tie-broken-dynamics}. Throughout this section, $N=3$ and
Assumption~\ref{ass:demand} holds.

\subsection{Selected Cells and Switching Geometry}

Inside a fixed supply region $R_I$, a \emph{selected cell} is a connected
open component on which the lexicographic rule selects the same hub $k$. On such
a cell,
$
  f^{\rm lex}(\dd)=F^{(I,k)}(\dd)
$,
so the dynamics on the cell are given by $F^{(I,k)}$. A \emph{switching arc}
is a smooth boundary segment shared by two selected cells with different
hubs. A point where several such arcs meet is a switching junction. Supply
boundaries $d_i=b_i$ are not genuine discontinuities for a fixed hub because
the global pure-response field $F^{(k)}$ is continuous across them.

Fix a supply region $R_I$ and two distinct hubs $k,k'$. On the branch
associated with hub $k$, define
\begin{equation}\label{eq:switching-function}
  \phi^I_{kk'}(\dd)
  :=
  V^{(k)}_k(\dd)-V^{(k)}_{k'}(\dd).
\end{equation}
This
comparison has the same sign as
$V_k^{(k)}-V_{k'}^{(k')}$ (see the proof of Lemma~\ref{lem:branch-characterization}). Hence, near a pairwise switching boundary where no
third hub is tied, it is positive on the $k$-selected side and negative on the
$k'$-selected side. Within a fixed supply region, the branch equations extend
smoothly to a neighborhood in $\mathbb R^3$, and the partial derivatives
below refer to that extension. We write $\nabla_{\Delta^2}\phi^I_{kk'}$
for the intrinsic gradient on the affine plane containing the simplex: it is
the unique vector in
$
  T\Delta^2=\{z\in\mathbb R^3:z_1+z_2+z_3=0\}
$
that represents the directional derivative along every tangent direction. At
a regular boundary between the $k$- and $k'$-selected cells,
$\nabla_{\Delta^2}\phi^I_{kk'}$ is nonzero and points from the
$k'$-selected side toward the $k$-selected side.

\begin{proposition}[Bellman Gradient Formula]
\label{prop:bellman-gradient}
Fix $I,k$ and $\dd\in\operatorname{int}(R_I)$. For $\ell\in I$,
\begin{equation}\label{eq:bellman-gradient}
  \frac{\partial V^{(k)}_j}{\partial d_\ell}(\dd)
  =
  -
  \frac{V^{(k)}_\ell(\dd)-\gamma V^{(k)}_k(\dd)}{d_\ell}
  \mathcal R^{(k)}_{j\ell}(\dd),
\end{equation}
and the derivative is zero for $\ell\notin I$.
\end{proposition}

\begin{lemma}[Congestion Lemma]
\label{lem:congestion}
For every state and every hub, the corresponding resolvent satisfies
$
  \mathcal R^{(k)}_{jj}(\dd)
  >
  \mathcal R^{(k)}_{ij}(\dd)
 $ for all $i\ne j.$
\end{lemma}

On a fixed supply region, changing the selected hub redirects only the total
unmatched mass:
\begin{equation}\label{eq:field-jump-main}
  F^{(I,k')}(\dd)-F^{(I,k)}(\dd)
  =S(\dd)(e_{k'}-e_k),
\end{equation}
where $e_k$ is the $k$th standard basis vector.
A switching interface between $k$ and $k'$ is called \emph{active} when at
least one competing hub is oversupplied,
$\{k,k'\}\cap I\ne\varnothing$, and \emph{inactive} otherwise. The
distinction reflects whether congestion in a competing hub changes the local
value comparison. Orient the intrinsic unit normal $n$ from the
$k'$-selected cell toward the $k$-selected cell. The \emph{normal jump} is
\[
  \left\langle F^{(I,k')} - F^{(I,k)},n\right\rangle.
\]

\begin{proposition}[Active Interfaces Are Non-Repelling]
\label{prop:active-switching}
At every regular active switching interface,
\[
  \left\langle
    F^{(I,k')}(\dd)-F^{(I,k)}(\dd),
    n(\dd)
  \right\rangle
  >0.
\]
\end{proposition}

\begin{proposition}[Inactive Interfaces Have Zero Normal Jump]
\label{prop:inactive-switching}
At every regular inactive switching interface,
\[
  \left\langle
    F^{(I,k')}(\dd)-F^{(I,k)}(\dd),
    n(\dd)
  \right\rangle
  =0.
\]
\end{proposition}

\begin{proposition}[Negative Cell Divergence]
\label{prop:negative-divergence}
Every selected-cell field satisfies
$
  \operatorname{div}_{\Delta^2}F^{(I,k)}<0,
$
where the divergence is computed in any planar coordinates on the affine
plane containing $\Delta^2$.
\end{proposition}

The first proposition excludes repelling sliding on active boundaries. The
second says that an inactive hub change can alter tangential motion but not the
normal motion. For~\eqref{eq:tie-broken-dynamics}, Assumption~\ref{ass:informal-core}(i) follows from rational branch comparisons on each supply region, (ii) from Proposition~\ref{prop:tie-broken-filippov-representation}, and (iv)--(v) from Propositions~\ref{prop:active-switching}--\ref{prop:negative-divergence} (see Appendix~\ref{app:field-jumps}).

\subsection{Finiteness and Global Point Convergence}

The remaining model-specific issue is the number of \emph{Filippov}
equilibria. Counting pointwise zeros of $f^{\rm lex}$ is insufficient because
the convex hull of two nonzero one-sided fields can contain the origin and
create a sliding equilibrium.

\begin{proposition}[Finiteness after Lexicographic Tie-Breaking]
\label{prop:tie-broken-finiteness}
For every choice of primitives satisfying Assumption~\ref{ass:demand}, the Filippov equilibrium set
$\widehat{\mathcal E}$ of \eqref{eq:tie-broken-dynamics} is finite.
\end{proposition}

The intuition is that an infinite semialgebraic equilibrium set would contain
an equilibrium arc in one stratum away from the finitely many junctions. Such an arc cannot lie inside a selected cell, because
each affine response field has at most one zero. An arc on a switching
boundary is also impossible: two-hub stationary ties are finite unless the two
hub values agree identically on an open supply region, and lexicographic
tie-breaking then removes the larger-index hub as an essential Filippov value.
On supply boundaries we use continuity from the side selecting that hub.
This verifies Assumption~\ref{ass:informal-core}(iii).

\begin{theorem}[Tie-Broken Point Convergence]
\label{thm:tie-broken-convergence}
Under Assumption~\ref{ass:demand}, every solution of the tie-broken Filippov
dynamics converges to one point
$
  \dd(t)\rightarrow\dd^\infty
  \in
  \widehat{\mathcal E}
  \subseteq
  \mathcal E.
$
Thus every limit is an MFE population state of the original ride-hailing game.
\end{theorem}

\begin{remark}[Generic Behavior of the Best-Response Inclusion]
\label{rem:best-response-generic}
For almost every point of the full-demand parameter space, optimal ties form
regular lower-dimensional switching sets, and every tied hub occurs in a
neighboring selected cell. The set of MFE population states is also finite.
The best-response inclusion then equals
$\operatorname{Fil}[f^{\rm lex}]$, so every best-response solution converges
to one MFE population state. Appendix~\ref{app:best-response-generic} gives
the formal statement and proof.
\end{remark}

\begin{corollary}[Generic Odd Number of Equilibria]
\label{cor:generic-odd-parity}
Outside a Lebesgue-null semialgebraic subset of the full-demand parameter
space, every equilibrium of the tie-broken Filippov dynamics has local index
$+1$ or $-1$. Consequently,
$
  \#\widehat{\mathcal E}
$
is odd.
\end{corollary}

Point convergence and odd parity do not imply uniqueness.

\begin{proposition}[Robust Multiplicity]
\label{prop:robust-multiplicity}
There exists a nonempty open set of full-demand primitives for which the
tie-broken Filippov dynamics have multiple equilibria, all of which are MFE
population states of the original game. In this open set, one equilibrium is an isolated unstable sliding equilibrium.
\end{proposition}

Thus lexicographic tie-breaking restores convergence but does not force a
unique MFE or make all initial states converge to the same equilibrium.

\subsection{A Primitive Regime for Unique Convergence}

We now give primitive conditions under which the convergent tie-broken dynamics
select a single equilibrium rather than one of several possible MFEs.

\begin{assumption}[Single-Oversupply Stable Regime]
\label{ass:single-oversupply}
In addition to Assumption~\ref{ass:demand}, (i) $b_i+b_j>1$ for every pair $i\ne j$;
 (ii) for every permutation $(i,k,\ell)$ of $(1,2,3)$,
$
    (r_k-r_\ell)(q_{ki}-q_{\ell i})<0.
  $
\end{assumption}

Condition~\textup{(i)} prevents two locations from being oversupplied at the
same population state. Condition~\textup{(ii)} excludes an optimal tie between the two
non-oversupplied hubs and gives a strict orientation to every remaining active
switching curve.

\begin{proposition}[Positive-Index Verification]
\label{prop:verify-positive-index}
Under Assumption~\ref{ass:single-oversupply}, every equilibrium of the tie-broken Filippov dynamics is isolated and has positive local index.
\end{proposition}

Propositions~\ref{prop:tie-broken-filippov-representation} and~\ref{prop:verify-positive-index} give strict inwardness
and positive indices, as required by Theorem~\ref{thm:abstract-global-convergence}.
Under Assumption~\ref{ass:single-oversupply}, the original best-response
and tie-broken Filippov inclusions have the same solutions.

\begin{theorem}[Unique Global Equilibrium Convergence]
\label{thm:three-unique-convergence}
Under Assumption~\ref{ass:single-oversupply}, the ride-hailing game has a
unique MFE population state $\dd^*$. Every solution of the original
best-response inclusion, equivalently every solution of the tie-broken
Filippov inclusion, satisfies
$
  \dd(t)\rightarrow\dd^*.
$
\end{theorem}

Although all theoretical results in this section are stated for three locations, most of the underlying analysis is not intrinsically planar. The Bellman-gradient, resolvent-comparison, field-jump, and divergence calculations extend directly to arbitrary finite networks. Planarity enters through the finiteness, limit-set, and index arguments used to exclude recurrent behavior and establish global convergence. Extending the convergence result to higher-dimensional networks therefore requires a higher-dimensional argument.

\noindent\textbf{Remark} (Travel Times).\enspace
\emph{In the model we studied in this paper, matched trips and idle
repositioning each take one time slot. To allow travel times to vary
between locations, we can model both as temporally extended actions
\cite{sutton1999}. In-transit states track drivers until arrival, so
longer trips delay future earnings. Direct travel costs can also be included.
If only the matching probabilities depend on the population state, the
Bellman gradient formula (Proposition~\ref{prop:bellman-gradient}) extends
to each fixed policy and supply region, and the Congestion Lemma
(Lemma~\ref{lem:congestion}) remains valid. In our experiments with this
extension, we observed no nonconvergent trajectories. The proof of
Theorem~\ref{thm:tie-broken-convergence}, however, applies the planar
criterion of Theorem~\ref{thm:abstract-L3} to the three-location tie-broken
Filippov dynamics. Even with two locations, adding one or more in-transit
states in each direction makes the population simplex at least
three-dimensional. Extending our convergence result to this setting
requires further analysis.}

\begin{figure}[t]
    \centering
    \includegraphics[width=\linewidth]{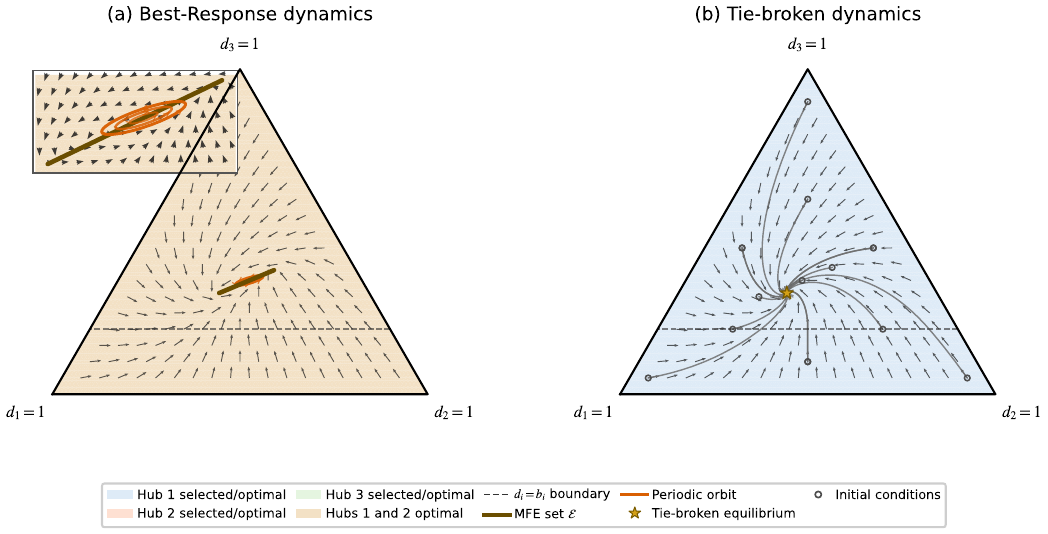}
    \caption{Best-response and tie-broken dynamics for the same primitives.
Dashed lines are supply boundaries and open circles are initial states. Colors
identify optimal or selected hubs, the brown segment is the set of MFE
population states, and the orange curves are exact periodic best-response
solutions.}
    \label{fig:phase}
\end{figure}

\section{Numerical Experiments}
\label{sec:simulation}

Figure~\ref{fig:phase} compares the best-response inclusion and the
lexicographically tie-broken dynamics for the same primitives.
Panel~(a) uses the open-tie example from
Proposition~\ref{prop:open-tie-cycle}. In the shaded region, hubs $1$ and $2$
are both optimal, so the best-response inclusion allows state-dependent mixing
between the two pure-response fields. The brown segment is the set of MFE population states, and the orange
closed curves are exact periodic best-response solutions. Hence the
best-response inclusion need not converge to the set of MFE population states.
Panel~(b) uses the same primitives under lexicographic tie-breaking. In the
open tie region, the rule selects hub $1$ throughout the interior, so the
additional mixing freedom from Panel~(a) disappears. The displayed numerical trajectories in Panel~(b) approach the equilibrium selected by the tie-broken Filippov dynamics. Appendix~\ref{app:numerics} gives the exact primitives and numerical
procedures, illustrates four equilibrium geometries of the tie-broken
Filippov dynamics, and compares the best-response and tie-broken dynamics
for the continuum and periodic examples.

\begin{figure}[t]
    \centering
    \includegraphics[width=\linewidth]{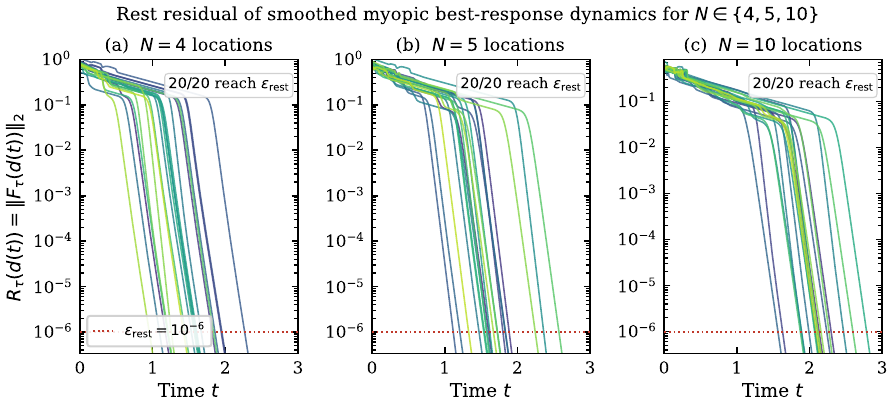}
    \caption{Higher-dimensional experiments for $N=4,5,10$. Each curve shows
    the rest residual \(R_\tau(\dd(t))=\|F_\tau(\dd(t))\|_2\) from one initial
    population state. The dotted line is the rest tolerance
    \(\epsilon_{\rm rest}=10^{-6}\).}
    \label{fig:generalN}
\end{figure}

Figure~\ref{fig:generalN} reports exploratory experiments for $N=4,5,10$.
To avoid chattering near switching surfaces, we use the softmax approximation $F_\tau=\sum_k w_k^\tau F^{(k)}$,
with weights $w_k^\tau\propto\exp(V_k^{(k)}/\tau)$,
$\tau=9/200$ and $\gamma=0.9$ (Appendix~\ref{app:softmax}).
Each curve plots the rest residual
\(
R_\tau(\dd(t))=\|F_\tau(\dd(t))\|_2.
\)
All displayed trajectories fall below the tolerance
\(\epsilon_{\rm rest}=10^{-6}\). These experiments suggest convergence to rest
points in larger networks, although we do not claim a higher-dimensional
convergence theorem.

\begin{figure}[!b]
    \centering
    \includegraphics[width=\linewidth]{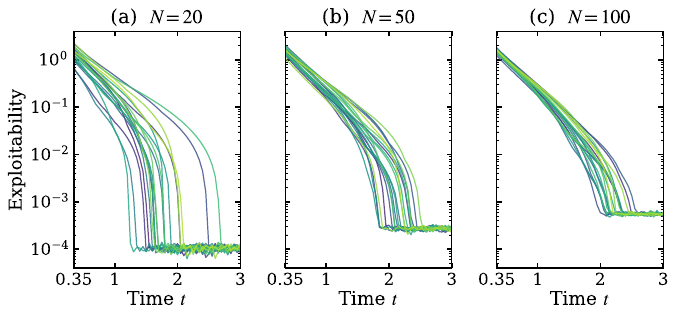}
    \caption{Unsmoothed tie-broken dynamics. Each panel shows the
    exploitability of the reconstructed policy for twenty initial
    population states.}
    \label{fig:unsmoothed}
\end{figure}

At a rest point $\dd$ of $F_\tau$, the softmax policy
$\pi_{ij}=w_j^\tau(\dd)$ leaves $\dd$ invariant. For $(\dd,\pi)$ to be
an MFE, $\pi$ must also be optimal. The \emph{exploitability} of $\pi$
at $\dd$ is the largest gain, over all starting locations, from
switching to a best response,
\[
  \operatorname{Expl}(\dd,\pi)
  =\bigl\|\mathbf V(\dd)-(\mathbf I-\gamma P^{(\pi)}(\dd))^{-1}
  \mathbf g(\dd)\bigr\|_\infty.
\]
In separate experiments, exploitability at the computed rest points
fell with each reduction in $\tau$ (see Appendix~\ref{app:sweep}).

For the unsmoothed tie-broken dynamics, we ask whether a nearly
optimal policy can sustain the observed state $\dd$. If $S(\dd)>0$ and all unmatched
drivers use the same distribution, stationarity $H(\dd,\pi)=\dd$ in
\eqref{eq:H-state-dependent} gives
\[
  \pi_{ij}=\frac{d_j-\sum_{\ell}\min\{d_\ell,b_\ell\}q_{\ell j}}{S(\dd)}.
\]
Figure~\ref{fig:unsmoothed} shows that the exploitability of this
policy falls and remains small for $N=20,50,100$
(see Appendix~\ref{app:euler}).

\section{Conclusion}
\label{sec:conclusion}

We studied whether decentralized myopic learning converges in a ride-hailing
mean-field game. A fixed tie-breaking rule coordinates agents' choices when
several hubs are simultaneously optimal. In the three-location model, the
resulting tie-broken Filippov dynamics converge for every set of primitives
satisfying full demand. The original best-response dynamics can fail to
converge because unrestricted mixing among persistently indifferent choices
may generate cycles. This obstruction is nongeneric, however. For almost every
point of the full-demand parameter space, ties occur only on regular
lower-dimensional switching sets, the original and tie-broken Filippov
inclusions coincide, and every best-response trajectory converges to an MFE
population state. Thus, in the three-location model, coordination in optimal-hub
selection is generically unnecessary for convergence.

This distinction suggests a broader lesson for multi-agent learning.
Decentralization itself need not prevent convergence when all agents
myopically optimize. The main difficulty is instead persistent indifference,
which gives the population enough freedom to select state-dependent mixtures.
Our higher-dimensional experiments use a softmax response rule with a common
temperature (Figure~\ref{fig:generalN}) and lexicographic tie-breaking
without smoothing (Figure~\ref{fig:unsmoothed}). Both rules coordinate hub selection.
We conjecture that this coordination is not essential generically: in arbitrary
finite networks, myopic best-response learning should converge for almost every
choice of primitives even without a common tie-breaking or smoothing rule.
Establishing this conjecture requires extending the planar limit-set argument
to higher-dimensional population dynamics and identifying the structural
mechanism that replaces planar separation and index theory.

\section*{Acknowledgments}
This work was supported in part by the National Natural Science Foundation of China under Grant~72501248.

\twocolumn[
\begin{center}
    \LARGE \textbf{Appendix for\\
    Myopic Best-Response Dynamics in Ride-Hailing Mean-Field Games:\\
Convergence, Multiplicity, and Uniqueness}
\end{center}
\vspace{2em}
]
\appendix
\section{Proofs and Details for Section~\ref{sec:model}}
\label{app:model-proofs}

This appendix develops the model-side foundations in the same order as the
construction in Section~\ref{sec:model}. We first establish well-posedness of
the Bellman problem and characterize optimal hubs through the branch values.
We then prove existence of an MFE and the basic regularity and invariance
properties of the population dynamics. After these general results, we verify
the exact periodic counterexample that motivates tie-breaking. The appendix
ends with the affine cell representation used throughout the three-location
analysis in Appendix~\ref{app:switching-geometry-proofs}.

\subsection{Bellman Equation and Branch Values}

The first two proofs concern individual optimization. Proposition~\ref{prop:value}
shows that the frozen-state Bellman problem is well defined and varies
continuously with the population state. Lemma~\ref{lem:branch-characterization}
then replaces the maximization in that Bellman equation by finitely many linear
branch systems and identifies the optimal hubs from their diagonal values.

\begin{proof}[Proof of Proposition~\ref{prop:value}]
Fix \(\dd\in\Delta^{N-1}\). Define
\(T_{\dd}:\mathbb R^N\to\mathbb R^N\) by
\[
\begin{aligned}
  (T_{\dd}\mathbf v)_i
  &=
  g_i(\dd)
  +
  \gamma m_i(\dd)\sum_{j\in\N}q_{ij}v_j \\
  &\quad
  +
  \gamma\bigl(1-m_i(\dd)\bigr)
  \max_{a\in\N}v_a.
\end{aligned}
\]
For any \(\mathbf v,\mathbf w\in\mathbb R^N\),
\[
\begin{aligned}
  |(T_{\dd}\mathbf v)_i-(T_{\dd}\mathbf w)_i|
  &\le
  \gamma m_i(\dd)
  \sum_j q_{ij}|v_j-w_j| \\
  &\;
  +
  \gamma\bigl(1-m_i(\dd)\bigr)
  \left|\max_a v_a-\max_a w_a\right| \\
  &\le
  \gamma\|\mathbf v-\mathbf w\|_\infty .
\end{aligned}
\]
Thus \(T_{\dd}\) is a \(\gamma\)-contraction. Banach's fixed-point theorem
gives a unique fixed point, which is the unique solution of
\eqref{eq:optimal-bellman}. Since \(T_{\dd}\) maps
\(\mathbb R_{\ge0}^N\) into itself, value iteration from \(\mathbf0\) gives
\[
  \mathbf V(\dd)\ge0.
\]

To prove continuity, let \(\dd^n\to\dd\). Using the fixed-point equations,
\begingroup
\setlength{\medmuskip}{2mu} \setlength{\thickmuskip}{3mu}
\[
\begin{aligned}
  &\|\mathbf V(\dd^n)-\mathbf V(\dd)\|_\infty\\
  &\,\leq\| T_{\dd^n}\mathbf V(\dd^n)- T_{\dd^n}\mathbf V(\dd)\|_\infty+\| T_{\dd^n}\mathbf V(\dd)-T_{\dd}\mathbf V(\dd)\|_\infty\\
  &\,\leq
  \gamma
  \|\mathbf V(\dd^n)-\mathbf V(\dd)\|_\infty +
  \|T_{\dd^n}\mathbf V(\dd)
    -T_{\dd}\mathbf V(\dd)\|_\infty .
\end{aligned}
\]
\endgroup
Therefore,
\[
  \|\mathbf V(\dd^n)-\mathbf V(\dd)\|_\infty
  \le
  \frac{
    \|T_{\dd^n}\mathbf V(\dd)
      -T_{\dd}\mathbf V(\dd)\|_\infty
  }{1-\gamma}.
\]
Because \(b_i>0\), the functions \(m_i(\dd)\) and \(g_i(\dd)\) are
continuous on the simplex, including at \(d_i=0\). The numerator therefore
converges to zero, proving continuity of \(\mathbf V\).
\end{proof}

\begin{proof}[Proof of Lemma~\ref{lem:branch-characterization}]
If \(V_k^{(k)}=\max_\ell V_\ell^{(k)}\), then the linear branch equation
for \(\mathbf V^{(k)}\) is exactly the Bellman equation
\eqref{eq:optimal-bellman}. Uniqueness in Proposition~\ref{prop:value} gives
\(\mathbf V^{(k)}=\mathbf V\), and hence \(k\in K(\dd)\). Conversely, if
\(k\in K(\dd)\), substituting \(V_k=\max_\ell V_\ell\) into the Bellman
equation gives the branch equation for hub \(k\). Its unique solution is
\(\mathbf V^{(k)}\), so \(\mathbf V=\mathbf V^{(k)}\).

To prove \eqref{eq:best-hubs-from-branch-values}, fix \(\dd\) and write
\[
  \mathbf m:=(m_1(\dd),\ldots,m_N(\dd)),
  \qquad
  \mathbf g:=\mathbf g(\dd).
\]
Recall that \(Q=(q_{ij})\) is the row-stochastic passenger-destination
matrix, so \(Q\mathbf 1=\mathbf 1\).

For the pure choice of hub \(k\), the branch equation is
\[
  \mathbf V^{(k)}
  =
  \mathbf g+\gamma \operatorname{diag}(\mathbf m)Q\mathbf V^{(k)}
  +\gamma(\mathbf 1-\mathbf m)V_k^{(k)}.
\]
Hence
\[
  \mathbf V^{(k)}
  =
  \mathbf z+\boldsymbol\alpha V_k^{(k)},
\]
where
\[ \begin{aligned} & \mathbf z := \bigl(\mathbf I-\gamma\operatorname{diag}(\mathbf m)Q\bigr)^{-1}\mathbf g,\\ &\boldsymbol\alpha := \gamma \bigl(\mathbf I-\gamma\operatorname{diag}(\mathbf m)Q\bigr)^{-1} (\mathbf 1-\mathbf m). \end{aligned} \]

Since \(Q\) is row-stochastic and \(0\le m_i\le1\),
\(\|\operatorname{diag}(\mathbf m)Q\|_\infty\le1\). Therefore
\[
  (\mathbf I-\gamma \operatorname{diag}(\mathbf m)Q)^{-1}
  =
  \sum_{t=0}^{\infty}\gamma^t(\operatorname{diag}(\mathbf m)Q)^t
\]
is well defined and nonnegative. In particular,
\(\boldsymbol\alpha\ge0\). Moreover, using \(Q\mathbf1=\mathbf1\),
\begingroup
\setlength{\medmuskip}{2mu} \setlength{\thickmuskip}{3mu}
\[
\begin{aligned}
  \boldsymbol\alpha
  &=
  (\mathbf I-\gamma \operatorname{diag}(\mathbf m)Q)^{-1}
  \bigl[
    (\mathbf I-\gamma \operatorname{diag}(\mathbf m)Q)\mathbf1-(1-\gamma)\mathbf1
  \bigr] \\
  &=
  \mathbf1-(1-\gamma)
  (\mathbf I-\gamma\operatorname{diag}(\mathbf m)Q)^{-1}\mathbf1.
\end{aligned}
\]
\endgroup
Thus \(\alpha_i<1\) for every \(i\).

Taking component \(k\) in
\(\mathbf V^{(k)}=\mathbf z+\boldsymbol\alpha V_k^{(k)}\) gives
\[
  V_k^{(k)}
  =
  \frac{z_k}{1-\alpha_k}.
\]
Similarly,
\[
  z_\ell=(1-\alpha_\ell)V_\ell^{(\ell)}
\]
for every \(\ell\). Therefore
\[
\begin{aligned}
  V_\ell^{(k)}-V_k^{(k)}
  &=
  z_\ell+\alpha_\ell V_k^{(k)}-V_k^{(k)}\\
  &=
  (1-\alpha_\ell)
  \bigl(V_\ell^{(\ell)}-V_k^{(k)}\bigr).
\end{aligned}
\]
Because \(1-\alpha_\ell>0\), hub \(k\) maximizes the components of
\(\mathbf V^{(k)}\) if and only if \(V_k^{(k)}\) is maximal among the
diagonal branch values \(V_\ell^{(\ell)}\). Combining this observation with
the first part of the lemma yields
\[
  K(\dd)
  =
  \argmax_{k\in\mathcal N}V_k^{(k)}(\dd).
\]
\end{proof}

\subsection{Existence of Mean-Field Equilibrium}

We next combine the Bellman continuity established above with a fixed-point
argument. The regularity lemma provides the closed-graph and convexity
properties needed for Kakutani's theorem, after which MFE existence follows
from invariance of the event-epoch population update.

\begin{lemma}[Regularity of the Best-Response Correspondence]
\label{lem:br-regularity}
The correspondence \(\mathrm{BR}:\Delta^{N-1}\rightrightarrows\mathcal A\)
has nonempty compact convex values and a closed graph.
\end{lemma}

\begin{proof}
For a fixed state, \(\mathrm{BR}(\dd)\) is the product of simplexes whose
supports are contained in the nonempty set \(K(\dd)\); hence it is nonempty,
compact, and convex. To prove closedness, let
\(\dd^n\to\dd\), \(\pi^n\to\pi\), and
\(\pi^n\in\mathrm{BR}(\dd^n)\). If \(\pi_{ia}>0\), then
\(\pi^n_{ia}>0\) for all sufficiently large \(n\), so
\(a\in K(\dd^n)\). Continuity of the Bellman value from
Proposition~\ref{prop:value} gives \(a\in K(\dd)\). Thus
\(\pi\in\mathrm{BR}(\dd)\).
\end{proof}

\begin{proof}[Proof of Proposition~\ref{prop:existence}]
Define
\[
  \Psi(\dd)
  :=
  \{H(\dd,\pi):\pi\in\mathrm{BR}(\dd)\}.
\]
For every \((\dd,\pi)\), the components of \(H(\dd,\pi)\) are nonnegative
and
\[
  \sum_jH_j(\dd,\pi)
  =
  \sum_i\min\{d_i,b_i\}
  +\sum_i(d_i-b_i)_+
  =1.
\]
Hence \(\Psi\) maps the simplex into itself. Lemma~\ref{lem:br-regularity}
and affinity of \(H(\dd,\cdot)\) imply that \(\Psi\) has nonempty compact
convex values. Joint continuity of \(H\), together with the closed graph of
\(\mathrm{BR}\), implies that \(\Psi\) has a closed graph and is therefore
upper hemicontinuous. The simplex is nonempty, compact, and convex, so all hypotheses of
Kakutani's fixed-point theorem are satisfied. It yields
\(\dd^*\in\Psi(\dd^*)\). Thus there is
\(\pi^*\in\mathrm{BR}(\dd^*)\) with
\(H(\dd^*,\pi^*)=\dd^*\), so \((\dd^*,\pi^*)\) is an MFE.
\end{proof}

\subsection{Properties of the Population Dynamics}
\label{app:dynamics}

Only a short model-specific verification is needed to invoke the standard
existence theory for differential inclusions. The essential observations are
that the event-epoch update $H(\dd,\pi)$ is itself a probability distribution
and that the continuous-time velocity is $H(\dd,\pi)-\dd$.

\begin{proposition}[Basic Properties of the Best-Response Dynamics]
\label{prop:basic}
The correspondence $\mathcal F$ is upper hemicontinuous with nonempty compact
convex values. The best-response inclusion admits a global solution from every
initial state, and every solution starting in the simplex remains there. Under
Assumption~\ref{ass:demand}, every solution enters
$\operatorname{int}(\Delta^{N-1})$ immediately, and every admissible velocity
is strictly inward on the boundary. Moreover, $0\in\mathcal F(\dd^*)$ if and
only if $\dd^*$ is an MFE population state.
\end{proposition}

\begin{proof}[Proof of Proposition~\ref{prop:basic}]
Lemma~\ref{lem:br-regularity} and continuity of
$(\dd,\pi)\mapsto F^{(\pi)}(\dd)$ imply that $\mathcal F$ has nonempty compact
convex values and a closed graph, hence is upper hemicontinuous. For every
$\dd\in\Delta^{N-1}$ and $v\in\mathcal F(\dd)$, there is
$\pi\in\mathrm{BR}(\dd)$ such that $v=H(\dd,\pi)-\dd$. Since
$H(\dd,\pi)\in\Delta^{N-1}$,
\[
  \sum_jv_j=0,
  \qquad
  v_j\ge0\quad\text{whenever }d_j=0.
\]
Thus every admissible velocity lies in the tangent cone of the simplex. The
standard existence and viability theorem for upper-hemicontinuous differential
inclusions with nonempty compact convex values gives a local solution in the
simplex; see \citet[Chapter~2, Section~7]{filippov1988} or
\citet[Theorem~4.2.1]{aubin1984}.

The simplex is invariant for every solution. Indeed,
$\sum_j\dot d_j=0$ almost everywhere, and
\[
  \dot d_j+d_j\ge0.
\]
The integrating-factor formula gives
\[
  d_j(t)\ge e^{-t}d_j(0)\ge0.
\]
The velocity correspondence is bounded on the compact simplex, so the
standard continuation theorem extends every maximal solution to all
$t\ge0$.

Under full demand, $H_j(\dd,\pi)>0$ for every state, policy, and coordinate:
choose any $i$ with $d_i>0$ and use
$\min\{d_i,b_i\}q_{ij}>0$. Hence
$\dot d_j+d_j>0$ almost everywhere, and the integrating-factor formula yields
$d_j(t)>0$ for every $t>0$. At a boundary state, every zero coordinate has
$v_j=H_j(\dd,\pi)>0$. Thus $v$ lies in the relative interior of the tangent
cone, equivalently it has negative inner product with every nonzero outward
supporting normal. This is the asserted strict inwardness.

Finally,
\[
  0\in\mathcal F(\dd^*)
  \Longleftrightarrow
  H(\dd^*,\pi^*)=\dd^*
  \text{ for some }\pi^*\in\mathrm{BR}(\dd^*),
\]
which is exactly the definition of an MFE population state.
\end{proof}

\begin{remark}
The upper-hemicontinuity, existence, invariance, continuation, and
rest-point/MFE statements do not use full demand. Even immediate interior
entry follows under the weaker assumption that $Q$ is irreducible. To see
this, let $\underline m_i:=\min\{1,b_i\}$ and
$A:=\operatorname{diag}(\underline{\mathbf m})Q$. Then
\[
  \dot\dd\ge (A^\top-\mathbf I)\dd
\]
coordinatewise along every solution. The matrix $A^\top-\mathbf I$ is an
irreducible Metzler matrix, so its exponential is strictly positive for every
positive time; comparison therefore gives $\dd(t)>0$ for all $t>0$. Full
demand is retained because it gives the simple pointwise strict-inward
boundary condition used by the index argument and is also used in the
unconditional finiteness proof.
\end{remark}

\begin{proof}[Proof of Proposition~\ref{prop:tie-broken-filippov-representation}]
On every full-dimensional selected cell, $f^{\rm lex}=F^{(k)}$ for the
selected hub $k$. Since each pure-response field is continuous, Filippov's
definition gives exactly the convex hull in
\eqref{eq:tie-broken-representation}. For a finite cell complex this also
implies that $\widehat{\mathcal F}$ is upper hemicontinuous with nonempty
compact convex values.

If hub $k$ is essential at $\dd$, it is selected along a sequence converging
to $\dd$. Continuity of the Bellman values then gives $k\in K(\dd)$. Hence
every essential velocity belongs to the best-response convex hull and
\[
  \widehat{\mathcal F}(\dd)\subseteq\mathcal F(\dd).
\]
All remaining claims follow from Proposition~\ref{prop:basic}: the smaller
correspondence satisfies the same tangent-cone and coordinate inequalities,
so its solutions exist globally and remain in the simplex; under full demand
they enter the interior immediately and are strictly inward on the boundary.
Finally, $0\in\widehat{\mathcal F}(\dd)$ implies
$0\in\mathcal F(\dd)$, so $\dd$ is an MFE population state.
\end{proof}

\subsection{The Open-Tie Periodic Counterexample}\label{app:open-tie-counterexample}

We now turn from general well-posedness to the obstruction that motivates
lexicographic tie-breaking. The construction first creates an open region on
which two hubs are optimal, and then chooses a state-dependent mixing weight
that sustains an exact periodic orbit. The last step verifies that the orbit
does not approach the set of MFE population states.

\begin{proof}[Proof of Proposition~\ref{prop:open-tie-cycle}]
Take
\[
  \gamma=\frac12,
  \qquad
  \mathbf b=\left(1,1,\frac15\right),
  \qquad
  \mathbf r=\left(\frac{21}{20},\frac75,\frac1{10}\right),
\]
\[\renewcommand{\arraystretch}{1.6}
  Q=
  \begin{pmatrix}
    \frac9{20}&\frac9{20}&\frac1{10}\\
    \frac1{10}&\frac1{10}&\frac45\\
    \frac25&\frac25&\frac15
  \end{pmatrix}.
\]
On the open region
$\{\dd\in\operatorname{int}(\Delta^2):d_3>1/5\}$, locations $1$ and $2$
are undersupplied and location $3$ is oversupplied. Hence
\[
  m_1=m_2=1,
  \qquad
  m_3=\frac{1}{5d_3}.
\]
A direct substitution into the Bellman equation shows that
\[
  \mathbf V(\dd)=(2,2,1)
  \qquad
  \text{whenever }d_3>\frac15.
\]
Indeed, the first two rows give \(2\), while the third row gives
\[
  \frac{m_3}{10}
  +\frac{m_3}{2}
  \left(\frac25\,2+\frac25\,2+\frac15\right)
  +(1-m_3)
  =1.
\]
Therefore
\[
  K(\dd)=\{1,2\}
  \qquad
  \text{whenever }d_3>\frac15.
\]

Let \(u(t)\in[0,1]\) be the weight placed on hub \(1\), and write
\[
  x=d_1,
  \qquad
  z=d_3,
  \qquad
  d_2=1-x-z.
\]
The population dynamics become
\begin{equation}\label{eq:open-tie-controlled-system}
\begin{aligned}
  \dot x
  &=
  \frac9{50}
  -\frac{13}{20}x
  -\frac1{10}z
  +u(t)\left(z-\frac15\right),\\
  \dot z
  &=
  \frac{21}{25}
  -\frac7{10}x
  -\frac95z.
\end{aligned}
\end{equation}

Prescribe a small sinusoidal oscillation of the third coordinate. The second
equation then determines the first coordinate, and the first equation determines
the mixing weight. The amplitude is chosen small enough that all coordinates
remain positive,
\(d_3>1/5\), and the resulting weight stays strictly between zero and one.

For \(\alpha=7/500\), define
\[
\begin{aligned}
  z_\alpha(t)&=\frac7{20}+\alpha\cos t,\\
  x_\alpha(t)&=\frac3{10}
  +\frac{10}{7}\alpha\sin t
  -\frac{18}{7}\alpha\cos t.
\end{aligned}
\]
The second equation in \eqref{eq:open-tie-controlled-system} holds exactly.
Define
\begin{equation}\label{eq:open-tie-control}
  u_\alpha(t)
  :=
  \frac{
    490\alpha\sin t-20\alpha\cos t+7
  }{
    7(20\alpha\cos t+3)
  }.
\end{equation}
Then the first equation also holds exactly. The denominator in
\eqref{eq:open-tie-control} is positive. Moreover,
\[
  490\alpha\sin t-20\alpha\cos t+7
  \ge
  7-\alpha\sqrt{490^2+20^2}>0,
\]
and
\[
\begin{aligned}
    & 7(20\alpha\cos t+3)
  -
  \bigl(490\alpha\sin t-20\alpha\cos t+7\bigr)\\
 &\quad \ge
  14-\alpha\sqrt{490^2+160^2}>0.
\end{aligned}
\]
Thus \(0<u_\alpha(t)<1\) for all \(t\). The amplitudes also give the explicit bounds
\[
\begin{aligned}
     &d_1(t)\ge \frac3{10}-\frac{\alpha}{7}\sqrt{424}>0,
  \\
  &d_2(t)\ge \frac7{20}-\frac{\alpha}{7}\sqrt{221}>0,
\\
 & d_3(t)\ge\frac7{20}-\alpha>\frac15.
\end{aligned}
\]
Thus the whole curve remains in the open value-tie region. Hence
$\bigl(x_\alpha(t),1-x_\alpha(t)-z_\alpha(t),z_\alpha(t)\bigr)$ is an exact nonconstant
$2\pi$-periodic solution of the best-response inclusion.

Every MFE in the open value-tie region must satisfy the third stationarity equation
\[
  \frac{21}{25}-\frac7{10}d_1-\frac95d_3=0.
\]
Along the periodic orbit, this residual equals $-\alpha\sin t$, which is
nonzero, for example, at $t=\pi/2$. The set of MFE population states is closed:
if $\dd^n\to\dd$ and $0\in\mathcal F(\dd^n)$, upper hemicontinuity of
$\mathcal F$ gives $0\in\mathcal F(\dd)$. Hence the recurring
non-equilibrium state at $t=\pi/2$ has positive distance from the set of MFE population states.
It returns every $2\pi$, so that distance cannot converge to zero.
\end{proof}

\subsection{Piecewise-Affine Cell Algebra}

The preceding results establish the model and its dynamics. The remaining
lemma records the cellwise affine structure needed later. It identifies the
Jacobian on each supply region, verifies tangency to the simplex, and shows
that the global pure-response field is continuous across supply boundaries.

\begin{lemma}[Cell Representation]\label{lem:cell-representation}
Fix a supply region \(R_I\) and a pure-response choice \(k\). On
\(R_I\), the field \(F^{(I,k)}\) is affine and has Jacobian
\begin{equation}\label{eq:jacobian-cell}
  J^{(I,k)}_{j\ell}
  =
  \frac{\partial F^{(I,k)}_j}{\partial d_\ell}
  =
  \begin{cases}
    q_{\ell j}-\mathbf 1\{j=\ell\},
    & \ell\notin I,\\[1mm]
    \mathbf 1\{j=k\}-\mathbf 1\{j=\ell\},
    & \ell\in I.
  \end{cases}
\end{equation}
Equivalently,
\[
  J^{(I,k)}
  =
  (A^{(I,k)})^\top-\mathbf I,
\]
where $A^{(I,k)}$ is row-stochastic, with row $\ell$ equal to
$q_{\ell\cdot}$ when $\ell\notin I$, and equal to $e_k^\top$ when
$\ell\in I$; here $e_k$ is the $k$-th standard basis vector. In particular,
\[
  \sum_{j\in\N}J^{(I,k)}_{j\ell}=0
  \qquad
  \forall\ell\in\N,
\]
so the Jacobian maps $T\Delta^{N-1}$ into itself. In addition,
$\sum_jF_j^{(I,k)}(\dd)=0$ on $R_I$, and hence the affine field is tangent to
the simplex. For a fixed pure
repositioning choice \(k\), the affine representations from adjacent supply
regions agree on their common supply boundary. Hence the global field
\(F^{(k)}\) is continuous across every boundary \(d_i=b_i\).
\end{lemma}

\begin{proof}
On \(R_I\),
\[
  \min\{d_i,b_i\}
  =
  \begin{cases}
    d_i,&i\notin I,\\
    b_i,&i\in I,
  \end{cases}
\]
and
\[
  (d_i-b_i)_+
  =
  \begin{cases}
    0,&i\notin I,\\
    d_i-b_i,&i\in I.
  \end{cases}
\]
Substituting these expressions into
\eqref{eq:pure-hub-flow-global} gives
\eqref{eq:pure-hub-flow-region}. Differentiating with respect to
\(d_\ell\) yields \eqref{eq:jacobian-cell}.

Define \(A^{(I,k)}\) row by row as in the statement. Then
\[
  J^{(I,k)}=(A^{(I,k)})^\top-\mathbf I.
\]
Since \(A^{(I,k)}\) is row-stochastic, every column of
\((A^{(I,k)})^\top-\mathbf I\) sums to zero, so the Jacobian maps
$T\Delta^{N-1}$ into itself. Directly summing the population-flow formula and
using $\sum_jq_{ij}=1$ gives
\begingroup
\setlength{\medmuskip}{1mu} \setlength{\thickmuskip}{1.5mu} \setlength{\thinmuskip}{1mu}
\[
  \sum_jF_j^{(I,k)}(\dd)
  =\sum_i\min\{d_i,b_i\}+\sum_i(d_i-b_i)_+-\sum_jd_j=0.
\]
\endgroup
Therefore \(F^{(I,k)}\) is tangent to the simplex.

It remains to verify compatibility across supply boundaries. Suppose that
the closures of \(R_I\) and \(R_{I\cup\{i\}}\) meet at a point satisfying \(d_i=b_i\).
In the representation associated with \(R_I\), location \(i\) contributes
\[
  d_i q_{ij}=b_i q_{ij}
\]
to component \(j\). In the representation associated with
\(R_{I\cup\{i\}}\), its passenger-flow and repositioning contributions are
\[
  b_i q_{ij}
  \qquad\text{and}\qquad
  (d_i-b_i)\mathbf 1\{j=k\}=0,
\]
respectively. Thus the two affine representations agree on
\(d_i=b_i\). Therefore the global pure-response field \(F^{(k)}\) is
continuous across supply boundaries.
\end{proof}

\section{Proofs and Details for Section~\ref{sec:planar-filippov}}
\label{app:planar-filippov}

This appendix proves the planar convergence and index results. Standard
compactness and continuation facts are taken from Filippov's general theory.
The paper-specific argument begins with a one-way local transversal and a
cell-by-cell Gauss--Green identity: negative divergence in the open cells and
non-repelling jumps across switching arcs exclude every finite closed graph of
ordinary and sliding trajectory arcs. Filippov's planar limit-set theorem then
reduces a bounded nonconvergent trajectory to a graph of equilibria and
connecting trajectories, which is ruled out by the transversal argument. The
final subsections use Filippov's multivalued rotation to define the local index
and establish global index balance.

\subsection{Local Filippov Geometry}

We first record the finite-cell form of the Filippov map and the local
transversal property used in the limit-set argument.

\begin{lemma}[Essential incident fields]
\label{lem:abstract-essential-representation}
For every $x\in U$, the Filippov value $G(x)$ is the convex hull of the values
$f_\beta(x)$ over the full-dimensional cells $C_\beta$ whose closure contains
$x$.  Equivalently, these are the cells that meet every neighborhood of $x$ in
a set of positive planar measure.  Values assigned only on the switching set
do not affect $G(x)$.
\end{lemma}

\begin{proof}
Each affine formula $f_\beta$ extends continuously to
$\overline{C_\beta}$.  If $x\in\overline{C_\beta}$, then the open cell
$C_\beta$ has positive area in every sufficiently small neighborhood of $x$,
and values of the field from that cell converge to $f_\beta(x)$.  Such a limit
value cannot be removed by deleting a null set in
\eqref{eq:abstract-filippov}.  Conversely, a cell whose closure does not
contain $x$ is absent from some neighborhood of $x$ and contributes no limit
value.  Only finitely many cells are involved, so their convex hull is already
compact and equals $G(x)$.
\end{proof}

\begin{lemma}[Compactness of bounded solution families]
\label{lem:compact-solution-family}
Let $T>0$.  Every sequence of Filippov solutions
$x_n:[0,T]\to D$ has a uniformly convergent subsequence, and every uniform
limit of such a subsequence is again a Filippov solution.
\end{lemma}

\begin{proof}
Since $G$ is upper hemicontinuous with compact values and $D$ is compact,
there is $M<\infty$ such that
\[
  \|v\|\le M
  \qquad
  \forall x\in D,\quad \forall v\in G(x).
\]
Every solution is therefore $M$-Lipschitz.  Arzel\`a--Ascoli gives a uniformly
convergent subsequence.  Closure of the solution set under uniform convergence
for upper-hemicontinuous differential inclusions with nonempty compact convex
values implies that the limit still satisfies
$\dot x(t)\in G(x(t))$ almost everywhere.  This is one of the basic solution
properties used in \citet[Chapter~3, Section~12]{filippov1988}; see also
\citet[Chapter~1, Section~4]{aubin1984}.
\end{proof}

\begin{lemma}[One-way local transversal]
\label{lem:one-way-transversal}
If $p\in D\setminus\operatorname{Eq}(G)$, then there are a unit vector $\nu_p$, a
constant $c_p>0$, and a neighborhood $U_p$ such that
\[
  \langle\nu_p,v\rangle\ge c_p
  \qquad
  \forall x\in U_p,\quad \forall v\in G(x).
\]
Consequently, a sufficiently short line segment in $U_p$ orthogonal to
$\nu_p$ can be crossed by a Filippov solution only in the direction of
increasing $\langle\nu_p,x\rangle$.
\end{lemma}

\begin{proof}
The compact convex set $G(p)$ does not contain the origin.  Strict separation
therefore gives a unit vector $\nu_p$ and $2c_p>0$ such that
\[
  \langle\nu_p,v\rangle\ge2c_p
  \qquad
  \forall v\in G(p).
\]
Upper hemicontinuity gives the same inequality with $c_p$ in place of $2c_p$
throughout a sufficiently small neighborhood $U_p$.  Along every solution
that remains in $U_p$,
\[
  \frac{\dif}{\dif t}\langle\nu_p,x(t)\rangle
  =\langle\nu_p,\dot x(t)\rangle
  \ge c_p
\]
for almost every $t$.  The scalar coordinate
$\langle\nu_p,x(t)\rangle$ is therefore strictly increasing, which proves the
one-way crossing property.
\end{proof}

\subsection{Piecewise Gauss--Green Identity and the Bendixson Argument}

At a regular switching arc $\Sigma$, orient the unit normal $n$ from the
minus cell to the plus cell and write
\[
  a_-:=\langle f_-,n\rangle,
  \qquad
  a_+:=\langle f_+,n\rangle.
\]
A \emph{trajectory arc} is a portion of a Filippov trajectory, possibly
including a regular sliding portion. At an infinite time endpoint we require
convergence to an equilibrium. A \emph{closed trajectory graph} is a finite
union of trajectory arcs and their endpoints in $D$ that contains a simple
closed curve. Examples include homoclinic loops and finite heteroclinic cycles.

\begin{lemma}[Piecewise Gauss--Green identity]
\label{lem:piecewise-green}
Under Assumption~\ref{ass:informal-core}, let $\Gamma$ be a simple closed
curve in a closed trajectory graph and $\Omega$ its bounded interior. Then
\begin{equation}
\label{eq:green}
\begin{aligned}
  \int_\Gamma
  \langle f_{\rm in},n_\Omega\rangle\,\dif\ell
  &=
  \sum_\beta
  \iint_{\Omega\cap C_\beta}
  \operatorname{div}f_\beta\,\dif A\\
  &\quad+
  \sum_{\Sigma\subset\operatorname{int}(\Omega)}
  \int_\Sigma(a_+-a_-)\,\dif\ell .
\end{aligned}
\end{equation}
Here $n_\Omega$ is the outward unit normal to $\Gamma$, defined almost
everywhere, and $f_{\rm in}$ is the one-sided cell field incident from inside
$\Omega$.  The second sum is taken over the regular switching-arc pieces in
the interior of $\Omega$; continuous interfaces contribute zero.
\end{lemma}

\begin{proof}
By semialgebraicity, the switching set splits into finitely many points and
smooth arcs on which each normal velocity has constant sign, possibly zero.
If both have the same nonzero sign, trajectories cross transversally.
Otherwise $a_-\ge0\ge a_+$ and a trajectory reaching the arc stays on it
locally. Each field either points toward the arc or is tangent along it and
thus preserves it by uniqueness. The trace is therefore locally piecewise
$C^1$ except at the finitely many splitting points and equilibria.

To allow for switches accumulating at these points, excise disks of radius
$\rho$ about them. For almost every small $\rho$, the circles meet the smooth
pieces transversally and avoid their endpoints. By compactness, cutting along
the switching arcs now gives finitely many pieces. Write $\Omega$ and
$\Gamma$ temporarily for the truncated domain and its boundary.

For a cell piece $P\subset\Omega\cap C_\beta$,
\[
  \iint_P\operatorname{div}f_\beta\,\dif A
  =
  \int_{\partial P}\langle f_\beta,n_P\rangle\,\dif\ell,
\]
where $n_P$ is the outward normal of $P$.  Sum this identity over all cell
pieces.  A portion of the outer boundary $\Gamma$ occurs only once, with the
field incident from inside $\Omega$, and therefore contributes
$\langle f_{\rm in},n_\Omega\rangle$.

Consider an internal switching arc and orient $n$ from its minus cell to its
plus cell.  The outward normal of the minus-side piece is $n$, whereas the
outward normal of the plus-side piece is $-n$.  The two internal boundary
terms therefore add to
\[
  \langle f_-,n\rangle+
  \langle f_+,-n\rangle
  =a_--a_+.
\]
Thus
\[
\begin{aligned}
  \sum_\beta
  \iint_{\Omega\cap C_\beta}
  \operatorname{div}f_\beta\,\dif A
  &=
  \int_\Gamma
  \langle f_{\rm in},n_\Omega\rangle\,\dif\ell\\
  &\quad+
  \sum_{\Sigma\subset\operatorname{int}(\Omega)}
  \int_\Sigma(a_--a_+)\,\dif\ell.
\end{aligned}
\]
The flux across the circular cuts is $O(\rho)$ since the fields are bounded.
The semialgebraic switching arcs have finite length, so both sums converge
as $\rho\downarrow0$. Passing to the limit and rearranging gives
\eqref{eq:green}.
\end{proof}

\begin{lemma}[No closed trajectory graph]
\label{lem:no-closed-trajectory-graph}
Under Assumption~\ref{ass:informal-core}, no closed trajectory graph exists.
In particular, there is no nonconstant periodic Filippov solution.
\end{lemma}

\begin{proof}
Suppose that a closed trajectory graph contains a simple closed curve
$\Gamma$, and let $\Omega$ be its bounded interior.  Since $\Omega$ has
positive area and the switching set has zero planar measure,
\[
  \sum_\beta
  \iint_{\Omega\cap C_\beta}
  \operatorname{div}f_\beta\,\dif A<0.
\]
The non-repelling jump condition gives $a_--a_+\ge0$, or equivalently
$a_+-a_-\le0$, on every regular switching arc.  Hence the right-hand side of
\eqref{eq:green} is strictly negative.

We now examine the boundary flux.  On a portion of $\Gamma$ contained in an
open cell, the incident field is tangent to the trajectory arc, so
\[
  \langle f_{\rm in},n_\Omega\rangle=0.
\]
Suppose a positive-length portion of $\Gamma$ lies on a regular switching
arc.  Since a Filippov trajectory remains on that arc, some convex combination
of the two incident fields has zero normal component.  Thus zero lies between
$a_-$ and $a_+$.  Together with $a_-\ge a_+$, this gives
\[
  a_-\ge0\ge a_+.
\]
If $\Omega$ lies locally on the minus side, its outward normal is $n$ and the
outward incident flux is $a_-\ge0$.  If $\Omega$ lies locally on the plus
side, its outward normal is $-n$ and the outward incident flux is
$-a_+\ge0$.  Therefore
\[
  \int_\Gamma
  \langle f_{\rm in},n_\Omega\rangle\,\dif\ell
  \ge0,
\]
contradicting the strictly negative right-hand side of \eqref{eq:green}.
Hence no closed trajectory graph exists.

Finally, on a nonconstant periodic trajectory take two consecutive visits to
a nonequilibrium point $p$. By Lemma~\ref{lem:one-way-transversal}, the
short initial and final arcs meet only at $p$. The intervening path avoids
$p$ and contains a simple arc joining them. Trim this arc so that only its
endpoints meet the two end arcs. This gives a simple closed curve through
$p$, a contradiction.
\end{proof}

\subsection{Planar Omega-Limit Sets and Point Convergence}
\label{app:limit-sets}

For a forward solution $x:[0,\infty)\to D$, define
\[
  \omega(x)
  :=
  \bigcap_{T\ge0}
  \overline{\{x(t):t\ge T\}}.
\]
Compactness of $D$ implies that $\omega(x)$ is nonempty, compact, and
connected.

The planar theory used below is contained in
\citet[Chapter~3, Section~13]{filippov1988}.  The basic conditions in that
section are upper semicontinuity and nonempty bounded closed convex values.
For the trajectory under consideration, the results preceding and including
Theorem~4 require either right uniqueness along that trajectory or absence of
self-intersections.  We verify the latter condition directly.

\begin{lemma}[Planar omega-limit decomposition]
\label{lem:filippov-limit-reduction}
Let $x(\cdot)$ be a solution under Assumption~\ref{ass:informal-core}.  Then
one of the following conclusions holds.  The omega-limit set contains a
nonconstant closed trajectory; or it consists of finitely many equilibria and
a finite or countable family of pairwise interior-disjoint connecting
trajectory arcs.  Every end of a connecting arc reaches, or converges to, an
equilibrium.  If there is no connecting arc, the omega-limit set is one
equilibrium.
\end{lemma}

\begin{proof}
The trajectory is bounded because it remains in $D$.  By
\citet[Chapter~3, Section~13, Theorem~6]{filippov1988}, the omega-limit set
contains either an equilibrium or a closed trajectory.  The second alternative
already gives the first conclusion of the lemma, so suppose that no
nonconstant closed trajectory is present.  Then $\omega(x)$ contains at least
one equilibrium.

We next verify the trajectory hypothesis used in Section~13.  If
$x(t_1)=x(t_2)$ for some $t_1<t_2$ and the segment between these times is
nonconstant, autonomy allows that segment to be concatenated periodically.
The resulting absolutely continuous periodic curve satisfies the same
inclusion almost everywhere, contradicting
Lemma~\ref{lem:no-closed-trajectory-graph}.  Constant waiting intervals at an
equilibrium may be deleted without changing the trajectory trace or its
omega-limit set.  Thus, unless the solution is eventually stationary, its
observed trace has no self-intersections.  This is condition~(a) stated before
Lemma~2 in \citet[Chapter~3, Section~13]{filippov1988}.

Theorem~4 and its corollary in that section now apply.  Since the global
equilibrium set is finite, the nonstationary part of $\omega(x)$ is a finite
or countable union of mutually nonintersecting trajectory arcs.  The alpha-
and omega-limit sets of each such arc consist only of equilibria or are empty
when the arc tends to infinity.  The latter alternative is impossible because
$D$ is compact.  Hence both ends reach or approach equilibria.  If an end is
reached in finite time, extend the solution constantly at that equilibrium;
thus each arc can be represented by a complete solution.  Finally, if the
omega-limit set contains no nonstationary arc, it is a connected subset of the
finite equilibrium set and is therefore one equilibrium.
\end{proof}

\begin{lemma}[Finiteness of the connection set]
\label{lem:finite-connection-set}
Assume that $\omega(x)$ has the connection-set form in
Lemma~\ref{lem:filippov-limit-reduction}.  If no closed trajectory graph
exists, then only finitely many connecting arcs occur.  Consequently,
$\omega(x)$ is a finite embedded graph.
\end{lemma}

\begin{proof}
A homoclinic connecting arc, together with its equilibrium endpoint, contains
a simple closed curve and hence is a closed trajectory graph.  Two distinct
connecting arcs with the same unordered pair of equilibrium endpoints also
contain a simple closed curve because their interiors are disjoint.  Therefore
there is no homoclinic arc and at most one connecting arc for each unordered
pair of distinct equilibria.  The equilibrium set is finite, so only finitely
many arcs can occur.
\end{proof}

\begin{lemma}[A nontrivial finite omega graph contains a cycle]
\label{lem:omega-graph-cycle}
Let $L=\omega(x)$ be a finite embedded graph of equilibria and connecting
trajectory arcs.  If $L$ contains an edge, then its underlying graph contains
a cycle.  Consequently, $L$ contains a simple closed curve made of trajectory
arcs.
\end{lemma}

\begin{proof}
Suppose that the graph is acyclic and contains an edge.  Since $L$ is
connected, it is a finite tree and has a leaf vertex $p$.  Let $e$ be the
unique edge incident to $p$.  Choose a small topological disk $B$ around $p$
such that $L\cap\overline B$ consists of $p$ and one terminal segment of $e$.
Its boundary can be chosen to meet that segment at one non-equilibrium point
$z$ and, near $z$, to coincide with a short open transversal $T$ from
Lemma~\ref{lem:one-way-transversal}.

First,
\[
  \operatorname{dist}(x(t),L)\longrightarrow0.
\]
Otherwise there would be $\delta>0$ and times $t_n\to\infty$ with
$\operatorname{dist}(x(t_n),L)\ge\delta$.  Compactness would give a
subsequential limit in $\omega(x)=L$, a contradiction.  The compact set
$\partial B\setminus T$ is disjoint from $L$, so it has positive distance from
$L$.  Hence every sufficiently late crossing of $\partial B$ occurs through
$T$.

Because $p\in\omega(x)$, the trajectory enters $B$ infinitely often.  A point
of $e$ outside $\overline B$ also belongs to $\omega(x)$, so the trajectory
leaves $B$ infinitely often.  Successive boundary crossings must therefore
alternate between entering and leaving.  This is impossible on $T$, because
Lemma~\ref{lem:one-way-transversal} makes all crossings of $T$ have the same
orientation.  Thus the graph is not a tree.  It contains a graph cycle, and a
shortest graph cycle is a simple closed curve because distinct edge interiors
are disjoint.
\end{proof}

\begin{proof}[Proof of Theorem~\ref{thm:abstract-L3}]
The proof has two parts. A cell-by-cell Gauss--Green identity first
combines the negative cell divergences with the non-repelling jump condition
and excludes every closed curve made of ordinary or sliding trajectory arcs.
The planar omega-limit theorem then reduces a bounded nonconvergent trajectory
to a closed trajectory or to a connection set formed by equilibria and complete
connecting trajectories. Finiteness of the equilibrium set makes the latter a
finite embedded graph, and a one-way transversal argument shows that a
nontrivial omega-limit graph must contain a cycle. The Gauss--Green argument
excludes that cycle.

The map $G$ has nonempty compact convex values, is upper hemicontinuous, and is
bounded on the compact domain $D$.  Strong positive invariance keeps every
solution in $D$, and the standard continuation theorem gives existence for all
$t\ge0$.

Lemma~\ref{lem:no-closed-trajectory-graph} excludes a nonconstant closed
trajectory.  Lemma~\ref{lem:filippov-limit-reduction} therefore gives either a
single equilibrium or a connection set.  In the connection-set case,
Lemma~\ref{lem:finite-connection-set} makes the omega-limit set a finite
embedded graph.  If that graph contained an edge,
Lemma~\ref{lem:omega-graph-cycle} would produce a simple closed curve made of
trajectory arcs, contradicting Lemma~\ref{lem:no-closed-trajectory-graph}.
Hence $\omega(x)$ contains no nonstationary point.

The omega-limit set is a connected subset of the finite set
$\operatorname{Eq}(G)$, so it is a singleton, say
$\omega(x)=\{x^\infty\}$.  A precompact continuous trajectory with a singleton
omega-limit set converges to that point.  Thus
$x(t)\to x^\infty\in\operatorname{Eq}(G)$.
\end{proof}

\subsection{Local Filippov Index}
\label{app:index}

Let \(x^*\) be an isolated equilibrium. Following
\citet[Chapter~3, Section~14]{filippov1988}, we define its
\emph{local Filippov index} by
\[
  \operatorname{ind}_G(x^*)
  :=
  I(G,L),
\]
where \(I(G,L)\) is the rotation of the multivalued field \(G\) along any
sufficiently small positively oriented simple closed curve \(L\) enclosing
\(x^*\) and no other equilibrium. Filippov proves that this rotation is
independent of the continuous single-valued approximation used to compute it
and of the choice of the isolating curve \(L\); hence
\(\operatorname{ind}_G(x^*)\) is well defined.

For the finite piecewise-affine fields considered here, \(L\) may be chosen
to cross the switching arcs transversally and to avoid switching junctions.
The rotation can then be computed by following the corresponding cell velocity
along each cell portion of \(L\) and joining the two one-sided velocities
through their convex segment at every switching crossing. The winding number
of this completed velocity trace is \(\operatorname{ind}_G(x^*)\).

\begin{lemma}[Basic properties of the local index]
\label{lem:index-well-defined}
The index is independent of the sufficiently small isolating curve. If $g$ is
any sufficiently close continuous approximation of $G$ on $L$, then
\[
  \operatorname{ind}_G(x^*)
  =\operatorname{wind}(g|_L,0)
  =\deg(g,\operatorname{int}L,0).
\]
The index is invariant under any homotopy of multivalued fields that remains
zero-free on $L$, and it is additive over finitely many isolated equilibria
inside a common zero-free boundary.
\end{lemma}

\begin{proof}
These are the rotation, homotopy, and additivity properties established in
\citet[Chapter~3, Section~14]{filippov1988}. In the present finite cell
complex, a local convex interpolation across each switching crossing is an
admissible close continuous approximation because $0\notin G(x)$ on the
compact curve $L$. The equality with Brouwer degree is the planar
winding--degree formula.
\end{proof}

\begin{proposition}[Interior cell positive-index test]
\label{prop:cell-positive-index}
Suppose $x^*$ is an equilibrium in the interior of a cell and the intrinsic planar
Jacobian $J_\beta$ of that cell field satisfies $\det J_\beta>0$.  Then
$\operatorname{ind}_G(x^*)=+1$.
\end{proposition}

\begin{proof}
A sufficiently small isolating disk is contained in the cell.  In oriented
planar coordinates,
\[
  f_\beta(x)=J_\beta(x-x^*).
\]
The zero is nondegenerate and its local Brouwer degree is
$\operatorname{sgn}\det J_\beta=+1$.  The conclusion follows from
Lemma~\ref{lem:index-well-defined}.
\end{proof}

Let $x^*$ be a regular sliding equilibrium and let $\zeta(\tau)$ parametrize
the switching arc with $\zeta(0)=x^*$.  On an attracting sliding arc define
\[
  s(\tau)
  :=
  \left\langle
    f_{\rm sl}(\zeta(\tau)),\dot\zeta(\tau)
  \right\rangle.
\]
The sign of $s'(0)$ is unchanged when the orientation is reversed or the arc
is regularly reparametrized.

\begin{proposition}[Sliding positive-index test]
\label{prop:sliding-positive-index}
If
\[
  a_-(x^*)>0>a_+(x^*),
  \qquad
  s'(0)<0,
\]
then $\operatorname{ind}_G(x^*)=+1$.
\end{proposition}

\begin{proof}
Near $x^*$, exactly two smooth cell fields meet across one smooth switching
curve.  The normal inequalities place the equilibrium in an attracting
sliding region, and $s'(0)<0$ says that the one-dimensional sliding field has
a hyperbolic attracting zero.  Thus $x^*$ is a hyperbolic pseudo-node in the
terminology of \citet{casimiro2024}.

The index in that work is invariant under the same regularization used to
compute Filippov's multivalued rotation. In the present two-field
configuration, both constructions are represented by a continuous
interpolation between the two incident velocities on an isolating circle, so
their local indices agree. Proposition~10 of \citet{casimiro2024} assigns
index $+1$ to a hyperbolic pseudo-node.
\end{proof}

\subsection{Global Index Balance and Uniqueness}

\begin{proof}[Proof of Proposition~\ref{prop:abstract-index-balance}]
Strict inwardness implies $0\notin G(x)$ on $\partial D$. By additivity of
Filippov's rotation,
\[
  \sum_{x^*\in\operatorname{Eq}(G)}\operatorname{ind}_G(x^*)
  =I(G,\partial D).
\]
Choose $c\in\operatorname{int}(D)$ and set $h(x)=c-x$. For
$0\le s\le1$, define the set-valued boundary homotopy
\[
  G_s(x)=(1-s)G(x)+s\{h(x)\}.
\]
Every velocity in every $G_s(x)$ is strictly inward on $\partial D$, so the
homotopy is zero-free there. Lemma~\ref{lem:index-well-defined} gives
\[
  I(G,\partial D)=I(h,\partial D).
\]
The field $h$ has the unique zero $c$ and derivative $-\mathbf I_2$, whose
determinant is positive. Hence $I(h,\partial D)=1$.
\end{proof}

\begin{proof}[Proof of Corollary~\ref{cor:abstract-parity}]
If $n_+$ and $n_-$ are the numbers of equilibria with indices $+1$ and $-1$,
index balance gives $n_+-n_-=1$.  Therefore
\[
  \#\operatorname{Eq}(G)
  =n_++n_-
  =1+2n_-.
\]
\end{proof}

\begin{proof}[Proof of Theorem~\ref{thm:abstract-global-convergence}]
If every equilibrium has positive index, Proposition
\ref{prop:abstract-index-balance} implies that there is exactly one
equilibrium.  Theorem~\ref{thm:abstract-L3} then gives convergence of every
solution to it.
\end{proof}

\section{Proofs for Section~\ref{sec:switching-geometry}}
\label{app:switching-geometry-proofs}

This appendix verifies the model-specific ingredients used in
Section~\ref{sec:switching-geometry}. Bellman sensitivity and the resolvent
comparison determine the orientation of each switching interface. The
field-jump identity then gives the normal-jump signs, while the affine cell
algebra gives negative divergence. Finiteness is proved for every full-demand
primitive by combining uniqueness of the zero of each pure field with a
complete supply-pattern analysis of stationary two-hub ties. In the
single-oversupply regime, a stationary one-parameter family of convex mixtures
reduces the sliding and endpoint analysis to a strict scalar monotonicity
property. Standard local index results are cited only for regular hyperbolic
pseudo-equilibria; endpoint and supply-boundary equilibria are treated
directly. The final subsections use parametric transversality and
semialgebraic geometry to establish generic tie regularity, parity, and the
generic equality of the original and tie-broken inclusions.

\subsection{Bellman Sensitivity and Resolvent Comparison}

The switching geometry is controlled by derivatives of fixed-branch Bellman
values. We first differentiate the linear branch system with respect to an
oversupplied coordinate. We then prove the resolvent comparison that determines
the sign of those derivatives at a hub tie.

\begin{proof}[Proof of Proposition~\ref{prop:bellman-gradient}]
Fix \(I,k\) and \(\dd\in\operatorname{int}(R_I)\). We compute derivatives
using the natural ambient extension of the branch system to a neighborhood in
\(\mathbb R^3\). Intrinsic derivatives on the simplex are obtained by
restricting the resulting differential to \(T\Delta^2\). On \(R_I\),
\[
  \bigl(
    \mathbf I-\gamma P^{(k)}(\dd)
  \bigr)
  \mathbf V^{(k)}(\dd)
  =
  \mathbf g(\dd).
\]

If \(\ell\notin I\), then \(m_\ell(\dd)=1\) locally. Neither
\(P^{(k)}\) nor \(\mathbf g\) depends on \(d_\ell\), and therefore
\[
  \frac{\partial\mathbf V^{(k)}}{\partial d_\ell}
  =
  0.
\]

Suppose \(\ell\in I\). Then
\[
  m_\ell(\dd)
  =
  \frac{b_\ell}{d_\ell},
\]
and only row \(\ell\) of \(P^{(k)}\) and component \(\ell\) of
\(\mathbf g\) depend on \(d_\ell\). Differentiating gives
\[
  \bigl(
    \mathbf I-\gamma P^{(k)}
  \bigr)
  \frac{\partial\mathbf V^{(k)}}{\partial d_\ell}
  =
  \frac{\partial\mathbf g}{\partial d_\ell}
  +
  \gamma
  \frac{\partial P^{(k)}}{\partial d_\ell}
  \mathbf V^{(k)}.
\]
The only possibly nonzero coordinate on the right is the \(\ell\)-th, given by
\[
  -
  \frac{b_\ell}{d_\ell^2}
  \left(
    r_\ell
    +
    \gamma\sum_j q_{\ell j}V^{(k)}_j
    -
    \gamma V^{(k)}_k
  \right).
\]
The \(\ell\)-th branch Bellman equation implies
\[
  r_\ell
  +
  \gamma\sum_j q_{\ell j}V^{(k)}_j
  -
  \gamma V^{(k)}_k
  =
  \frac{d_\ell}{b_\ell}
  \left(
    V^{(k)}_\ell
    -
    \gamma V^{(k)}_k
  \right).
\]
Hence
\[
  \bigl(
    \mathbf I-\gamma P^{(k)}
  \bigr)
  \frac{\partial\mathbf V^{(k)}}{\partial d_\ell}
  =
  -
  \frac{
    V^{(k)}_\ell
    -
    \gamma V^{(k)}_k
  }{d_\ell}
  e_\ell.
\]
Multiplying by
\[
  \mathcal R^{(k)}
  =
  \bigl(
    \mathbf I-\gamma P^{(k)}
  \bigr)^{-1}
\]
proves \eqref{eq:bellman-gradient}.
\end{proof}

\begin{proof}[Proof of Lemma~\ref{lem:congestion}]
Fix $k$ and $\dd$, and write $P=P^{(k)}(\dd)$ and
$\mathcal R=\mathcal R^{(k)}(\dd)$. The argument applies to every finite
transition matrix and does not require irreducibility. Let $(X_t)_{t\ge0}$ be
the Markov chain with transition matrix $P$. Then
\[
  \mathcal R_{ij}
  =
  \sum_{t=0}^{\infty}
  \gamma^t\Pr_i(X_t=j).
\]
For $i\ne j$, let $\tau_j$ be the first hitting time of $j$, with
$\gamma^{\tau_j}\mathbf 1\{\tau_j<\infty\}$ interpreted as zero when $j$ is
never reached. The strong Markov property gives
\[
  \mathcal R_{ij}
  =
  \mathbb E_i
  \left[
    \gamma^{\tau_j}\mathbf 1\{\tau_j<\infty\}
  \right]
  \mathcal R_{jj}.
\]
On $\{\tau_j<\infty\}$ one has $\tau_j\ge1$, so the expectation is at most
$\gamma<1$. Since $\mathcal R_{jj}\ge1$, it follows that
$\mathcal R_{ij}<\mathcal R_{jj}$.
\end{proof}

\subsection{Field Jumps and Cell Divergence}
\label{app:field-jumps}

The Bellman derivatives become geometric information after they are combined
with the simple field-jump identity. This subsection proves the positive
normal jump on active switching interfaces, the zero normal jump on inactive
interfaces, and negative intrinsic divergence inside every selected cell.
These are precisely the model-specific signs used by the abstract convergence
theorem.

On a fixed supply region $R_I$, the total unmatched mass is
$S(\dd)=\sum_{\ell\in I}(d_\ell-b_\ell)$. Directly from
\eqref{eq:pure-hub-flow-region},
\begin{equation}\label{eq:field-jump}
  F^{(I,k')}(\dd)
  -
  F^{(I,k)}(\dd)
  =
  S(\dd)
  (e_{k'}-e_k).
\end{equation}

\begin{proof}[Proof of Proposition~\ref{prop:active-switching}]
At a regular point of the interface, orient the intrinsic unit normal as
\[
  n
  =
  \frac{\nabla_{\Delta^2}\phi^I_{kk'}}
       {\|\nabla_{\Delta^2}\phi^I_{kk'}\|}
\]
from the $k'$-selected cell toward the $k$-selected cell. Because
$e_{k'}-e_k$ is tangent to the simplex, its inner product with the intrinsic
gradient equals its inner product with any ambient gradient of the smooth
extension. Equation~\eqref{eq:field-jump} therefore gives
\[
\begin{aligned}
  &\left\langle
    F^{(I,k')}-F^{(I,k)},n
  \right\rangle\\
  &\qquad=
  \frac{S(\dd)}{\|\nabla_{\Delta^2}\phi^I_{kk'}\|}
  \left(
    \frac{\partial\phi^I_{kk'}}{\partial d_{k'}}
    -
    \frac{\partial\phi^I_{kk'}}{\partial d_k}
  \right).
\end{aligned}
\]

On the interface,
\[
  V^{(k)}_k=V^{(k)}_{k'}>0.
\]
If \(k\in I\), Proposition~\ref{prop:bellman-gradient} gives
\[
  \frac{
    \partial\phi^I_{kk'}
  }{
    \partial d_k
  }
  =
  -
  \frac{
    (1-\gamma)V^{(k)}_k
  }{
    d_k
  }
  \left(
    \mathcal R^{(k)}_{kk}
    -
    \mathcal R^{(k)}_{k'k}
  \right)
  <
  0
\]
by Lemma~\ref{lem:congestion}. If \(k\notin I\), this derivative is zero.

Similarly, if \(k'\in I\),
\[
  \frac{
    \partial\phi^I_{kk'}
  }{
    \partial d_{k'}
  }
  =
  -
  \frac{
    (1-\gamma)V^{(k)}_k
  }{
    d_{k'}
  }
  \left(
    \mathcal R^{(k)}_{kk'}
    -
    \mathcal R^{(k)}_{k'k'}
  \right)
  >
  0,
\]
and it is zero if \(k'\notin I\).

Because the interface is active, at least one of \(k,k'\) belongs to \(I\).
Therefore the difference of the two derivatives is strictly positive. In
particular, the intrinsic comparison gradient cannot vanish at an active tie,
so every active tie arc is regular away from isolated junctions. Moreover,
\[
  S(\dd)>0
  \qquad
  \text{on }\operatorname{int}(R_I).
\]
The claimed strict normal-jump inequality follows.
\end{proof}

\begin{proof}[Proof of Proposition~\ref{prop:inactive-switching}]
If $S(\dd)=0$, all pure-response fields coincide and the jump is zero. Suppose
$S(\dd)>0$. Since the interface is inactive, neither $k$ nor $k'$ is
oversupplied. In the three-location model the remaining location, say $j$, is
therefore the only oversupplied location.

Proposition~\ref{prop:bellman-gradient} shows that the comparison
$\phi^I_{kk'}$ depends locally only on $d_j$. Its intrinsic gradient is thus
orthogonal to the tangent direction $e_{k'}-e_k$, because this direction
changes $d_k$ and $d_{k'}$ while leaving $d_j$ fixed. By
\eqref{eq:field-jump},
\[
  F^{(I,k')}-F^{(I,k)}
  =S(\dd)(e_{k'}-e_k),
\]
so the field jump is tangent to the comparison interface and has zero normal
component.
\end{proof}

It remains to consider a regular switching arc that lies on a supply
boundary $d_s=b_s$. Orient the normal toward increasing $d_s$.
By continuity of the pure fields, \eqref{eq:field-jump-main} gives a
nonnegative normal jump unless the selected hub changes from $\ell\ne s$
to $s$ as $d_s$ increases. In that case $V_s=V_\ell=\max_i V_i$ on the
arc. For $\phi=V_s^{(s)}-V_\ell^{(s)}$, the derivatives from the side
$d_s>b_s$ satisfy $\partial_s\phi<0$ and $\partial_\ell\phi\ge0$ by
Proposition~\ref{prop:bellman-gradient} and Lemma~\ref{lem:congestion}.
Away from junctions, moving a short distance in the direction $e_s-e_\ell$
therefore gives $\phi<0$ in the cell selecting $s$, contrary to
Lemma~\ref{lem:branch-characterization}.

\begin{proof}[Proof of Proposition~\ref{prop:negative-divergence}]
By Lemma~\ref{lem:cell-representation},
\[
  J^{(I,k)}
  =
  \bigl(
    A^{(I,k)}
  \bigr)^\top
  -
  \mathbf I.
\]
Every column of \(J^{(I,k)}\) sums to zero. Hence
\[
  J^{(I,k)}(\mathbb R^3)
  \subseteq
  T\Delta^2,
\]
so the induced map on the one-dimensional quotient
\(\mathbb R^3/T\Delta^2\) is zero. Therefore
\[
  \operatorname{tr}
  \left(
    J^{(I,k)}
    \bigm|
    _{T\Delta^2}
  \right)
  =
  \operatorname{tr}
  J^{(I,k)}.
\]

For \(\ell\notin I\),
\[
  J^{(I,k)}_{\ell\ell}
  =
  q_{\ell\ell}-1
  <
  0,
\]
because full demand gives \(0<q_{\ell\ell}<1\). For \(\ell\in I\),
\[
  J^{(I,k)}_{\ell\ell}
  =
  \mathbf 1\{\ell=k\}-1,
\]
which is zero only when \(\ell=k\). Thus at most one diagonal entry is zero
and every other diagonal entry is strictly negative. Consequently,
\[
  \operatorname{div}_{\Delta^2}
  F^{(I,k)}
  =
  \operatorname{tr}
  \left(
    J^{(I,k)}
    \bigm|
    _{T\Delta^2}
  \right)
  <
  0.
\]
\end{proof}

\begin{lemma}[Scrambling stochastic matrices]
\label{lem:scrambling-spectrum}
Let $A$ be a $3\times3$ row-stochastic matrix such that every pair of rows
has a column in which both entries are positive. Then every eigenvalue of $A$
other than $1$ has modulus strictly less than one. Consequently,
\[
  \bigl(A^\top-\mathbf I\bigr)\bigm|_{T\Delta^2}
\]
is Hurwitz and has positive determinant.
\end{lemma}

\begin{proof}
For a row vector $z$ with $z\mathbf1=0$, the Dobrushin contraction estimate is
\[
  \|zA\|_1
  \le
  \left(
    1-
    \min_{p,q}\sum_j\min\{A_{pj},A_{qj}\}
  \right)
  \|z\|_1.
\]
The row-overlap assumption makes the coefficient in parentheses strictly
smaller than one. Thus the spectral radius of $A$ on the zero-sum subspace is
strictly less than one. The two nontrivial eigenvalues of $A^\top$ are the same
as those of $A$, so the two eigenvalues of
$(A^\top-\mathbf I)|_{T\Delta^2}$ have strictly negative real parts. Their
product is positive: it is the product of two negative real numbers or the
positive squared modulus of a complex-conjugate pair.
\end{proof}

\begin{lemma}[Two-field stationarity and sliding identity]
\label{lem:two-field-identity}
Let a regular switching curve be written locally as $u=0$, with $v$ a
coordinate along the curve. For
\[
  F_\lambda=(1-\lambda)F_-+\lambda F_+,
  \qquad 0\le\lambda\le1,
\]
write the normal and tangential components in these coordinates as
\[
  F_\lambda(u,v)=\bigl(g(u,v,\lambda),h(u,v,\lambda)\bigr).
\]
Suppose
\[
  g(0,v^*,\lambda^*)=h(0,v^*,\lambda^*)=0
\]
and $g_\lambda(0,v^*,\lambda^*)\ne0$. The zero-normal equation determines a
local sliding weight $\lambda(v)$ by
$g(0,v,\lambda(v))=0$. If
\[
  s(v):=h(0,v,\lambda(v)),
\]
then
\begin{equation}
\label{eq:two-field-residual-identity}
  \det D_{(u,v,\lambda)}(g,h,u)
  =-g_\lambda s'(v^*) .
\end{equation}
If, in addition, $D_{(u,v)}F_{\lambda^*}$ is nonsingular, the stationary
equations $F_\lambda(u,v)=0$ define a local branch
$(u^\lambda,v^\lambda)$ and
\begin{equation}
\label{eq:two-field-branch-identity}
  s'(v^*)
  =-
  \det\!\bigl(D_{(u,v)}F_{\lambda^*}\bigr)
  \frac{
    \left.\dfrac{\dif u^\lambda}{\dif\lambda}
    \right|_{\lambda=\lambda^*}
  }{
    g_\lambda(0,v^*,\lambda^*)
  }.
\end{equation}
\end{lemma}

\begin{proof}
Differentiating $g(0,v,\lambda(v))=0$ gives
\[
  \lambda'(v^*)=-\frac{g_v}{g_\lambda}.
\]
Hence
\[
  s'(v^*)
  =h_v+h_\lambda\lambda'(v^*)
  =\frac{h_vg_\lambda-h_\lambda g_v}{g_\lambda}.
\]
Expanding the determinant of the residual $(g,h,u)$ along its last row gives
\[
  \det D_{(u,v,\lambda)}(g,h,u)
  =g_vh_\lambda-g_\lambda h_v
  =-g_\lambda s'(v^*),
\]
which proves \eqref{eq:two-field-residual-identity}.

If $D_{(u,v)}F_{\lambda^*}$ is nonsingular, the implicit-function theorem
gives the stationary branch. Differentiating
$F_\lambda(u^\lambda,v^\lambda)=0$ and applying Cramer's rule yields
\[
  \left.\frac{\dif u^\lambda}{\dif\lambda}\right|_{\lambda=\lambda^*}
  =-
  \frac{h_vg_\lambda-g_vh_\lambda}
       {\det(D_{(u,v)}F_{\lambda^*})}.
\]
Combining this formula with the expression for $s'(v^*)$ proves
\eqref{eq:two-field-branch-identity}.
\end{proof}

\subsection{Finiteness and Point Convergence of the Tie-Broken Dynamics}

We now assemble the local formulas into the global result for the tie-broken
system. The proof of finiteness has three ingredients. Each pure-response
affine formula has at most one zero, a direct supply-pattern analysis controls
stationary ties between two hubs, and semialgebraicity converts any infinite
equilibrium set into an excluded equilibrium arc. Once finiteness is known,
the abstract planar theorem gives point convergence on the full simplex.

Recall the fixed lexicographic selector
\[
  \kappa(\dd)=\min K(\dd),
  \qquad
  f^{\rm lex}(\dd)=F^{(\kappa(\dd))}(\dd).
\]
The tie-broken inclusion is
\[
  \dot{\dd}\in\widehat{\mathcal F}(\dd)
  :=\operatorname{Fil}[f^{\rm lex}](\dd).
\]

\begin{lemma}[At Most One Zero of Each Pure-Response Affine Formula]
\label{lem:tie-broken-pure-zero}
Under full demand, for every oversupply set $I\subseteq\N$ and hub $k$, the
affine field $F^{(I,k)}$ has at most one zero in $\Delta^2$.
\end{lemma}

\begin{proof}
By Lemma~\ref{lem:cell-representation},
\[
  D F^{(I,k)}
  =
  (A^{(I,k)})^\top-\mathbf I,
\]
where every passenger row of $A^{(I,k)}$ is strictly positive and every idle
row equals $e_k^\top$. Two passenger rows overlap in every column, two idle
rows overlap in column $k$, and a passenger row and an idle row also overlap
in column $k$. Thus $A^{(I,k)}$ is scrambling, and
Lemma~\ref{lem:scrambling-spectrum} implies that
$(A^{(I,k)})^\top-\mathbf I$ is nonsingular on $T\Delta^2$.

If $\dd$ and $\dd'$ were two zeros of the same affine formula, then
$\dd-\dd'\in T\Delta^2$ and
\[
  \bigl((A^{(I,k)})^\top-\mathbf I\bigr)(\dd-\dd')=0.
\]
Nonsingularity on the tangent space forces $\dd=\dd'$.
\end{proof}

\begin{lemma}[Two-hub stationary-tie dichotomy]
\label{lem:tie-broken-pair-dichotomy}
Fix a supply region and distinct hubs \(k,\ell\). In the closure of that
supply region, the set of states satisfying
\[
  V_k=V_\ell=\max_a V_a,
  \qquad
  0\in\operatorname{co}\{F^{(k)},F^{(\ell)}\}
\]
is finite unless \(V_k=V_\ell\) identically throughout that supply region.
\end{lemma}

\begin{proof}
Relabel the two tied hubs as $1$ and $2$, and call the remaining location $3$.
The key simplification is that mixing between hubs $1$ and $2$ never sends
unmatched mass to location $3$. Consequently, the stationarity equation for
$d_3$ is independent of the mixing weight. We can first solve the Bellman tie
and the third-coordinate stationarity equation, and only afterward recover the
remaining state coordinates.

Write the common tied value as $M$ and the value gap to the third location as
$\delta$:
\[
  M=V_1=V_2,
  \qquad
  \delta=M-V_3\ge0.
\]
The same three Bellman equations are used in every supply pattern. The only
change from one pattern to another is whether $m_i$ equals $1$ or $b_i/d_i$.
Table~\ref{tab:supply-pattern-reduction} records the resulting scalar
reduction; the calculations following the table establish each row.
\begin{table}[t]
\caption{Reduction of the supply patterns in
Lemma~\ref{lem:tie-broken-pair-dichotomy}.}
\label{tab:supply-pattern-reduction}
\footnotesize
\setlength{\tabcolsep}{3pt}
\renewcommand{\arraystretch}{1.12}
\begin{tabularx}{\columnwidth}{@{}>{\raggedright\arraybackslash}p{0.22\columnwidth}>{\raggedright\arraybackslash}X>{\raggedright\arraybackslash}X@{}}
\toprule
Oversupplied set & Bellman reduction & Final stationarity condition \\
\midrule
$\{3\}$ & Determine $(M,\delta,m_3)$ & Two linear equations \\
$\{1\}$ or $\{2\}$ & Determine $(M,\delta,d_i)$ & Linear system \\
$\{1,3\}$ or $\{2,3\}$ & Determine $(M,\delta,d_i)$ & Polynomial of degree at most two \\
$\{1,2\}$ & Determine $d_3$ and $M(\delta)$ & Monotone scalar equation \\
$\{1,2,3\}$ & Determine $d_3$ and $M(\delta)$ & Monotone scalar equation \\
\bottomrule
\end{tabularx}
\end{table}

The Bellman equations become
\begin{equation}\label{eq:pair-reduced-bellman}
\begin{aligned}
  (1-\gamma)M
  &=m_1\bigl(r_1-\gamma q_{13}\delta\bigr),\\
  (1-\gamma)M
  &=m_2\bigl(r_2-\gamma q_{23}\delta\bigr),\\
  (1-\gamma)M-\delta
  &=m_3\bigl(r_3-\gamma q_{33}\delta\bigr).
\end{aligned}
\end{equation}
Since neither tied hub sends unmatched mass to location \(3\), the third
stationarity equation is
\begin{equation}\label{eq:pair-third-stationarity}
  d_3
  =
  \sum_{i=1}^3\min\{d_i,b_i\}q_{i3}.
\end{equation}
We classify the possible supply statuses. Equalities \(d_i=b_i\) may be
assigned to the case \(m_i=1\).

\paragraph{Only location $3$ is oversupplied.}
The first two equations in \eqref{eq:pair-reduced-bellman} give
\[
  r_1-\gamma q_{13}\delta
  =r_2-\gamma q_{23}\delta
  =(1-\gamma)M.
\]
Unless the first equality holds identically in \(\delta\), it fixes
\(\delta\) and \(M\). If
\(r_3-\gamma q_{33}\delta\ne0\), the third equation fixes \(m_3\), hence
\(d_3\). The simplex equation and \eqref{eq:pair-third-stationarity} then give
\[
  d_1+d_2=1-d_3,
  \qquad
  q_{13}d_1+q_{23}d_2=d_3-b_3q_{33}.
\]
This system is nonsingular unless \(q_{13}=q_{23}\). In that exceptional
case, the first two Bellman equations can agree only if \(r_1=r_2\), which is
the identity case.

If \(r_3-\gamma q_{33}\delta=0\), the third Bellman equation requires
\((1-\gamma)M=\delta\). The same vector \((M,M,M-\delta)\) then solves the
Bellman system for every \(m_3\) in the supply region, so
\(V_1=V_2\) identically. Finally, if the first equality above is itself an
identity, then \(r_1=r_2\) and \(q_{13}=q_{23}\). Because the two rows have the same third entry and both sum to one,
subtracting Bellman rows \(1\) and \(2\) gives
\[
  V_1-V_2
  =
  \gamma(q_{11}-q_{21})(V_1-V_2).
\]
Since $|q_{11}-q_{21}|\le1$ and \(\gamma<1\), the Bellman solution satisfies
$V_1=V_2$ throughout the supply region.

\paragraph{Exactly one tied hub is oversupplied and location $3$ is not.}
Suppose \(m_2=1\) and \(m_1<1\). The last two equations in
\eqref{eq:pair-reduced-bellman} imply
\[
  r_2-r_3
  =
  \bigl[1+\gamma(q_{23}-q_{33})\bigr]\delta.
\]
The coefficient is larger than \(1-\gamma\), so \(\delta\) and \(M\) are
unique. The first Bellman equation fixes \(d_1\), while the simplex equation
and \eqref{eq:pair-third-stationarity} form a linear system for
\((d_2,d_3)\) with determinant \(1+q_{23}-q_{33}>0\). The case with hubs
exchanged is symmetric.

\paragraph{Exactly one tied hub and location $3$ are oversupplied.}
Again take \(m_2=1\). Then
\[
  (1-\gamma)M=r_2-\gamma q_{23}\delta,
  \qquad
  d_1
  =
  \frac{b_1(r_1-\gamma q_{13}\delta)}{(1-\gamma)M}.
\]
If \((1-\gamma)M-\delta=0\), the third Bellman equation also requires
\(r_3-\gamma q_{33}\delta=0\). These two scalar equations fix \(\delta\),
and the stationarity and simplex equations then fix \((d_2,d_3)\). Otherwise,
\[
  d_3
  =
  \frac{b_3(r_3-\gamma q_{33}\delta)}{(1-\gamma)M-\delta}.
\]
Substitution into \eqref{eq:pair-third-stationarity} gives
\[
  (1+q_{23})d_3+q_{23}d_1
  =q_{23}+b_1q_{13}+b_3q_{33}.
\]
After clearing the two displayed denominators, this is a polynomial of degree
at most two in \(\delta\). Its quadratic coefficient is
\[
  -\gamma q_{23}
  \left[
    (1-\gamma)b_3q_{33}
    +\gamma q_{23}^2
    +q_{23}
  \right]
  <0.
\]
Hence it has only finitely many roots.

\paragraph{Both tied hubs are oversupplied and location $3$ is not.}
Equation \eqref{eq:pair-third-stationarity} fixes
\[
  d_3
  =
  \frac{b_1q_{13}+b_2q_{23}}{1-q_{33}}.
\]
The third Bellman equation gives
\[
  (1-\gamma)M=r_3+(1-\gamma q_{33})\delta.
\]
Using \(d_1+d_2=1-d_3\), the first two Bellman equations give
\[
  b_1(r_1-\gamma q_{13}\delta)
  +b_2(r_2-\gamma q_{23}\delta)
  =(1-d_3)(1-\gamma)M.
\]
The left side decreases in \(\delta\), whereas the right side increases, so
there is at most one solution.

\paragraph{All three locations are oversupplied.}
Equation \eqref{eq:pair-third-stationarity} fixes
\[
  d_3=b_1q_{13}+b_2q_{23}+b_3q_{33}.
\]
The third Bellman equation gives
\[
  (1-\gamma)M
  =
  \delta+
  \frac{b_3}{d_3}(r_3-\gamma q_{33}\delta),
\]
whose slope in \(\delta\) is larger than \(1-\gamma\). The simplex equation
again gives
\[
  b_1(r_1-\gamma q_{13}\delta)
  +b_2(r_2-\gamma q_{23}\delta)
  =(1-d_3)(1-\gamma)M,
\]
with a decreasing left side and increasing right side. Thus there is at most
one solution.

If \(m_1=m_2=m_3=1\), there is no unmatched mass. All pure-response
fields coincide, and stationarity is \(Q^\top\dd=\dd\), which has a unique
solution.

At a supply boundary $d_s=b_s$, both formulas for $m_s$ give $1$. Thus the same reductions cover the closure of
each supply region. Outside the identity case, they leave only finitely many
values of $\delta$ and then only finitely many population states. In the first
supply pattern, the only possible degeneracy of the final linear system is
$q_{13}=q_{23}$; compatibility then forces $r_1=r_2$, which is exactly the
identity case already identified. Hence a supply boundary cannot create an
additional continuum of stationary ties. The listed patterns and the
no-unmatched-mass case exhaust all possibilities, proving the dichotomy.
\end{proof}

\begin{proof}[Proof of Proposition~\ref{prop:tie-broken-finiteness}]
The selected cells and all of their boundary strata are semialgebraic. On each
stratum the set of essential incident hub fields is fixed. The condition that
their convex hull contain the origin can be written by introducing
nonnegative mixing weights whose sum is one. The Tarski--Seidenberg theorem
then shows that the equilibrium set $\widehat{\mathcal E}$ is semialgebraic;
see \cite{bochnak1998}.

Assume, toward a contradiction, that $\widehat{\mathcal E}$ is infinite. A
semialgebraic set of dimension zero is finite, so
$\widehat{\mathcal E}$ must contain a nonconstant $C^1$ arc. Refining the
finite stratification and shortening the arc if necessary, we may suppose
that its relative interior lies in one regular stratum and that the essential
incident fields are the same at every point of that relative interior.

The arc cannot lie inside a selected cell: there the Filippov value is one
affine pure-response field, and
Lemma~\ref{lem:tie-broken-pure-zero} allows that field at most one zero. We
may also avoid the finitely many switching junctions. A regular
one-dimensional stratum in the plane has two local sides. After refinement,
one selected cell is incident from each side, so at most two distinct hub
fields are essential along the arc. The one-field case has already been
excluded. Hence there are distinct hubs $k$ and $\ell$ such that, throughout
the arc,
\[
  0\in\operatorname{co}\{F^{(k)}(\dd),F^{(\ell)}(\dd)\},
  \qquad
  k,\ell\in K(\dd).
\]

Choose an adjacent supply stratum from which the larger-labeled of these two
fields is essential. The arc supplies infinitely many stationary ties for the
same pair of hubs and the same supply formula. By
Lemma~\ref{lem:tie-broken-pair-dichotomy}, their value comparison must then
vanish identically on that supply region. Wherever the larger-labeled hub is
optimal, the smaller-labeled hub is optimal as well. Lexicographic selection
therefore never selects the larger-labeled hub on an open subset of that
region, contradicting its essentiality.

If the arc lies on a supply boundary, choose an adjacent open supply region
from which the larger-labeled field is essential. The global pure-response
fields and the branch values extend continuously to the boundary. The closure
version of Lemma~\ref{lem:tie-broken-pair-dichotomy} therefore applies to the
infinitely many points of the arc and again forces the pairwise tie to be an
identity in that adjacent open region. Lexicographic selection gives the same
contradiction to essentiality. Finally, when $S(\dd)=0$, all pure-response
fields coincide and stationarity is $Q^\top\dd=\dd$, which has a unique
solution under full demand. Thus no equilibrium arc exists. The semialgebraic
equilibrium set is zero-dimensional and hence finite.
\end{proof}

\begin{proof}[Proof of Theorem~\ref{thm:tie-broken-convergence}]
Take $D=\Delta^2$, viewed in its affine hull. Proposition
\ref{prop:tie-broken-filippov-representation} gives global existence and
strong positive invariance. The supply-cell formulas, pure-response fields,
and branch comparisons extend to an open planar neighborhood of the simplex:
on an oversupply cell every denominator satisfies $d_i>b_i>0$, while on the
other side the corresponding matching probability is identically one.

Propositions~\ref{prop:active-switching} and
\ref{prop:inactive-switching} give the required normal-jump signs, fixed-hub
fields are continuous across supply boundaries, and the one-sided
argument in Appendix~\ref{app:field-jumps} covers simultaneous supply
and hub switches. Proposition~\ref{prop:negative-divergence} gives negative cell divergence.
Proposition~\ref{prop:tie-broken-finiteness} supplies finiteness of the
Filippov equilibrium set. Theorem~\ref{thm:abstract-L3} therefore gives point
convergence on the full simplex. Proposition
\ref{prop:tie-broken-filippov-representation} identifies the limit as an MFE
population state of the original game.
\end{proof}

\subsection{Robust Multiplicity and Persistence}

The preceding subsection proves convergence to some equilibrium, but not
uniqueness. We now construct one primitive with both an unstable sliding
equilibrium and a strict interior cell equilibrium. Exact nondegeneracy
calculations then allow the implicit-function theorem to continue both
equilibria under small perturbations, proving that multiplicity persists on
an open set.

\begin{proof}[Proof of Proposition~\ref{prop:robust-multiplicity}]
We exhibit one primitive with two nondegenerate equilibrium mechanisms and then
apply the implicit-function theorem. A strict interior cell equilibrium persists when
its affine Jacobian is nonsingular and its Bellman inequalities remain strict.
A two-field sliding equilibrium persists when the normal jump and the
tangential derivative of the sliding flow are both nonzero, because these
quantities make the stationarity--tie system transversal. We now verify these
conditions exactly.

Consider
\[
  \gamma=\frac9{10},
  \qquad
  \mathbf b
  =
  \left(
    \frac{89}{200},
    \frac9{100},
    \frac1{50}
  \right),
\]
\[
\renewcommand{\arraystretch}{1.6}
  Q=
  \begin{pmatrix}
    \frac{43111}{44500} & \frac{13}{445} & \frac1{500}\\
    \frac{191}{1800} & \frac89 & \frac1{200}\\
    \frac15 & \frac7{10} & \frac1{10}
  \end{pmatrix},
\]
and
\[
  \mathbf r
  =
  \left(
    \frac{18619}{89000},
    \frac1{450},
    \frac{641}{2000}
  \right).
\]
Every entry of $Q$ is positive. All fractions in this construction are exact;
none is obtained by rounding a decimal computation.

First consider
\[
  \dd^{\,s}
  =
  \left(
    \frac{89}{100},
    \frac1{10},
    \frac1{100}
  \right).
\]
The oversupplied set is $\{1,2\}$. Direct substitution gives
\[
  \left(1-\frac{383}{22750}\right)F^{(1)}(\dd^{\,s})
  +\frac{383}{22750}F^{(3)}(\dd^{\,s})
  =0
\]
and
\[
  \mathbf V(\dd^{\,s})
  =
  \left(1,\frac{13}{20},1\right).
\]
Thus hubs $1$ and $3$ are tied and strictly dominate hub $2$, and
$\dd^{\,s}$ is a sliding MFE.

Let
\[
  \varphi(\dd):=V_1^{(1)}(\dd)-V_3^{(1)}(\dd).
\]
In the chart $(d_1,d_2)$ at $\dd^{\,s}$, a positive multiple of
$(\partial_{d_1}\varphi,\partial_{d_2}\varphi)$ is
$(-182,-2745)$, while
\[
  F^{(3)}(\dd^{\,s})-F^{(1)}(\dd^{\,s})
  =\left(-\frac{91}{200},0\right).
\]
Their inner product is $8281/100>0$, so the normal jump is nonzero and the
interface is attracting at the stationary interior mixture.

The tie curve can be written locally as $d_1=h(d_2)$. The implicit-function
theorem gives
\[
  h'(d_2^s)
  =-\frac{\partial_{d_2}\varphi}{\partial_{d_1}\varphi}
  =-\frac{2745}{182}.
\]
The second components of $F^{(1)}$ and $F^{(3)}$ are identical, so the
$d_2$-component of the sliding field is the second component of the mixed
field. Its derivative along the tie curve is therefore
\[
\begin{aligned}
  \frac{\dif}{\dif d_2}
  (F_{\rm sl})_2\bigl(h(d_2),d_2\bigr)
  \bigg|_{\dd=\dd^{\,s}}
  &=-\frac7{10}h'(d_2^s)-\frac{17}{10}\\
  &=\frac{2303}{260}>0.
\end{aligned}
\]
Thus the equilibrium attracts in the normal direction and repels along the
switching curve. It is therefore a hyperbolic pseudo-saddle. By
\citet[Proposition~10]{casimiro2024}, its local Filippov index is $-1$.

There is also a pure-response MFE population state
\[
  \dd^{\,p}
  =
  \left(
    \frac{407011}{450000},
    \frac{42319}{450000},
    \frac{67}{45000}
  \right).
\]
Exact substitution gives $F^{(1)}(\dd^{\,p})=0$ and
\[
  V_1(\dd^{\,p})-V_2(\dd^{\,p})>\frac25,
  \qquad
  V_1(\dd^{\,p})-V_3(\dd^{\,p})>\frac3{100}.
\]
Hence hub $1$ is strictly optimal. In the chart $(d_1,d_2)$, its cell
Jacobian is
\[
  \begin{pmatrix}
    -\frac15 & \frac45\\
    -\frac7{10} & -\frac{17}{10}
  \end{pmatrix},
  \qquad
  \det=\frac9{10}>0.
\]
The implicit-function theorem therefore continues this equilibrium under small
primitive perturbations, and the strict optimality inequalities persist by
continuity.

For the sliding equilibrium, use local coordinates $(u,v)$ with
$u=V_1^{(1)}-V_3^{(1)}$ normal to the tie curve, and let $\lambda$ be the
weight on hub $3$. Write the normal and tangential components of the mixed
field as $G(u,v,\lambda)$ and $T(u,v,\lambda)$. The stationarity--tie residual
is
\[
  \mathcal R_{\rm sl}(u,v,\lambda)
  =
  \bigl(G(u,v,\lambda),T(u,v,\lambda),u\bigr).
\]
At the equilibrium, $G_\lambda$ is the normal jump and is nonzero, while the
derivative of the sliding flow is $2303/260>0$. By
Lemma~\ref{lem:two-field-identity},
\[
  \det D\mathcal R_{\rm sl}
  =-G_\lambda
  \frac{\dif}{\dif v}
  T\bigl(0,v,\lambda(v)\bigr)
  \ne0.
\]
The implicit-function theorem therefore gives a nearby sliding equilibrium
under every sufficiently small primitive perturbation. The strict gap to hub
$2$, the interior mixing weight, the nonzero normal jump, and the positive
tangential derivative persist by continuity. The comparison changes sign
across the tie, so both tied pure-response fields remain essential neighboring
values of the tie-broken field. Thus the sliding equilibrium and the strict
interior cell equilibrium persist as equilibria of the tie-broken Filippov
dynamics on a nonempty open set of full-demand primitives.
\end{proof}

\subsection{The Single-Oversupply Stable Regime and Unique Convergence}

This subsection proves the stronger result under
Assumption~\ref{ass:single-oversupply}. We first simplify the switching
geometry by excluding multiple oversupply, inactive ties, and triple ties.
We then analyze interior cell, sliding, endpoint-corner, and supply-boundary
corner equilibria and show that each has positive local index. Finally, we
show that the two inclusions have the same solutions and invoke the
global index theorem.

The regime is nonempty. For example, take $b_1=b_2=b_3=3/5$,
$\mathbf r=(1,2,3)$, and
\[\renewcommand{\arraystretch}{1.6}
  Q=
  \begin{pmatrix}
    \frac1{10}&\frac25&\frac12\\
    \frac35&\frac15&\frac15\\
    \frac15&\frac3{10}&\frac12
  \end{pmatrix}.
\]
These primitives satisfy all inequalities in
Assumption~\ref{ass:single-oversupply}.

\begin{lemma}[At most one oversupplied location]
\label{lem:single-oversupply}
Under Assumption~\ref{ass:single-oversupply}, every population state has at
most one oversupplied location.
\end{lemma}

\begin{proof}
If two distinct locations \(i,j\) were both oversupplied, then
\[
  1
  \ge
  d_i+d_j
  >
  b_i+b_j
  >
  1,
\]
a contradiction.
\end{proof}

Condition~\textup{(ii)} pairs the higher reward at one of the two
non-oversupplied locations with a lower probability of a trip to the
third location. If both hubs were optimal, the third location could
have no higher continuation value. The higher immediate reward could therefore
never be offset by a lower expected continuation value.

\begin{lemma}[No Inactive Tie]
\label{lem:no-inactive-tie}
Under Assumption~\ref{ass:single-oversupply}, two locations that are not
oversupplied cannot both be optimal.
\end{lemma}

\begin{proof}
Let \(k,\ell\) be non-oversupplied and let \(i\) be the remaining location.
Suppose $V_k=V_\ell\ge V_i$. Since $m_k=m_\ell=1$, their
Bellman equations give
\[
  (1-\gamma)V_k
  =
  r_k
  +
  \gamma q_{ki}(V_i-V_k)
\]
and
\[
  (1-\gamma)V_k
  =
  r_\ell
  +
  \gamma q_{\ell i}(V_i-V_k).
\]
Subtracting yields
\[
  r_k-r_\ell
  =
  -
  \gamma
  (q_{ki}-q_{\ell i})
  (V_i-V_k).
\]
Since \(V_i-V_k\le0\),
\[
  (r_k-r_\ell)
  (q_{ki}-q_{\ell i})
  =
  -
  \gamma
  (q_{ki}-q_{\ell i})^2
  (V_i-V_k)
  \ge
  0,
\]
contradicting Assumption~\ref{ass:single-oversupply}(ii).
\end{proof}

\begin{lemma}[Active Comparison Derivative]
\label{lem:active-comparison-derivative}
Suppose location $i$ is oversupplied, location $k$ is not, and hubs $i$ and
$k$ are tied and optimal. Then
\begin{equation}\label{eq:single-over-comparison-derivative}
  \frac{\partial}{\partial d_i}
  \left(V_i^{(i)}-V_k^{(i)}\right)
  =-
  \frac{(1-\gamma)V_i^{(i)}}{d_i}
  \left(\mathcal R^{(i)}_{ii}-\mathcal R^{(i)}_{ki}\right)
  <0.
\end{equation}
\end{lemma}

\begin{proof}
Only the oversupplied coordinate $d_i$ affects the branch values locally.
Apply Proposition~\ref{prop:bellman-gradient} to the two components of the
hub-$i$ branch. At the tie, $V_i^{(i)}=V_k^{(i)}>0$, and
Lemma~\ref{lem:congestion} gives
$\mathcal R^{(i)}_{ii}>\mathcal R^{(i)}_{ki}$.
\end{proof}

\begin{lemma}[Positive Interior Cell Indices]
\label{lem:ride-cell-index}
Under full demand, every interior cell equilibrium has local index \(+1\).
\end{lemma}

\begin{proof}
By Lemma~\ref{lem:cell-representation},
\[
  J^{(I,k)}
  =
  \bigl(
    A^{(I,k)}
  \bigr)^\top
  -
  \mathbf I.
\]
Every passenger row of \(A^{(I,k)}\) is strictly positive, and every idle
row equals \(e_k^\top\). Any two passenger rows overlap in every column;
any pair containing an idle row overlaps in column \(k\). Thus
Lemma~\ref{lem:scrambling-spectrum} applies. The tangent Jacobian is Hurwitz
with positive determinant, so the interior cell index is \(+1\).
\end{proof}

\begin{lemma}[Stationary mixed-field branch]
\label{lem:stationary-mixed-branch}
Under Assumption~\ref{ass:single-oversupply}, suppose the unique oversupplied
location is $i$ and a switching tie is between hubs $i$ and $k$. For
$\lambda\in[0,1]$, set
\[
  F_\lambda=(1-\lambda)F^{(i)}+\lambda F^{(k)}.
\]
Near any state satisfying $F_{\lambda^*}(\dd^*)=0$, there is a unique smooth
stationary branch $\dd^\lambda$ with
$F_\lambda(\dd^\lambda)=0$.
\end{lemma}

\begin{proof}
The transition matrix associated with $F_\lambda$ has two strictly positive
passenger rows and one row that mixes repositioning to $i$ and $k$. It is
scrambling. Lemma~\ref{lem:scrambling-spectrum} therefore implies that the
tangent Jacobian of $F_\lambda$ is Hurwitz and nonsingular. The
implicit-function theorem gives the stated local stationary branch.
\end{proof}

\begin{lemma}[Monotonicity along the stationary branch]
\label{lem:stationary-branch-monotonicity}
Along the branch of Lemma~\ref{lem:stationary-mixed-branch}, while location
$i$ remains oversupplied,
\begin{equation}\label{eq:stationary-state-mixing-derivative}
  \frac{\dif d_i^\lambda}{\dif\lambda}
  =-
  \frac{
    \mathbf 1^\top(\mathbf I-Q_{-i,-i}^\top)^{-1}e_k^{-i}
    (d_i^\lambda-b_i)
  }{
    1+\lambda\mathbf 1^\top(\mathbf I-Q_{-i,-i}^\top)^{-1}e_k^{-i}
  }
  <0.
\end{equation}
At an $i$--$k$ tie,
\[
  \frac{\dif}{\dif\lambda}
  \left[
    V_i^{(i)}(\dd^\lambda)-V_k^{(i)}(\dd^\lambda)
  \right]
  >0.
\]
\end{lemma}

\begin{proof}
Write $x=d_{-i}\in\mathbb R^2$ for the two coordinates different from $i$,
and let $q_{i,-i}$ and $e_k^{-i}$ denote row $i$ of $Q$ and the vector $e_k$,
respectively, with entry $i$ deleted. Set
\[
  R_i:=(\mathbf I-Q_{-i,-i}^\top)^{-1}.
\]
Every row of $Q_{-i,-i}$ loses positive mass to location $i$.  Hence its
spectral radius is strictly less than one and
\[
  R_i=\sum_{n\ge0}(Q_{-i,-i}^\top)^n
\]
is entrywise nonnegative.

When the unmatched mass at $i$ is sent to $i$ with probability $1-\lambda$
and to $k$ with probability $\lambda$, the two stationarity equations for the
coordinates different from $i$ are
\begin{equation}\label{eq:stationary-branch-vector-equation}
  x
  =
  Q_{-i,-i}^\top x
  +b_i q_{i,-i}^\top
  +\lambda(d_i-b_i)e_k^{-i}.
\end{equation}
Thus
\[
  x
  =
  R_i b_i q_{i,-i}^\top
  +\lambda(d_i-b_i)R_i e_k^{-i}.
\]
Using $d_i=1-\mathbf 1^\top x$, define
\[
  a_i:=\mathbf 1^\top R_i e_k^{-i}>0,
  \qquad
  c_i:=\mathbf 1^\top R_i b_i q_{i,-i}^\top.
\]
Mass conservation becomes
\[
  d_i
  =
  1-c_i-\lambda a_i(d_i-b_i),
\]
or equivalently
\[
  (1+\lambda a_i)d_i
  =
  1-c_i+\lambda a_i b_i.
\]
Differentiating along the stationary branch gives
\[
  a_i d_i+(1+\lambda a_i)\frac{\dif d_i}{\dif\lambda}
  =a_i b_i,
\]
which is exactly \eqref{eq:stationary-state-mixing-derivative}.  Since
$d_i>b_i$ on the supply stratum and $a_i>0$, the derivative is strictly
negative.

On this supply stratum, Proposition~\ref{prop:bellman-gradient} shows that
all branch values depend on the state only through $d_i$.  At an $i$--$k$
tie, Lemma~\ref{lem:active-comparison-derivative} gives
\[
  \frac{\partial}{\partial d_i}
  \bigl(V_i^{(i)}-V_k^{(i)}\bigr)<0.
\]
Combining this inequality with $\dif d_i^\lambda/\dif\lambda<0$ yields
\[
  \frac{\dif}{\dif\lambda}
  \bigl[V_i^{(i)}(\dd^\lambda)-V_k^{(i)}(\dd^\lambda)\bigr]
  >0.
\]
\end{proof}

These two inequalities determine the local stability sign.  Along the stationary mixture branch,
\[
  \frac{\dif d_i^\lambda}{\dif\lambda}<0,
  \qquad
  \frac{\partial}{\partial d_i}
  \bigl(V_i^{(i)}-V_k^{(i)}\bigr)<0,
\]
so the value comparison increases strictly with the mixing weight:
\[
  \frac{\dif}{\dif\lambda}
  \bigl[V_i^{(i)}(\dd^\lambda)-V_k^{(i)}(\dd^\lambda)\bigr]>0.
\]
The next lemma translates this one-dimensional monotonicity into the sign of
the sliding flow.  The following endpoint lemma then uses the same monotonicity
to move an endpoint equilibrium into the interior of the sliding branch.

\begin{lemma}[Stable Active Sliding]
\label{lem:stable-active-sliding}
Under Assumption~\ref{ass:single-oversupply}, every regular sliding
equilibrium is attracting along the switching interface and has local index
$+1$.
\end{lemma}

\begin{proof}
Every switching tie is between the unique oversupplied location $i$ and one
non-oversupplied location $k$. Set
\[
  \varphi(\dd):=V_i^{(i)}(\dd)-V_k^{(i)}(\dd),
  \qquad
  F_\lambda:=(1-\lambda)F^{(i)}+\lambda F^{(k)}.
\]
Let $\dd^{\lambda^*}$ be a regular sliding equilibrium on the stationary
branch from Lemma~\ref{lem:stationary-mixed-branch}. Use
$u=\varphi(\dd)$ as a local normal coordinate and $v$ as a coordinate along
the interface. Write the normal and tangential components of $F_\lambda$ as
$g(u,v,\lambda)$ and $h(u,v,\lambda)$.

The tangent Jacobian of $F_{\lambda^*}$ is Hurwitz by
Lemma~\ref{lem:scrambling-spectrum}, so its determinant is positive. The
normal jump is
\[
  g_\lambda
  =
  \nabla_{\Delta^2}\varphi^\top
  (F^{(k)}-F^{(i)})
  >0
\]
by Proposition~\ref{prop:active-switching}. Moreover,
Lemma~\ref{lem:stationary-branch-monotonicity} gives
\[
  \left.\frac{\dif}{\dif\lambda}
  \varphi(\dd^\lambda)
  \right|_{\lambda=\lambda^*}>0.
\]
Applying \eqref{eq:two-field-branch-identity} yields
\[
  s'(v^*)
  =-
  \det\!\left(D F_{\lambda^*}|_{T\Delta^2}\right)
  \frac{
    \left.\dfrac{\dif}{\dif\lambda}
    \varphi(\dd^\lambda)
    \right|_{\lambda=\lambda^*}
  }{g_\lambda}
  <0.
\]
Thus the equilibrium is attracting tangentially. At stationarity the mixing
weight is interior, and the strict normal jump forces the two incident normal
velocities to point toward the interface. Hence the interface is also
attracting normally. Proposition~\ref{prop:sliding-positive-index} gives local
index $+1$.
\end{proof}

\begin{lemma}[Endpoint Corner Equilibria]
\label{lem:active-endpoint-index}
Under Assumption~\ref{ass:single-oversupply}, suppose an equilibrium lies in
the interior of a supply region on an active comparison arc and one incident
pure-response field vanishes there. Then the equilibrium is isolated and has
local index \(+1\).
\end{lemma}

\begin{proof}
Let
\[
  \varphi(\dd):=V_i^{(i)}(\dd)-V_k^{(i)}(\dd),
  \qquad
  F_\lambda:=(1-\lambda)F^{(i)}+\lambda F^{(k)}.
\]
By Lemma~\ref{lem:stationary-mixed-branch}, the stationary equations
$F_\lambda(\dd)=0$ have a unique smooth local branch $\dd^\lambda$.  Set
\[
  \psi(\lambda):=\varphi(\dd^\lambda).
\]
Lemma~\ref{lem:stationary-branch-monotonicity} gives
$\psi'(\lambda)>0$ at every tie. First suppose that
\[
  \lambda^*=0,
  \qquad
  F^{(i)}(\dd^*)=0,
  \qquad
  \psi(0)=0.
\]
Thus $\psi$ is strictly increasing on $[0,\delta]$ for some $\delta>0$.
In particular, the original endpoint equilibrium is isolated.

We compute its index by moving the switching curve, not by changing either
incident field.  For $\eta\ge0$ small, define a local piecewise field that
selects hub $i$ on $\{\varphi>\eta\}$ and hub $k$ on
$\{\varphi<\eta\}$, and let $G_\eta$ be its Filippov regularization.  The
original system is $G_0$.  Since $\psi$ is strictly increasing, for every
small $\eta\ge0$ there is a unique
$\lambda_\eta\in[0,\delta]$ such that
\[
  \psi(\lambda_\eta)=\eta,
\]
with $\lambda_0=0$ and $\lambda_\eta\in(0,\delta)$ when $\eta>0$.
The point $\dd^{\lambda_\eta}$ satisfies both
$F_{\lambda_\eta}(\dd^{\lambda_\eta})=0$ and
$\varphi(\dd^{\lambda_\eta})=\eta$, so it is an equilibrium of
$G_\eta$.

Choose a small disk $B$ around $\dd^*$ on which the stationary branch is the
only zero of the mixed equations and $F^{(k)}$ has no zero.  Every equilibrium
of $G_\eta$ in $B$ must be represented by some
$\lambda\in[0,1]$ with $F_\lambda(\dd)=0$.  The implicit-function theorem
then places it on the branch $\dd^\lambda$, and the switching condition forces
$\psi(\lambda)=\eta$.  Hence $\dd^{\lambda_\eta}$ is the unique equilibrium
of $G_\eta$ in $B$ for every small $\eta\ge0$.  Shrinking $B$ if necessary,
no $G_\eta$ contains the origin on $\partial B$.

For $\eta>0$, the mixing weight is interior.  Let $a_i$ and $a_k$ be
the normal components of $F^{(i)}$ and $F^{(k)}$ with the normal pointing
toward the $i$-selected side.  The active jump
$g_\lambda=a_k-a_i$ is strictly positive, while stationarity gives
$(1-\lambda_\eta)a_i+\lambda_\eta a_k=0$.  Hence
\[
  a_i=-\lambda_\eta g_\lambda<0,
  \qquad
  a_k=(1-\lambda_\eta)g_\lambda>0,
\]
so the shifted interface is attracting.  The stationary branch is unchanged by translating the comparison level,
and the signs in Lemma~\ref{lem:two-field-identity} are unchanged. Hence the
sliding flow is attracting along the shifted interface.  Thus
\[
  \operatorname{ind}_{G_\eta}(\dd^{\lambda_\eta})=+1
  \qquad(\eta>0)
\]
by Proposition~\ref{prop:sliding-positive-index}.

It remains to pass to $\eta=0$. Choose a smooth increasing function
$\sigma:\mathbb R\to[0,1]$ that equals $0$ on $(-\infty,-1]$ and $1$ on
$[1,\infty)$. For $\epsilon>0$, define the explicit local regularization
\[\begin{aligned}
      g_{\eta,\epsilon}(\dd)
 & :=\bigl(1-\sigma((\varphi(\dd)-\eta)/\epsilon)\bigr)F^{(k)}(\dd)\\
  &\qquad
  +
  \sigma((\varphi(\dd)-\eta)/\epsilon)F^{(i)}(\dd).
\end{aligned}
\]
This family is continuous in $(\dd,\eta)$ and is a convex regularization of
$G_\eta$. Since no $G_\eta$ contains the origin on $\partial B$, compactness
of $\partial B\times[0,\eta_0]$ gives a uniform positive separation from the
origin. Therefore one sufficiently small $\epsilon$ makes
$g_{\eta,\epsilon}$ zero-free on $\partial B$ for every
$\eta\in[0,\eta_0]$. Homotopy invariance of Brouwer degree gives
\[
  \deg(g_{\eta,\epsilon},B^\circ,0)
  =
  \deg(g_{0,\epsilon},B^\circ,0)
  \qquad
  \forall\eta\in[0,\eta_0].
\]
By Lemma~\ref{lem:index-well-defined}, this degree equals the local Filippov
index of the unique equilibrium in $B$. Taking $\eta\downarrow0$ proves
\[
  \operatorname{ind}_{G_0}(\dd^*)=+1.
\]
The case $\lambda^*=1$ is identical after replacing $\lambda$ by
$1-\lambda$ and choosing the opposite sign of the interface displacement.
\end{proof}

\begin{lemma}[Supply-Boundary Corner Equilibria]
\label{lem:continuous-junction-index}
Under Assumption~\ref{ass:single-oversupply}, every equilibrium on a supply
boundary, including an intersection with the closure of a comparison
interface, is isolated and has local index \(+1\).
\end{lemma}

\begin{proof}
Let \(d_i^*=b_i\). No other location can be oversupplied: if
\(d_j^*>b_j\), then
\[
  d_i^*+d_j^*
  >
  b_i+b_j
  >
  1,
\]
which is impossible. Thus the total unmatched mass is zero at \(\dd^*\), and
every incident pure-response field has the same value
\[
  Q^\top\dd^*
  -
  \dd^*.
\]
Because \(\dd^*\) is an equilibrium, every incident affine field vanishes at
\(\dd^*\).

By Lemma~\ref{lem:cell-representation}, each incident Jacobian is the
restriction of $(A^{(I,k)})^\top-\mathbf I$ to $T\Delta^2$ for the corresponding
oversupply set and selected hub. The two rows corresponding to locations other
than $i$ are strictly positive passenger rows. The remaining row is either the
positive passenger row $q_{i\cdot}$ or an idle-repositioning row $e_k^\top$.
Every stochastic matrix in the convex hull of these incident matrices is
therefore scrambling.
Lemma~\ref{lem:scrambling-spectrum} implies that every corresponding convex
combination of tangent Jacobians is nonsingular, Hurwitz, and has positive
determinant.

On each incident cell, the affine field at $\dd$ equals its tangent Jacobian
applied to $\dd-\dd^*$. If $0\in\widehat{\mathcal F}(\dd)$, then some convex
combination $J$ of the incident tangent Jacobians satisfies
\[
  J(\dd-\dd^*)=0.
\]
The nonsingularity just proved forces $\dd=\dd^*$, so the equilibrium is
isolated.

On a sufficiently small circle around $\dd^*$, a continuous
approximation used to compute Filippov's rotation can be chosen in the form
$J(\dd-\dd^*)$, where $J$ lies in this convex hull and varies continuously
through the interface transitions. It never vanishes. Convexly homotoping
$J$ to one fixed incident Hurwitz Jacobian stays within the same nonsingular
convex hull. The boundary rotation is therefore that of a Hurwitz affine
field, namely $+1$.
\end{proof}

\begin{lemma}[Coincidence of the solution sets]
\label{lem:inclusion-coincidence}
Under Assumption~\ref{ass:single-oversupply},
\[
  \widehat{\mathcal F}(\dd)=\mathcal F(\dd)
  \qquad
  \forall \dd\in\operatorname{int}(\Delta^2).
\]
The two inclusions have the same solutions from every initial state in $\Delta^2$.
\end{lemma}

\begin{proof}
Lemma~\ref{lem:no-inactive-tie} excludes inactive and triple ties. At an
interior tie, the active comparison derivative
\eqref{eq:single-over-comparison-derivative} is nonzero. The two tied hubs are
therefore strict maximizers on opposite sides of a regular switching curve,
so both associated pure-response fields occur as essential neighboring
values. These are exactly the extreme fields in the best-response convex hull.
At states with no unmatched mass, all pure-response fields coincide.
This proves equality in the interior.

At a vertex, only one side of a switching curve may lie in the simplex.
By Propositions~\ref{prop:basic} and~\ref{prop:tie-broken-filippov-representation},
every solution of either inclusion lies in the interior for all $t>0$.
Since the inclusions hold almost everywhere, their solution sets coincide
even for boundary initial states.
\end{proof}

\begin{proof}[Proof of Proposition~\ref{prop:verify-positive-index}]
Take $D=\Delta^2$. Proposition
\ref{prop:tie-broken-filippov-representation} gives strong positive invariance,
and Proposition~\ref{prop:tie-broken-finiteness} gives a finite equilibrium
set.
The selected cells and supply boundaries form a finite semialgebraic partition
near $D$; fixed-hub fields are continuous across supply boundaries.
Propositions~\ref{prop:active-switching} and
\ref{prop:negative-divergence} provide the non-repelling jump and negative
divergence conditions required by Assumption~\ref{ass:informal-core}.

Lemma~\ref{lem:single-oversupply} allows at most one oversupplied location,
and Lemma~\ref{lem:no-inactive-tie} excludes inactive and triple optimal ties.
Thus an equilibrium in the interior of a supply region is either an interior
cell equilibrium, a regular active sliding equilibrium, or an endpoint of an
active comparison arc. The remaining possibility is a supply-boundary
equilibrium, including an intersection with the closure of a comparison arc.
These four cases are isolated and have index $+1$ by
Lemmas~\ref{lem:ride-cell-index},
\ref{lem:stable-active-sliding},
\ref{lem:active-endpoint-index}, and
\ref{lem:continuous-junction-index}, respectively.
\end{proof}

\begin{proof}[Proof of Theorem~\ref{thm:three-unique-convergence}]
The tie-broken Filippov equilibrium set is finite by
Proposition~\ref{prop:tie-broken-finiteness}, and every equilibrium has index
$+1$ by Proposition~\ref{prop:verify-positive-index}. On the full simplex,
Proposition~\ref{prop:tie-broken-filippov-representation} gives strong positive
invariance and, under full demand, strict inwardness of every boundary
velocity. Theorem~\ref{thm:abstract-global-convergence} therefore gives one
tie-broken Filippov equilibrium and convergence of every solution to it.

By Lemma~\ref{lem:inclusion-coincidence}, the two inclusions have the same
solutions, including the constant ones. The unique tie-broken equilibrium is therefore the unique
MFE population state of the original game, and the convergence conclusion
holds for every solution of either inclusion.
\end{proof}

\subsection{Parameter Space and Genericity Tools}
\label{app:generic-tools}

This subsection introduces the full-demand parameter space and collects the
semialgebraic and transversality tools used in the two generic results that
follow. Appendix~\ref{app:tie-broken-generic-parity} applies these tools to
the local indices of the tie-broken Filippov equilibria.
Appendix~\ref{app:best-response-generic} then proves the additional
essentiality property needed to identify the original best-response inclusion
with the tie-broken Filippov inclusion.

Let
\[
  \Theta_+
  :=
  \left\{
    \theta=(\mathbf b,Q,\mathbf r,\gamma):
    \begin{array}{@{}l@{}}
      b_i>0,\ r_i>0,\ \gamma\in(0,1),\\
      q_{ij}>0,\ \sum_{j=1}^3 q_{ij}=1,
      \ \forall i,j
    \end{array}
  \right\}
\]
be the full-demand parameter space. Each row of \(Q\) lies in the interior of
the probability simplex. We use the Euclidean coordinates obtained from
\(\mathbf b\), \(\mathbf r\), \(\gamma\), and two independent coordinates
from each row of \(Q\). Lebesgue measure and null sets below refer to these
coordinates. A map is called \emph{universal} when both its state variables
and \(\theta\in\Theta_+\) are allowed to vary.

We use the finite-dimensional parametric transversality theorem together with
standard semialgebraic Sard and finiteness results
\cite{guillemin1974,bochnak1998}. All residual maps below are real analytic on
each open supply stratum and semialgebraic after their nonvanishing
denominators are cleared.

The genericity arguments are based on a common rank test. A
\emph{universal residual} treats the state, auxiliary Bellman variables, and
model primitives as variables. To show that such a residual has full row rank,
we suppose that a linear combination of its rows annihilates every variation.
Independent reward variations force the Bellman multipliers to vanish. Value
variations then remove the tie multipliers, row-wise variations of $Q$ remove
the stationarity multipliers, and variations of $b_i$ remove any multiplier
attached to a supply-boundary equation. Once the universal residual is a
submersion, parametric transversality gives the corresponding regularity for
almost every fixed primitive.

\subsubsection{Generic Tie Geometry}

A smooth map is a \emph{submersion} when its derivative has full row rank.
A value is \emph{regular} when the derivative has full row rank at every
point in its inverse image. Parametric transversality implies that, outside a
Lebesgue-null set of parameter values, the specialized maps have zero as a
regular value.

On a fixed supply region, the entries of \(P^{(k)}\), \(\mathbf g\), and
\(\mathbf V^{(k)}\) are rational functions of \(\dd\) and \(\theta\), with
nonvanishing denominators. For fixed \(I,k\), define
\[
  \Phi_{I,k;\ell}(\dd,\theta)
  :=
  V_k^{(k)}(\dd,\theta)-V_\ell^{(k)}(\dd,\theta),
\]
and, for distinct \(\ell,m\ne k\),
\[
  \Phi_{I,k;\ell m}(\dd,\theta)
  :=
  \begin{pmatrix}
    V_k^{(k)}(\dd,\theta)-V_\ell^{(k)}(\dd,\theta)\\
    V_k^{(k)}(\dd,\theta)-V_m^{(k)}(\dd,\theta)
  \end{pmatrix}.
\]

\begin{lemma}[Universal Comparison Submersions]
\label{lem:generic-comparisons}
The universal pairwise comparison map is a submersion to
\(\mathbb R\), and the universal triple-comparison map is a submersion to
\(\mathbb R^2\).
\end{lemma}

\begin{proof}
On a fixed supply region,
\[
  \mathbf V^{(k)}
  =
  \mathcal R^{(k)}
  \operatorname{diag}(m_1,m_2,m_3)\mathbf r.
\]
Therefore,
\[
  D_{\mathbf r}\mathbf V^{(k)}
  =
  \mathcal R^{(k)}
  \operatorname{diag}(m_1,m_2,m_3),
\]
which is invertible. The pairwise comparison applies the nonzero row
\(e_k^\top-e_\ell^\top\). The two triple comparisons apply the rank-two
matrix whose rows are \(e_k^\top-e_\ell^\top\) and
\(e_k^\top-e_m^\top\). Composition with an invertible matrix preserves rank.
\end{proof}

\begin{proposition}[Generic Lower-Dimensional Tie Geometry]
\label{prop:generic-switching}
There exists a Lebesgue-null semialgebraic set
\[
  \mathcal Z_{\rm tie}\subset\Theta_+
\]
such that, for every
\(\theta\in\Theta_+\setminus\mathcal Z_{\rm tie}\), every pairwise
optimal-tie set in the interior of the state simplex is a finite union of
regular analytic arcs and isolated points, triple ties are finite, tie arcs
meet supply boundaries transversally, and no optimal tie has nonempty relative
interior in a supply region.
\end{proposition}

\begin{proof}
By Lemma~\ref{lem:generic-comparisons} and parametric transversality, outside
a Lebesgue-null set of parameters, zero is a regular value of every pairwise
comparison and every triple-comparison map. A regular scalar zero set in a
two-dimensional supply region is a one-dimensional analytic submanifold,
whereas a regular two-component zero set is zero-dimensional.
Semialgebraicity gives finitely many connected components.

To treat a supply-boundary stratum, append the equations
\[
  d_i-b_i=0
\]
defining that stratum. Variations of \(\mathbf r\) eliminate the comparison
multipliers. Independent variations of the corresponding \(b_i\) then
eliminate the boundary multipliers. The augmented universal maps are
therefore submersions. Parametric transversality gives transversal
intersections with supply boundaries and excludes overdetermined
coincidences.

The exceptional set is a finite union of projections of semialgebraic
critical-point systems. It is therefore semialgebraic, and the
semialgebraic Sard theorem gives Lebesgue measure zero. Finally, a regular
scalar zero set has empty interior, so no pairwise optimal tie occupies an
open part of a supply region.
\end{proof}

\subsubsection{Generic Regularity of Equilibrium Strata}

We next introduce a residual system that describes stationary mixtures of
optimal pure-response fields. This system is used in
Appendix~\ref{app:tie-broken-generic-parity} to exclude index-zero
tie-broken equilibria.

Fix the relative interior of a supply region \(R_I\) with \(S(\dd)>0\).
Let \(K\) be the set of optimal hubs. Let the nonempty set \(L\subseteq K\)
contain exactly the hubs receiving positive stationary mixing weight. Write
\((\lambda_k)_{k\in L}\) for these positive weights, with
\(\sum_{k\in L}\lambda_k=1\), and define
\[
  F^{(I,\lambda)}(\dd)
  :=
  \sum_{k\in L}\lambda_k F^{(I,k)}(\dd).
\]

There are two intrinsic state coordinates, \(|L|-1\) independent mixing
weights, three value coordinates, and one common maximal value \(M\). Thus the
unknown dimension is
\[
  2+(|L|-1)+3+1=|L|+5.
\]
The residual has two intrinsic stationarity equations, three Bellman
equations, and one tie equation for each hub in \(K\), for a total of
\[
  2+3+|K|=|K|+5
\]
equations.

\begin{center}
\captionof{table}{Intrinsic dimension count for a fixed optimal set \(K\)
and positive mixing support \(L\subseteq K\).}
\label{tab:generic-dimension-count}
\small
\renewcommand{\arraystretch}{1.08}
\begin{tabularx}{\columnwidth}{@{}Xcc@{}}
\toprule
Variable block & Dimension & Residual equations \\
\midrule
State \(\dd\in\Delta^2\)
& \(2\) & \(2\) stationarity \\

Mixing weights on \(L\)
& \(|L|-1\) & \(0\) \\

Bellman values
& \(3\) & \(3\) Bellman \\

Common maximum \(M\)
& \(1\) & \(|K|\) ties \\
\midrule
Total
& \(|L|+5\) & \(|K|+5\) \\
\bottomrule
\end{tabularx}
\end{center}

The stationarity equations are
\begin{equation}
\label{eq:generic-flow}
  F^{(I,\lambda)}(\dd)=0
  \qquad\text{in }T\Delta^2.
\end{equation}
The Bellman equations are
\begin{equation}
\label{eq:generic-bellman}
  V_i-m_i r_i
  -\gamma m_i\sum_j q_{ij}V_j
  -\gamma(1-m_i)M
  =0,
  \quad i=1,2,3,
\end{equation}
and the optimal-hub tie equations are
\begin{equation}
\label{eq:generic-ties}
  V_k-M=0,
  \qquad k\in K.
\end{equation}
The strict inequalities
\[
  V_a<M\quad(a\notin K),
  \qquad
  \lambda_k>0\quad(k\in L)
\]
select an open part of the zero set and do not affect the rank calculation.

\begin{lemma}[Universal Equilibrium Submersion]
\label{lem:equilibrium-transversality}
For every pair
\(\varnothing\ne L\subseteq K\), the universal residual
\eqref{eq:generic-flow}--\eqref{eq:generic-ties} is a submersion at every zero
on every open supply stratum.
\end{lemma}

\begin{proof}
Suppose that a linear combination of the residual rows annihilates every
variation of the state, mixing weights, values, and primitives.

Varying \(r_i\) affects Bellman residual \(i\) with the nonzero coefficient
\(-m_i\). Hence all Bellman multipliers vanish. Variations of \(V_k\), for
\(k\in K\), then eliminate the tie-equation multipliers.

Only the two stationarity multipliers remain. A tangent variation of one row
of \(Q\) changes the passenger inflow by
\[
  \min\{d_i,b_i\}\,\delta q_{i\cdot}.
\]
The scalar coefficient is positive, and tangent variations of one stochastic
row span the two-dimensional tangent space of the simplex. The two
stationarity multipliers must therefore vanish. Hence the universal residual
is a submersion.
\end{proof}

For a supply-boundary stratum, append every equality \(d_i-b_i=0\) defining
the stratum.

\begin{lemma}[Boundary-Stratum Equilibrium Submersion]
\label{lem:equilibrium-boundary-transversality}
Every augmented universal equilibrium residual is a submersion at each zero.
\end{lemma}

\begin{proof}
The multiplier argument in
Lemma~\ref{lem:equilibrium-transversality} first eliminates the stationarity,
Bellman, and tie-equation multipliers. Independent variations of the
corresponding \(b_i\) then eliminate the multipliers on the appended
supply-boundary equations.
\end{proof}

\begin{proposition}[Generic Regularity of Equilibrium Strata]
\label{prop:generic-equilibrium-strata}
There exists a Lebesgue-null semialgebraic set
\[
  \mathcal Z_{\rm eq}\subset\Theta_+
\]
such that, for every
\(\theta\in\Theta_+\setminus\mathcal Z_{\rm eq}\), the equilibrium residual
with \(L=K\) has only regular isolated zeros on every open supply stratum with
\(S(\dd)>0\), every stratum with \(L\subsetneq K\) is empty, no equilibrium
with \(S(\dd)>0\) lies on a supply boundary, and an invariant distribution of
\(Q\) lying in \(S(\dd)=0\) does not lie on a supply boundary.
\end{proposition}

\begin{proof}
Parametric transversality applied to
Lemma~\ref{lem:equilibrium-transversality} gives, outside a Lebesgue-null
parameter set, a specialized zero set of dimension
\[
  |L|-|K|
\]
on every open supply, optimal-set, and positive-support stratum. Hence the
zero set is zero-dimensional and regular when \(L=K\), and it is empty when
\(L\subsetneq K\). Every zero-dimensional semialgebraic set is finite.

Appending a supply-boundary equality adds one equation but no new unknown. Lemma~\ref{lem:equilibrium-boundary-transversality}
therefore makes every such zero set empty outside another Lebesgue-null set.

When \(S(\dd)=0\), stationarity reduces to
\[
  Q^\top\dd=\dd.
\]
Full demand makes \(Q\) positive, so this equation has a unique invariant
distribution. For each \(i\), the additional equality \(d_i=b_i\) defines a
proper semialgebraic condition in parameter space because \(b_i\) is a free
parameter. We enlarge the exceptional set by these finitely many null
semialgebraic sets.

There are finitely many supply, optimal-set, support, and boundary strata.
The total exceptional set is a finite union of projections of semialgebraic
systems consisting of the residual equations and the relevant
rank-deficiency minors. It is therefore semialgebraic and has Lebesgue
measure zero.
\end{proof}

\subsection{Generic Parity of Tie-Broken Equilibria}
\label{app:tie-broken-generic-parity}

We now combine the generic tie geometry with the equilibrium residual. The
result is that every tie-broken equilibrium is locally nondegenerate: an
interior zero has a nonsingular cell Jacobian, a two-field equilibrium has a
nonzero normal or tangential derivative as appropriate, and a triple-tie
corner has a nondegenerate velocity triangle.

Define
\[
  \mathcal Z_{\rm tb}
  :=
  \mathcal Z_{\rm tie}\cup\mathcal Z_{\rm eq}.
\]

\begin{proposition}[Generic Nondegeneracy of Tie-Broken Equilibria]
\label{prop:generic-tb-nondegeneracy}
For every
\[
  \theta\in\Theta_+\setminus\mathcal Z_{\rm tb},
\]
every equilibrium of the tie-broken Filippov dynamics has local index
\(+1\) or \(-1\).
\end{proposition}

\begin{proof}
Fix
\[
  \theta\in\Theta_+\setminus\mathcal Z_{\rm tb}
\]
and let \(\dd^*\in\widehat{\mathcal E}\).

Suppose first that \(S(\dd^*)>0\). By
Proposition~\ref{prop:tie-broken-filippov-representation}, stationarity can
be represented by positive weights on a set \(L\) of essential optimal hubs.
Thus \(L\subseteq K(\dd^*)\). Proposition
\ref{prop:generic-equilibrium-strata} gives
\[
  L=K(\dd^*),
\]
and excludes supply-boundary equilibria. Proposition
\ref{prop:generic-switching} leaves three possible local configurations.

\paragraph{Interior cell equilibrium.}
Suppose \(K(\dd^*)=\{k\}\). Then
\[
  F^{(I,k)}(\dd^*)=0.
\]
For fixed \(\dd\), the Bellman equations and the equation \(V_k=M\) have a
unique solution in \((\mathbf V,M)\). Consequently, the augmented equilibrium
residual is locally equivalent to the reduced stationarity equation
\(F^{(I,k)}(\dd)=0\). Regularity in
Proposition~\ref{prop:generic-equilibrium-strata} therefore implies that
\[
  D F^{(I,k)}(\dd^*)\big|_{T\Delta^2}
\]
is nonsingular. The equilibrium is a nondegenerate zero of a smooth planar
field, so
\[
  \operatorname{ind}_{\widehat{\mathcal F}}(\dd^*)
  =
  \operatorname{sign}
  \det\!\left(
    D F^{(I,k)}(\dd^*)\big|_{T\Delta^2}
  \right)
  \in\{-1,+1\}.
\]

\paragraph{Two-field equilibrium.}
Suppose \(K(\dd^*)=\{k,\ell\}\). The tie set is a regular switching arc by
Proposition~\ref{prop:generic-switching}. Choose a local coordinate \(u\)
normal to the arc and a coordinate \(v\) along it, with the arc given by
\(u=0\), the \(k\)-selected side given by \(u>0\), and the \(\ell\)-selected
side given by \(u<0\). Let
\[
  F_\lambda
  :=
  (1-\lambda)F^{(I,k)}
  +
  \lambda F^{(I,\ell)},
  \qquad
  \lambda\in(0,1).
\]
Write its normal and tangential components as
\[
  F_\lambda(u,v)
  =
  \bigl(g(u,v,\lambda),h(u,v,\lambda)\bigr).
\]
The reduced stationarity-tie residual is
\begin{equation}
\label{eq:generic-sliding-residual}
  \mathscr R_{\rm sl}(u,v,\lambda)
  :=
  \bigl(g(u,v,\lambda),h(u,v,\lambda),u\bigr).
\end{equation}
Regularity of the equilibrium stratum gives
\[
  \det D\mathscr R_{\rm sl}(0,v^*,\lambda^*)\ne0.
\]
Direct expansion along the last row yields
\begin{equation}
\label{eq:generic-sliding-jacobian}
  \det D\mathscr R_{\rm sl}
  =
  g_vh_\lambda-g_\lambda h_v.
\end{equation}

If the switching arc is active, Proposition~\ref{prop:active-switching}
gives $g_\lambda>0$. By
Lemma~\ref{lem:two-field-identity}, regularity of the residual implies
\[
  0\ne\det D\mathscr R_{\rm sl}
  =-g_\lambda
  \frac{\dif}{\dif v}
  h\bigl(0,v,\lambda(v)\bigr).
\]
Hence the derivative of the sliding flow is nonzero. At stationarity the
mixing weight is interior; together with $g_\lambda>0$, the zero-normal
condition implies that the two incident normal velocities point toward the
switching curve. The equilibrium is therefore a hyperbolic
pseudo-equilibrium. It is a pseudo-node when the sliding derivative is
negative and a pseudo-saddle when it is positive. Proposition~10 of
\citet{casimiro2024} gives local index $+1$ in the first case and $-1$ in the
second.

If the switching arc is inactive, Proposition
\ref{prop:inactive-switching} gives \(g_\lambda=0\) all along the arc. Equation
\eqref{eq:generic-sliding-jacobian} then becomes
\[
  \det D\mathscr R_{\rm sl}
  =
  g_vh_\lambda\ne0.
\]
Thus the common normal velocity crosses zero transversally along the arc, and
the two incident fields have a nonzero tangential jump.

Since \(\lambda\) is the weight on \(f_-\), choose a smooth transition
function \(\sigma\) equal to \(1\) on \((-\infty,-1]\) and \(0\) on
\([1,\infty)\), with \(\sigma'<0\) on \((-1,1)\). Set
\[
  f_\varepsilon(u,v)
  =
  \bigl(1-\sigma(u/\varepsilon)\bigr)f_+(u,v)
  +
  \sigma(u/\varepsilon)f_-(u,v).
\]
Let \(\vartheta\) be the local inverse of \(\sigma\). A zero of the regularized
field near the equilibrium is equivalent to
\[
  g\bigl(\varepsilon\vartheta(\lambda),v,\lambda\bigr)=0,
  \qquad
  h\bigl(\varepsilon\vartheta(\lambda),v,\lambda\bigr)=0.
\]
At \(\varepsilon=0\), the Jacobian of these equations with respect to
\((v,\lambda)\) has determinant \(g_vh_\lambda\ne0\). The
implicit-function theorem therefore gives a unique nearby regularized zero.
At that zero,
\[
  \det Df_\varepsilon
  =
  -\frac{\sigma'}{\varepsilon}g_vh_\lambda+O(1),
\]
which is nonzero for all sufficiently small \(\varepsilon\). Hence the zero is
nondegenerate. Its local degree, and hence the local Filippov index, is
\(+1\) or \(-1\).

\paragraph{Corner equilibrium.}
Suppose \(K(\dd^*)=\{1,2,3\}\). Proposition
\ref{prop:generic-switching} implies that two independent comparison
functions are local coordinates and that the three selected cells meet
transversally. Set
\[
  v_k:=F^{(I,k)}(\dd^*),
  \qquad k=1,2,3.
\]
Since \(L=K\), there are strictly positive weights satisfying
\[
  \lambda_1v_1+\lambda_2v_2+\lambda_3v_3=0,
  \qquad
  \lambda_1+\lambda_2+\lambda_3=1.
\]
The derivative of the stationarity equations with respect to two independent
mixing weights has columns
\[
  v_2-v_1
  \qquad\text{and}\qquad
  v_3-v_1.
\]
If these columns were linearly dependent, the two mixing-weight columns of
the full reduced residual would have rank at most one, contradicting the
regularity in Proposition~\ref{prop:generic-equilibrium-strata}. Hence the
three incident velocities form a nondegenerate triangle. The strictly
positive stationary weights place the origin in the interior of that
triangle.

Choose the isolating circle so small that the three cell velocities on it are
uniformly close to $v_1,v_2,v_3$, respectively. Filippov's rotation may be
computed by a continuous approximation that interpolates through the convex
segment at each switching crossing. Shrinking the circle to $\dd^*$ deforms
this approximation to the oriented polygonal loop through $v_1,v_2,v_3$.
Because the origin lies in the interior of the nondegenerate velocity triangle,
the homotopy is zero-free. The triangle winds once around the origin, clockwise
or counterclockwise. Therefore
\[
  \operatorname{ind}_{\widehat{\mathcal F}}(\dd^*)
  \in\{-1,+1\}.
\]

It remains to consider \(S(\dd^*)=0\). In this region all pure-response fields
coincide and
\[
  F(\dd)=Q^\top\dd-\dd.
\]
By Proposition~\ref{prop:generic-equilibrium-strata}, the invariant
distribution does not lie on a supply boundary. Full demand makes \(Q\)
positive. Hence the eigenvalue \(1\) of \(Q^\top\) is simple and every other
eigenvalue has modulus strictly less than one. It follows that
\[
  (Q^\top-\mathbf I)\big|_{T\Delta^2}
\]
is Hurwitz and has positive determinant. Thus this equilibrium is
nondegenerate and has local index \(+1\).

The listed cases exhaust all tie-broken equilibria outside
\(\mathcal Z_{\rm tb}\).
\end{proof}

\begin{proof}[Proof of Corollary~\ref{cor:generic-odd-parity}]
Fix
\[
  \theta\in\Theta_+\setminus\mathcal Z_{\rm tb}.
\]
The set \(\widehat{\mathcal E}\) is finite by
Proposition~\ref{prop:tie-broken-finiteness}, and
Proposition~\ref{prop:generic-tb-nondegeneracy} gives
\[
  \operatorname{ind}_{\widehat{\mathcal F}}(\dd^*)
  \in\{-1,+1\}
  \qquad
  \forall\dd^*\in\widehat{\mathcal E}.
\]

On the full simplex, Proposition
\ref{prop:tie-broken-filippov-representation} gives strong positive invariance
and strict inwardness of every boundary velocity under full demand.
Proposition~\ref{prop:abstract-index-balance} therefore gives
\[
  \sum_{\dd^*\in\widehat{\mathcal E}}
  \operatorname{ind}_{\widehat{\mathcal F}}(\dd^*)
  =1.
\]
Let \(n_+\) and \(n_-\) denote the numbers of equilibria with indices \(+1\)
and \(-1\), respectively. Then
\[
  n_+-n_-=1,
\]
and consequently
\[
  \#\widehat{\mathcal E}
  =
  n_++n_-
  =
  1+2n_-.
\]
Thus \(\#\widehat{\mathcal E}\) is odd.
\end{proof}

\subsection{Generic Behavior of the Original Best-Response Inclusion}
\label{app:best-response-generic}

The preceding subsection concerns only the tie-broken Filippov dynamics. We
now ask when no common tie-breaking convention is needed. The additional
step is to show that every tied optimal pure-response field occurs in a
neighboring full-dimensional selected cell. The original best-response
inclusion then coincides on the whole simplex with the Filippov
regularization of the lexicographically selected field.

\begin{proposition}[Generic Equality of the Two Inclusions]
\label{prop:generic-inclusion-equality}
We may choose the Lebesgue-null semialgebraic set \(\mathcal Z_{\rm tie}\)
in Proposition~\ref{prop:generic-switching} so that for every
\[
  \theta\in\Theta_+\setminus\mathcal Z_{\rm tie},
\]
one has
\[
  \mathcal F(\dd)
  =
  \widehat{\mathcal F}(\dd)
  \qquad
  \forall\,\dd\in\Delta^2.
\]
\end{proposition}

\begin{proof}
Fix
\[
  \theta\in\Theta_+\setminus\mathcal Z_{\rm tie}
\]
and \(\dd\in\operatorname{int}(\Delta^2)\).

If \(S(\dd)=0\), all pure-response fields coincide, so the equality is
immediate. Suppose \(S(\dd)>0\).

If the optimal hub is unique, both inclusions are the singleton containing
the corresponding pure-response field.

Suppose exactly two hubs \(k\) and \(\ell\) are optimal. By
Proposition~\ref{prop:generic-switching}, their tie set is locally a regular
switching arc. The proof of
Lemma~\ref{lem:branch-characterization} shows that the sign of
\[
  V_k^{(k)}-V_\ell^{(k)}
\]
is also the sign of
\[
  V_k^{(k)}-V_\ell^{(\ell)}.
\]
The regular comparison therefore changes sign across the arc. On one side
\(k\) is the strict maximizer, and on the other side \(\ell\) is the strict
maximizer. Both pure-response fields are consequently essential neighboring
values.

Suppose all three hubs are optimal. By
Proposition~\ref{prop:generic-switching}, two independent comparison
functions are local coordinates. The three regions in which one diagonal
branch value is strictly greater than the other two are all nonempty.
Therefore all three pure-response fields occur in neighboring
full-dimensional selected cells and are essential.

Proposition~\ref{prop:tie-broken-filippov-representation} now gives
\[
  \widehat{\mathcal F}(\dd)
  =
  \operatorname{co}
  \{F^{(k)}(\dd):k\in K(\dd)\}
  =
  \mathcal F(\dd).
\]

It remains to consider boundary ties. Apply the argument of
Proposition~\ref{prop:generic-switching} on each open edge and at each
vertex. The comparison maps retain full rank in \(\mathbf r\) by
Lemma~\ref{lem:generic-comparisons}, since \(m_i=1\) when \(d_i=0\).
At supply boundaries we again append the equations \(d_j-b_j=0\) and
vary the corresponding \(b_j\) independently. We enlarge
\(\mathcal Z_{\rm tie}\) by the resulting null semialgebraic sets.

By parametric transversality, no tie occurs at a vertex. On an open edge,
which is one-dimensional, triple ties and ties at supply boundaries are
excluded, and each pairwise tie is a simple zero of the comparison along
the edge. Thus each tied hub is strictly optimal on one side of the tie
and, by continuity, on open sets in the simplex interior arbitrarily close
to the tie. Both hubs are therefore essential, and the same equality
follows from Proposition~\ref{prop:tie-broken-filippov-representation}.
\end{proof}

\begin{proposition}[Generic Finiteness of the MFE Population-State Set]
\label{prop:generic-finiteness}
For every
\[
  \theta\in\Theta_+\setminus\mathcal Z_{\rm tie},
\]
the set \(\mathcal E\) of MFE population states is finite and satisfies
\[
  \mathcal E=\widehat{\mathcal E}.
\]
\end{proposition}

\begin{proof}
Every MFE population state lies in
\(\operatorname{int}(\Delta^2)\) by
Proposition~\ref{prop:basic}. At every interior state,
Proposition~\ref{prop:generic-inclusion-equality} gives
\[
  \mathcal F(\dd)=\widehat{\mathcal F}(\dd).
\]
Hence
\[
  0\in\mathcal F(\dd)
  \quad\Longleftrightarrow\quad
  0\in\widehat{\mathcal F}(\dd),
\]
and therefore
\[
  \mathcal E=\widehat{\mathcal E}.
\]
The set \(\widehat{\mathcal E}\) is finite by
Proposition~\ref{prop:tie-broken-finiteness}.
\end{proof}

\begin{theorem}[Generic Point Convergence of the Best-Response Inclusion]
\label{thm:generic-point-convergence}
For every
\[
  \theta\in\Theta_+\setminus\mathcal Z_{\rm tie},
\]
every solution of the original best-response inclusion converges to one MFE
population state.
\end{theorem}

\begin{proof}
Let \(\dd(\cdot)\) be a solution of the original best-response inclusion.
Under full demand, Proposition~\ref{prop:basic} implies that
\[
  \dd(t)\in\operatorname{int}(\Delta^2)
  \qquad
  \forall t>0.
\]
Proposition~\ref{prop:generic-inclusion-equality} therefore gives
\[
  \mathcal F(\dd(t))
  =
  \widehat{\mathcal F}(\dd(t))
  \qquad
  \forall t>0.
\]
For every \(\tau>0\), the shifted path
\[
  t\longmapsto\dd(t+\tau)
\]
is consequently a solution of the tie-broken Filippov inclusion.
Theorem~\ref{thm:tie-broken-convergence} gives
\[
  \dd(t)\longrightarrow\dd^\infty
  \in\widehat{\mathcal E}.
\]
Finally,
Proposition~\ref{prop:generic-finiteness} gives
\(\widehat{\mathcal E}=\mathcal E\), so the limit is an MFE population state
of the original game.
\end{proof}

\section{Additional Numerical Details}
\label{app:numerics}

\begin{figure*}[t]
    \centering
    \includegraphics[width=\textwidth]
    {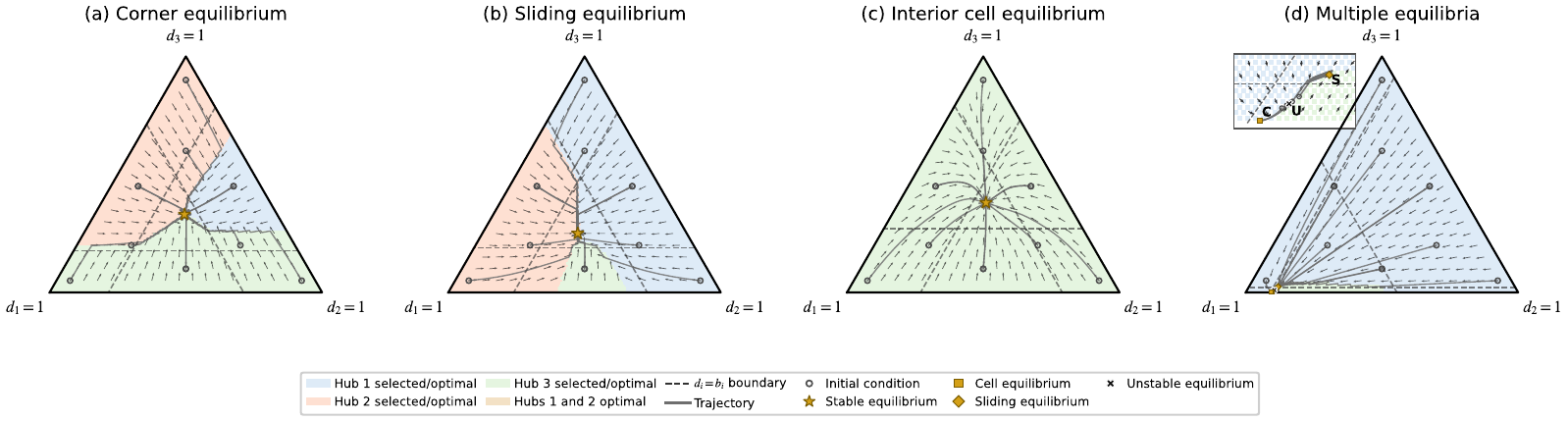}
    \caption{Four equilibrium configurations of the tie-broken Filippov
    dynamics. Background colors identify the hub selected by the
    lexicographic rule, dashed lines are supply boundaries, gray curves are
    representative trajectories, and open circles are initial states.
    Panel~(a) has a corner equilibrium, Panel~(b) has a sliding
    equilibrium, and Panel~(c) has an interior cell equilibrium.
    Panel~(d) has an attracting interior cell equilibrium \(C\), an attracting sliding
    equilibrium \(S\), and a tangentially unstable sliding equilibrium \(U\);
    the inset enlarges the region containing these three equilibria.}
    \label{fig:tiebroken-cases}
\end{figure*}

\begin{figure*}[!t]
    \centering
    \includegraphics[width=0.82\textwidth]{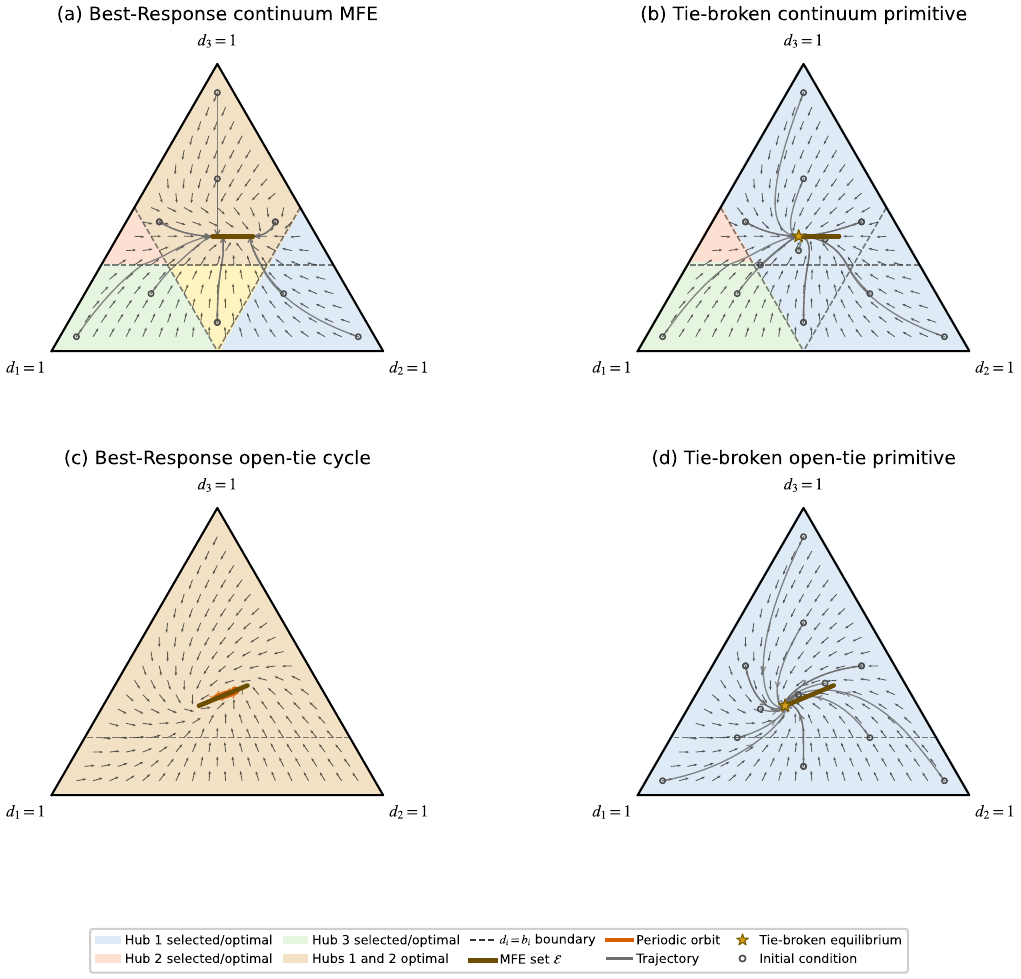}
    \caption{Best-response and tie-broken dynamics for two open-value-tie
    primitives. The left column shows the best-response inclusion, and the
    right column shows lexicographic tie-breaking for the same primitives.
    Background colors in the left column indicate the set of Bellman-optimal
    hubs, whereas colors in the right column indicate the selected hub.
    The top row uses the primitive with a continuum of MFE states. The bottom
    row uses the open-value-tie primitive admitting an exact periodic
    best-response solution. Thick brown segments are sets of MFE population states of the
    underlying game, gold stars mark the equilibria selected by tie-breaking,
    and the orange curve in Panel~(c) is the exact periodic orbit.}
    \label{fig:br-tb-comparison}
\end{figure*}

We use Python with NumPy and Matplotlib for the figures. The four configurations
in Figure~\ref{fig:tiebroken-cases} and the top row of
Figure~\ref{fig:br-tb-comparison} use \(\gamma=9/10\); the bottom row uses
\(\gamma=1/2\). For these figures, we specify the demand matrices and rewards as
rational numbers and use floating-point arithmetic to compute and plot the
trajectories. We report equilibrium coordinates exactly when a compact
rational expression is available.

\paragraph{Interpretation.}
The first three panels of Figure~\ref{fig:tiebroken-cases} illustrate the
three local equilibrium types appearing in the theory. Panel~(d) demonstrates
that the tie-broken dynamics can have several isolated equilibria with
different local indices. Figure~\ref{fig:br-tb-comparison} isolates the role of
open optimal-hub ties. In the left panels, the best-response inclusion retains
the freedom to mix between tied hubs throughout a two-dimensional region. In
the right panels, lexicographic tie-breaking selects hub \(1\) throughout that
region. The continuum of underlying MFE states remains visible as the brown
segment, but only its hub-\(1\) endpoint is an equilibrium of the tie-broken
dynamics. The periodic best-response orbit in Panel~(c) is consequently not
admissible in Panel~(d).

\subsection{Numerical Procedure}

For the three-location experiments, the code solves the branch equation
for each state \(\dd\) and candidate hub \(k\),
\[
  \bigl(\mathbf I-\gamma P^{(k)}(\dd)\bigr)
  \mathbf V^{(k)}(\dd)
  =
  \mathbf g(\dd).
\]
By Lemma~\ref{lem:branch-characterization}, the Bellman-optimal hubs are
identified by comparing the diagonal branch values \(V_k^{(k)}(\dd)\).

The background regions are evaluated pointwise on a dense grid of the simplex.
Each grid point is colored according to its computed optimal-hub set or its
lexicographically selected hub. The plotting code uses a rasterized pointwise
fill rather than interpolating colors across triangulation cells. This avoids
artificial narrow strips when a mesh triangle crosses a switching curve.

For the tie-broken panels in Figure~\ref{fig:tiebroken-cases}, the vector
field is single valued away from the lower-dimensional switching set. To draw
representative Filippov trajectories near an exact switching boundary, the
code uses the near-optimal hub set
\begingroup
\setlength{\thickmuskip}{2mu} \setlength{\medmuskip}{2mu} \setlength{\thinmuskip}{2mu}
\[
  K_\eta(\dd)
  =
  \left\{
    k:
    V_k^{(k)}(\dd)
    \ge
    \max_\ell V_\ell^{(\ell)}(\dd)-\eta
  \right\},
  \;
  \eta=2\times10^{-4},
\]
\endgroup
and selects the minimum-norm point of
\[
  \operatorname{co}
  \left\{
    F^{(k)}(\dd):
    k\in K_\eta(\dd)
  \right\}.
\]
Denote this numerical selection by \(F^{\rm num}_\eta(\dd)\). For three
locations, the minimization is performed by checking the vertices, edges, and
full triangle of the near-optimal velocity hull. Because \(K_\eta\) may include suboptimal hubs, the curves are illustrative.
We do not claim that the scheme converges to a solution of the exact Filippov
inclusion.

The resulting trajectories use the projected Euler update
\[
  \dd^{n+1}
  =
  \Pi_{\Delta^2}
  \bigl(
    \dd^n+hF^{\rm num}_\eta(\dd^n)
  \bigr),
  \qquad
  h=\frac{1}{50}.
\]
The projection removes only accumulated floating-point error.
The inset in Panel~(d) of Figure~\ref{fig:tiebroken-cases} uses \(h=1/200\).
Each full portrait uses twelve fixed initial states.

Panel~(a) of Figure~\ref{fig:br-tb-comparison} uses the same
minimum-norm rule with tolerance $\eta$. The displayed trajectories
approach the MFE segment and stop when the velocity hull contains zero.
Other best-response selections may move along the segment. Panel~(c) plots the exact periodic trajectory generated by the
state-dependent mixing rule described below.

The right panels of Figure~\ref{fig:br-tb-comparison} directly integrate the
lexicographically selected pure-response field
\[
  F^{(\min K(\dd))}(\dd)
\]
with step size \(h=1/50\) and tie tolerance $10^{-8}$. On the full-dimensional open value-tie regions, this
selects hub \(1\) throughout. Near a lower-dimensional switching boundary, small-step switching gives a
visual approximation of the associated crossing or sliding behavior. We use
these curves only to illustrate the phase portrait and do not claim numerical
convergence of this Euler rule to every Filippov solution.

For tie-broken Filippov equilibria, the numerical residual is the minimum norm
over the convex hull of the selected pure-response fields occurring in neighboring
two-dimensional cells. For best-response equilibria, the residual is the
minimum norm over all Bellman-optimal pure-response fields. All reported residuals are
at machine precision. Local calculations use the tangent chart
\((d_1,d_2)\), with \(d_3=1-d_1-d_2\).

\subsection{Three-Location Equilibrium Configurations}

This subsection supplies the exact primitives and local calculations for
Figure~\ref{fig:tiebroken-cases}. The first three panels isolate the three
local equilibrium types used in the theory. The fourth panel combines several
such equilibria and verifies the global index balance.

\subsubsection{Panel (a): Corner Equilibrium}

The primitives are
\[\renewcommand{\arraystretch}{1.6}
  B=
  \begin{pmatrix}
    \frac{37}{250} & \frac{1}{250}  & \frac{17}{125}\\
    \frac{7}{500}  & \frac{43}{250} & \frac{3}{100}\\
    \frac{1}{20} & \frac{21}{500} & \frac{21}{250}
  \end{pmatrix},
\]
\[
  \mathbf r
  =
  \left(
    1,\frac{22}{17},\frac{27}{17}
  \right),
  \qquad
  \mathbf b
  =
  \left(
    \frac{36}{125},\frac{27}{125},\frac{22}{125}
  \right).
\]
The displayed equilibrium is
\[
  \dd^*
  =
  \left(
    \frac{17}{50},
    \frac{33}{100},
    \frac{33}{100}
  \right).
\]
All three locations are oversupplied, and
\[
  V_1^{(1)}(\dd^*)
  =
  V_2^{(2)}(\dd^*)
  =
  V_3^{(3)}(\dd^*)
  =
  \frac{144}{17}.
\]

In the tangent chart, the three incident fields are
\[
  v_1
  =
  \left(
    \frac{24}{125},-\frac{14}{125}
  \right),
  \qquad
  v_2
  =
  \left(
    -\frac{16}{125},\frac{26}{125}
  \right),
\]
\[
  v_3
  =
  \left(
    -\frac{16}{125},-\frac{14}{125}
  \right).
\]
They satisfy
\[
  \frac{2}{5}v_1
  +
  \frac{7}{20}v_2
  +
  \frac{1}{4}v_3
  =
  0.
\]
The selected cells occur in the counterclockwise order \(1,2,3\) around
\(\dd^*\), and
\[
  \det(v_1,v_2)=\frac{16}{625},
  \qquad
  \det(v_2,v_3)=\frac{128}{3125},
\]
\[
  \det(v_3,v_1)=\frac{112}{3125}.
\]
All three determinants are positive, so the incident velocity polygon winds
once positively around the origin. The corner equilibrium therefore has local
index \(+1\).

The corner equilibrium illustrates why Theorem~5.4 of
\citet{neumann2024} does not cover this example. Among strategies
that are uniquely optimal somewhere, Assumption~A4 there permits at
most two to be optimal at any given state. Here each hub is uniquely
optimal in an adjacent cell, and all three are optimal at $\dd^*$.
That theorem also imposes acyclicity conditions on the switching graphs
and allows eventual confinement to a tie set. Our planar argument
requires no such conditions and gives convergence to a point even
along a sliding arc, as in Panel~(b).

\subsubsection{Panel (b): Attracting Sliding Equilibrium}

The primitives are
\[\renewcommand{\arraystretch}{1.6}
  B=
  \begin{pmatrix}
    \frac{7}{100} & \frac{1}{10} & \frac{1}{10}\\
    \frac{1}{50}  & \frac{19}{200} & \frac{1}{8}\\
    \frac{29}{200} & \frac{1}{50}  & \frac{1}{40}
  \end{pmatrix},
\]
\[
  \mathbf r
  =
  \left(
    1,1,\frac{13}{18}
  \right),
  \qquad
  \mathbf b
  =
  \left(
    \frac{27}{100},\frac{6}{25},\frac{19}{100}
  \right).
\]
The displayed equilibrium is
\[
  \dd^*
  =
  \left(
    \frac{2}{5},
    \frac{7}{20},
    \frac{1}{4}
  \right).
\]
All three locations are oversupplied. Hubs \(1\) and \(2\) are tied,
whereas hub \(3\) is strictly suboptimal:
\[
  V_1^{(1)}(\dd^*)
  =
  V_2^{(2)}(\dd^*)
  =
  \frac{13}{2},
  \qquad
  V_3^{(3)}(\dd^*)<\frac{13}{2}.
\]

The tied fields are
\[
  F^{(1)}(\dd^*)
  =
  \left(
    \frac{27}{200},
    -\frac{27}{200},
    0
  \right),
\]
\[
  F^{(2)}(\dd^*)
  =
  \left(
    -\frac{33}{200},
    \frac{33}{200},
    0
  \right),
\]
and
\[
  \frac{11}{20}F^{(1)}(\dd^*)
  +
  \frac{9}{20}F^{(2)}(\dd^*)
  =
  0.
\]
The active interface is normally attracting by
Proposition~\ref{prop:active-switching}. Because all three locations are
oversupplied, the tangent Jacobian of each mixed field is \(-\mathbf I\).
The derivative of the one-dimensional sliding flow is therefore \(-1\).
Hence the equilibrium is attracting both normally and tangentially and has
local index \(+1\).

\subsubsection{Panel (c): Interior Cell Equilibrium}

The primitives are
\[\renewcommand{\arraystretch}{1.6}
  B=
  \begin{pmatrix}
    \frac{1}{20}  & \frac{13}{100} & \frac{3}{100}\\
    \frac{11}{100} & \frac{3}{25} & \frac{1}{25}\\
    \frac{7}{50} & \frac{7}{100}  & \frac{3}{50}
  \end{pmatrix},
\]
\[
  \mathbf r=(1,1,28),
  \qquad
  \mathbf b
  =
  \left(
    \frac{21}{100},
    \frac{27}{100},
    \frac{27}{100}
  \right).
\]
The equilibrium is
\[
  \dd^*
  =
  \left(
    \frac{3}{10},
    \frac{8}{25},
    \frac{19}{50}
  \right).
\]
All three locations are oversupplied, hub \(3\) is uniquely optimal, and
\[
  F^{(3)}(\dd^*)=0.
\]
On the all-oversupplied cell,
\[
  D F^{(3)}(\dd^*)|_{T\Delta^2}=-\mathbf I.
\]
Its two tangent eigenvalues are \(-1\), and
\[
  \det
  \left(
    D F^{(3)}(\dd^*)|_{T\Delta^2}
  \right)
  =1.
\]
Thus the interior cell equilibrium has local index \(+1\).

\subsubsection{Panel (d): Multiple Equilibria}

The primitives are
\[\renewcommand{\arraystretch}{1.6}
  B=
  \begin{pmatrix}
    \frac{43111}{100000}
      & \frac{13}{1000}
      & \frac{89}{100000}\\
    \frac{191}{20000}
      & \frac{2}{25}
      & \frac{9}{20000}\\
    \frac{1}{250}
      & \frac{7}{500}
      & \frac{1}{500}
  \end{pmatrix},
\]
\[
  \mathbf r
  =
  \left(
    \frac{18619}{89000},
    \frac{1}{450},
    \frac{641}{2000}
  \right),
  \qquad
  \mathbf b
  =
  \left(
    \frac{89}{200},
    \frac{9}{100},
    \frac{1}{50}
  \right).
\]
Every demand entry is strictly positive. The tie-broken Filippov dynamics have
the following three displayed equilibria.

\paragraph{Attracting sliding equilibrium \(S\).}
The equilibrium is
\[
  \dd^{\,S}
  \approx
  (0.8685962564,\,0.107,\,0.0244037436).
\]
Hubs \(1\) and \(3\) are tied. The stationary mixture places
approximately \(0.0473\) on hub \(3\), with the remaining mass on
hub \(1\).
The stationarity residual is below \(10^{-15}\), and the derivative of the
sliding flow is \(-1\). Hence \(S\) has local index \(+1\).

\paragraph{Tangentially unstable sliding equilibrium \(U\).}
The equilibrium is
\[
  \dd^{\,U}
  =
  \left(
    \frac{89}{100},
    \frac{1}{10},
    \frac{1}{100}
  \right),
\]
with
\[
  \mathbf V(\dd^{\,U})
  =
  \left(
    1,\frac{13}{20},1
  \right).
\]
The stationary mixture places weight
\[
  \frac{383}{22750}
\]
on hub \(3\). The derivative of the sliding flow is \(2303/260>0\).
Thus \(U\) is normally attracting but tangentially unstable and has local
index \(-1\).

\paragraph{Attracting interior cell equilibrium \(C\).}
The third equilibrium is
\[
  \dd^{\,C}
  =
  \left(
    \frac{407011}{450000},
    \frac{42319}{450000},
    \frac{67}{45000}
  \right).
\]
Hub \(1\) is strictly optimal,
\[
  F^{(1)}(\dd^{\,C})=0,
\]
and the tangent cell Jacobian has eigenvalues
\[
  -1
  \qquad\text{and}\qquad
  -\frac{9}{10}.
\]
Hence \(C\) has local index \(+1\).

The three local indices satisfy
\[
  \operatorname{ind}_G(\dd^{\,C})
  +
  \operatorname{ind}_G(\dd^{\,U})
  +
  \operatorname{ind}_G(\dd^{\,S})
  =
  1,
\]
consistent with Proposition~\ref{prop:abstract-index-balance}. The inset is
used because the three equilibria lie close to the vertex \(d_1=1\).

\subsection{Best-Response and Tie-Broken Comparisons}

The next two examples isolate the effect of lexicographic tie-breaking on an
open optimal-hub tie. For each primitive, the left panel retains the full
best-response mixing freedom, while the right panel applies the fixed
lexicographic selector. The first primitive has a continuum of MFE population
states; the second supports the exact periodic orbit from
Proposition~\ref{prop:open-tie-cycle}.

\subsubsection{Panels (a)--(b): Continuum Primitive}

The primitives are
\[\renewcommand{\arraystretch}{1.6}
  B=
  \begin{pmatrix}
    \frac{9}{50}  & \frac{7}{100} & \frac{1}{4}\\
    \frac{9}{100} & \frac{4}{25}  & \frac{1}{4}\\
    \frac{1}{20}  & \frac{3}{20}  & \frac{1}{10}
  \end{pmatrix},
\]
\[
  \mathbf r=(1,1,1),
  \qquad
  \mathbf b
  =
  \left(
    \frac{1}{2},
    \frac{1}{2},
    \frac{3}{10}
  \right).
\]
For $1/10\le x\le 1/2$, let
\[
  \dd(x)
  =
  \left(
    x,\frac{3}{5}-x,\frac{2}{5}
  \right).
\]
At $\dd(x)$, hubs \(1\) and \(2\) are tied and strictly dominate hub \(3\):
\[
  V_1^{(1)}(\dd(x))
  =
  V_2^{(2)}(\dd(x))
  =
  \frac{445}{49},
  \qquad
  V_3^{(3)}(\dd(x))
  =
  \frac{69}{8}.
\]
Their fields are
\[
  F^{(1)}(\dd(x))
  =
  \left(
    \frac{129}{500}-\frac{41}{50}x,
    \frac{41}{50}x-\frac{129}{500},
    0
  \right),
\]
\[
  F^{(2)}(\dd(x))
  =
  \left(
    \frac{79}{500}-\frac{41}{50}x,
    \frac{41}{50}x-\frac{79}{500},
    0
  \right).
\]
For
\[
  x\in
  \left[
    \frac{79}{410},
    \frac{129}{410}
  \right],
\]
zero belongs to their convex hull. The resulting best-response MFE segment is
\[
  \left\{
    \left(
      x,\frac{3}{5}-x,\frac{2}{5}
    \right):
    x\in
    \left[
      \frac{79}{410},
      \frac{129}{410}
    \right]
  \right\}.
\]

Panel~(a) illustrates the minimum-norm best-response selection, whose trajectories
approach and stop on this segment. This does not assert convergence for every
best-response selection; admissible solutions may also move along the segment.

In Panel~(b), lexicographic tie-breaking selects hub \(1\) throughout the open
tie region. The tie-broken field therefore vanishes only at the hub-\(1\)
endpoint
\[
  \dd^{\,\mathrm{lex}}
  =
  \left(
    \frac{129}{410},
    \frac{117}{410},
    \frac{2}{5}
  \right),
\]
which is marked by the gold star. The brown segment is retained to show the
set of MFE population states of the underlying game.

Giving hub $2$ priority over hub $1$ selects the other endpoint,
$(79/410,167/410,2/5)$. Indeed, in a neighborhood of the segment,
$m_1=m_2=1$, $r_1=r_2$, and $q_{13}=q_{23}$ imply $V_1=V_2>V_3$,
where the strict inequality follows by continuity. Under either order,
$\dot d_3=3/5-3d_3/2$. Together with the displayed fields on the
segment, this gives a triangular affine system in $(d_1,d_3)$ with
eigenvalues $-41/50$ and $-3/2$. The segment is invariant under both
fields. By compactness and exponential stability, trajectories starting
sufficiently close to it stay in the open tie region and converge to
the endpoint selected by the order.

When the optimal hub is unique almost everywhere, all fixed orders give
the same field almost everywhere and hence the same Filippov
regularization by~\eqref{eq:abstract-filippov}. In particular, the
choice of order is immaterial under the generic conditions of
Remark~\ref{rem:best-response-generic}.

\subsubsection{Panels (c)--(d): Periodic Primitive}

The primitives are those in Proposition~\ref{prop:open-tie-cycle}:
\[\renewcommand{\arraystretch}{1.6}
  B=
  \begin{pmatrix}
    \frac9{20}&\frac9{20}&\frac1{10}\\
    \frac1{10}&\frac1{10}&\frac45\\
    \frac2{25}&\frac2{25}&\frac1{25}
  \end{pmatrix},
  \quad
  \mathbf r=
  \left(\frac{21}{20},\frac75,\frac1{10}\right),
  \qquad
  \gamma=\frac12.
\]
Thus \(\mathbf b=(1,1,1/5)\). Hubs \(1\) and \(2\) are tied throughout the
open region \(d_3>1/5\). The best-response MFE segment has endpoints
\[
  \left(\frac{12}{55},\frac{22}{55},\frac{21}{55}\right)
  \quad\text{and}\quad
  \left(\frac25,\frac{13}{45},\frac{14}{45}\right).
\]

Panel~(c) displays the exact periodic solution with
\(\alpha=7/500\):
\[
\begin{aligned}
  d_3(t)&=\frac7{20}+\alpha\cos t,\\
  d_1(t)&=\frac3{10}
  +\frac{10}{7}\alpha\sin t
  -\frac{18}{7}\alpha\cos t,\\
  d_2(t)&=1-d_1(t)-d_3(t).
\end{aligned}
\]
The corresponding hub-\(1\) mixing weight is
\[
  u_\alpha(t)
  =
  \frac{490\alpha\sin t-20\alpha\cos t+7}
       {7(20\alpha\cos t+3)},
\]
which remains strictly between zero and one. The maximum residual obtained by
evaluating these exact formulas in double precision is below
\(2\times10^{-15}\).

In Panel~(d), lexicographic tie-breaking selects hub \(1\) throughout the open
tie region. The periodic mixture from Panel~(c) is therefore unavailable.
The unique tie-broken equilibrium on the displayed MFE segment is
\[
  \dd^{\,\mathrm{lex}}
  =
  \left(
    \frac25,\frac{13}{45},\frac{14}{45}
  \right),
\]
and the displayed trajectories converge to this point.

\subsection{Higher-Dimensional Experiments}
\label{app:softmax}

The experiments in Figure~\ref{fig:generalN} do not attempt to extend the planar convergence theorem.
Their purpose is to test whether trajectories of a smooth approximation
approach rest points in sampled larger networks. We first define the
approximation and integration method, and then record the random-instance and
stopping protocols needed to reproduce Figure~\ref{fig:generalN}.

\paragraph{Softmax hub-selection approximation.}
The lexicographically selected field is discontinuous across hub-switching
surfaces. In higher dimensions, direct numerical integration may repeatedly
cross such a surface at a small scale and produce numerical chattering. We
therefore use a continuous piecewise-smooth softmax approximation of hub
selection for Figure~\ref{fig:generalN}. The softmax removes the hub-selection
discontinuity, but the matching functions still have kinks at supply
thresholds.

For \(\tau>0\), define
\[
  w_k^\tau(\dd)
  =
  \frac{
    \exp\!\left(
      \frac{
        V_k^{(k)}(\dd)-\max_\ell V_\ell^{(\ell)}(\dd)
      }{\tau}
    \right)
  }{
    \displaystyle
    \sum_{a=1}^N
    \exp\!\left(
      \frac{
        V_a^{(a)}(\dd)-\max_\ell V_\ell^{(\ell)}(\dd)
      }{\tau}
    \right)
  },
\]
and
\[
  F_\tau(\dd)
  =
  \sum_{k=1}^N
  w_k^\tau(\dd)F^{(k)}(\dd).
\]
At a state with a unique maximizer, its weight tends to one as
$\tau\downarrow0$. At a tie the maximizing hubs receive equal weights.
Thus on an open tie region the softmax approximation need not reproduce
lexicographic tie-breaking.

For Figure~\ref{fig:generalN} we use $\gamma=0.9$ and
\[
  \tau=\frac{9}{200}.
\]
We clip the normalized exponents to \([-60,60]\) before exponentiating.

\paragraph{Numerical integration.}
The piecewise-smooth softmax dynamics use explicit Euler with
\[
  h=\frac{1}{1000},
  \qquad
  \dd^{n+1}
  =
  \Pi_{\Delta^{N-1}}
  \left(
    \dd^n+hF_\tau(\dd^n)
  \right).
\]
Before each update, the mean component of the computed velocity is removed to
eliminate roundoff-level mass drift. The projection then clips small negative
values and renormalizes the total population mass.

\paragraph{Rest-residual criterion.}
The residual is
\[
  R_\tau(\dd(t))
  =
  \|F_\tau(\dd(t))\|_2.
\]
A trajectory is classified as numerically at rest when
\[
  R_\tau(\dd(t))
  \le
  \epsilon_{\rm rest},
  \qquad
  \epsilon_{\rm rest}=10^{-6},
\]
for $2{,}000$ consecutive samples. In Appendices~\ref{app:sweep}
and~\ref{app:euler}, we check the residual and exploitability,
respectively, over the final two time units of each run.

\paragraph{Random instances.}
For each \(N\in\{4,5,10\}\), an auxiliary demand matrix
\(\widetilde B=(\widetilde b_{ij})\) is generated using
\[
  \widetilde b_{ij}
  \sim
  \operatorname{Unif}
  \left[
    \frac{1}{50},
    \frac{11}{100}
  \right],
  \qquad i\ne j,
\]
and
\[
  \widetilde b_{ii}
  \sim
  \operatorname{Unif}
  \left[
    \frac{3}{200},
    \frac{1}{25}
  \right].
\]
A constant \(3/200\) is added to every entry, after which
\[
  b_{ij}
  =
  \frac{
    \frac{1}{2}
    \left(\widetilde b_{ij}+\frac{3}{200}\right)
  }{
    \displaystyle
    \sum_{p,q}
    \left(\widetilde b_{pq}+\frac{3}{200}\right)
  }.
\]
Thus every demand entry is positive and
\[
  \sum_{i,j}b_{ij}=\frac12.
\]
All rewards satisfy \(r_i=1\).

For each dimension, \(20\) initial states are sampled independently from
\[
  \operatorname{Dirichlet}(1,\ldots,1).
\]
All displayed trajectories satisfy the sustained rest criterion. These computations provide
numerical evidence only for the sampled softmax systems and initial states.

\subsection{Exploitability of the Softmax Policy}
\label{app:sweep}

For each $N=4,5,10$, we draw ten demand matrices and twenty initial
populations per matrix as in Appendix~\ref{app:softmax}. We use both
unit rewards and rewards drawn independently and uniformly from
$[0.5,1.5]$ and divided by their sample mean. This gives the same
$1{,}200$ cases at each temperature, with $\gamma=0.9$.

We integrate the softmax dynamics with LSODA using relative and absolute
tolerances of $10^{-10}$ and $10^{-12}$, respectively, and a maximum
step size of $0.05$. Over the final interval specified in
Appendix~\ref{app:softmax}, we check $R_\tau\le10^{-6}$ at all accepted
steps and on a grid of spacing $0.05$. All $4{,}800$ runs satisfy this
criterion.

We evaluate the exploitability defined in Section~\ref{sec:simulation}
at the final population state of each run. Table~\ref{tab:sweep} reports
the maximum over the $1{,}200$ cases at each temperature.

\begin{table}[t]
\centering
\caption{Maximum exploitability of the softmax policy over
$1{,}200$ cases with $N=4,5,10$.}
\label{tab:sweep}
\begin{tabular}{rr}
\toprule
$\tau$ & Maximum exploitability\\
\midrule
$10^{-1}$ & $6.3580\times10^{-2}$\\
$10^{-2}$ & $6.4883\times10^{-3}$\\
$10^{-3}$ & $6.4996\times10^{-4}$\\
$10^{-4}$ & $6.5007\times10^{-5}$\\
\bottomrule
\end{tabular}
\end{table}

\subsection{Experiments without Smoothing}
\label{app:euler}

For $N=20,50,100$, we use the same sampling procedure as in
Appendix~\ref{app:sweep}, giving thirty new demand matrices.
From each initial state we apply Euler's method to $f^{\rm lex}$
with step size $h=10^{-5}$. To resolve numerical ties, we choose the
smallest index whose branch value is within $10^{-12}$ of the maximum.

We reconstruct the policy $\pi$ as in Section~\ref{sec:simulation}.
Here $S(\dd)\ge1/2$ since total demand is $1/2$. Whenever the
reconstructed probabilities are nonnegative, we evaluate
$\operatorname{Expl}(\dd,\pi)$ for this policy, which can differ from
the pure response used in the Euler step.

For each $N$, Figure~\ref{fig:unsmoothed} uses the first demand matrix
and unit rewards. The curves begin at the first sample for which the
reconstructed policy is feasible on all $60$ trajectories.

\begin{table}[!htb]
\centering
\caption{Maximum exploitability of the reconstructed policy under
unsmoothed tie-broken dynamics over $400$ runs for each $N$.}
\label{tab:euler}
\begin{tabular}{rr}
\toprule
$N$ & Maximum exploitability\\
\midrule
20 & $1.778\times10^{-4}$\\
50 & $3.943\times10^{-4}$\\
100 & $7.195\times10^{-4}$\\
\bottomrule
\end{tabular}
\end{table}

For Table~\ref{tab:euler}, we consider all iterates in the final
interval specified in Appendix~\ref{app:softmax}. The reconstructed
probabilities are nonnegative up to roundoff. In each run, the
Euclidean distance between any two of these iterates was less than
$6\times10^{-5}$.

Across all $1{,}200$ runs, the largest exploitability was
$7.20\times10^{-4}$. These experiments suggest convergence
to MFE population states in larger networks, although convergence
in higher dimensions remains open.


\begin{thebibliography}{18}
\providecommand{\natexlab}[1]{#1}

\bibitem[{Af{\`e}che, Liu, and Maglaras(2023)}]{afeche2023}
Af{\`e}che, P.; Liu, Z.; and Maglaras, C. 2023.
\newblock Ride-Hailing Networks with Strategic Drivers: The Impact of Platform
  Control Capabilities on Performance.
\newblock \emph{Manufacturing \& Service Operations Management}, 25(5):
  1890--1908.

\bibitem[{Aubin and Cellina(1984)}]{aubin1984}
Aubin, J.-P.; and Cellina, A. 1984.
\newblock \emph{Differential Inclusions: Set-Valued Maps and Viability Theory},
  volume 264 of \emph{Grundlehren der Mathematischen Wissenschaften}.
\newblock Berlin: Springer-Verlag.

\bibitem[{Bochnak, Coste, and Roy(1998)}]{bochnak1998}
Bochnak, J.; Coste, M.; and Roy, M.-F. 1998.
\newblock \emph{Real Algebraic Geometry}, volume~36 of \emph{Ergebnisse der
  Mathematik und ihrer Grenzgebiete. 3. Folge}.
\newblock Berlin: Springer-Verlag.

\bibitem[{Braverman et~al.(2019)Braverman, Dai, Liu, and Ying}]{braverman2019}
Braverman, A.; Dai, J.~G.; Liu, X.; and Ying, L. 2019.
\newblock Empty-Car Routing in Ridesharing Systems.
\newblock \emph{Operations Research}, 67(5): 1437--1452.

\bibitem[{Cardaliaguet and Hadikhanloo(2017)}]{cardaliaguet2017}
Cardaliaguet, P.; and Hadikhanloo, S. 2017.
\newblock Learning in Mean Field Games: The Fictitious Play.
\newblock \emph{{ESAIM}: Control, Optimisation and Calculus of Variations},
  23(2): 569--591.

\bibitem[{Casimiro, Martins, and Novaes(2024)}]{casimiro2024}
Casimiro, J.~A.; Martins, R.~M.; and Novaes, D.~D. 2024.
\newblock Poincar{\'e}--Hopf Theorem for Filippov Vector Fields on
  2-Dimensional Compact Manifolds.
\newblock \emph{Communications on Pure and Applied Analysis}, 23(11):
  1770--1796.

\bibitem[{Cui and Koeppl(2021)}]{cui2021}
Cui, K.; and Koeppl, H. 2021.
\newblock Approximately Solving Mean Field Games via Entropy-Regularized Deep
  Reinforcement Learning.
\newblock In \emph{Proceedings of the 24th International Conference on
  Artificial Intelligence and Statistics}, volume 130 of \emph{Proceedings of
  Machine Learning Research}, 1909--1917. PMLR.

\bibitem[{Filippov(1988)}]{filippov1988}
Filippov, A.~F. 1988.
\newblock \emph{Differential Equations with Discontinuous Righthand Sides},
  volume~18 of \emph{Mathematics and its Applications (Soviet Series)}.
\newblock Dordrecht: Kluwer Academic Publishers.

\bibitem[{Guillemin and Pollack(1974)}]{guillemin1974}
Guillemin, V.; and Pollack, A. 1974.
\newblock \emph{Differential Topology}.
\newblock Englewood Cliffs, NJ: Prentice-Hall.

\bibitem[{Guo et~al.(2023)Guo, Hu, Xu, and Zhang}]{guo2023}
Guo, X.; Hu, A.; Xu, R.; and Zhang, J. 2023.
\newblock A General Framework for Learning Mean-Field Games.
\newblock \emph{Mathematics of Operations Research}, 48(2): 656--686.

\bibitem[{Hofbauer and Sigmund(1998)}]{hofbauer1998}
Hofbauer, J.; and Sigmund, K. 1998.
\newblock \emph{Evolutionary Games and Population Dynamics}.
\newblock Cambridge: Cambridge University Press.

\bibitem[{Huang, Malham\'e, and Caines(2006)}]{huang2006}
Huang, M.; Malham\'e, R.~P.; and Caines, P.~E. 2006.
\newblock Large Population Stochastic Dynamic Games: Closed-Loop
  {McKean--Vlasov} Systems and the {Nash} Certainty Equivalence Principle.
\newblock \emph{Communications in Information and Systems}, 6(3): 221--252.

\bibitem[{Lasry and Lions(2007)}]{lasry2007}
Lasry, J.-M.; and Lions, P.-L. 2007.
\newblock Mean Field Games.
\newblock \emph{Japanese Journal of Mathematics}, 2(1): 229--260.

\bibitem[{Mguni, Jennings, and {Munoz de Cote}(2018)}]{mguni2018}
Mguni, D.; Jennings, J.; and {Munoz de Cote}, E. 2018.
\newblock Decentralised Learning in Systems with Many, Many Strategic Agents.
\newblock In \emph{Proceedings of the Thirty-Second AAAI Conference on
  Artificial Intelligence}, 4686--4693. AAAI Press.

\bibitem[{Neumann(2024)}]{neumann2024}
Neumann, B.~A. 2024.
\newblock A Myopic Adjustment Process for Mean Field Games with Finite State
  and Action Space.
\newblock \emph{International Journal of Game Theory}, 53(1): 159--195.

\bibitem[{Perrin et~al.(2020)Perrin, Perolat, Lauri{\`e}re, Geist, Elie, and
  Pietquin}]{perrin2020}
Perrin, S.; Perolat, J.; Lauri{\`e}re, M.; Geist, M.; Elie, R.; and Pietquin,
  O. 2020.
\newblock Fictitious Play for Mean Field Games: Continuous Time Analysis and
  Applications.
\newblock In \emph{Advances in Neural Information Processing Systems},
  volume~33, 13199--13213. Curran Associates, Inc.

\bibitem[{Sandholm(2010)}]{sandholm2010}
Sandholm, W.~H. 2010.
\newblock \emph{Population Games and Evolutionary Dynamics}.
\newblock Cambridge, MA: MIT Press.

\bibitem[{Sutton, Precup, and Singh(1999)}]{sutton1999}
Sutton, R.~S.; Precup, D.; and Singh, S. 1999.
\newblock Between {MDPs} and semi-{MDPs}: A Framework for Temporal Abstraction
  in Reinforcement Learning.
\newblock \emph{Artificial Intelligence}, 112(1--2): 181--211.

\end{thebibliography}
\end{document}